\documentclass[apj,twocolumn,numberedappendix,appendixfloats]{openjournal}
\usepackage{amsmath}
\usepackage{graphicx}
\usepackage[breaklinks,colorlinks,citecolor=blue,urlcolor=blue,linkcolor=blue]{hyperref}
\usepackage{orcidlink}

\begin{document}

\title{OpenOrbit: four million binaries and 45 black hole candidates from Gaia DR4 astrometry}
\author{\vspace{0.1cm}Kareem~El-Badry\,\orcidlink{0000-0002-6871-1752}$^{1,2}$}
\author{Hans-Walter~Rix\,\orcidlink{0000-0003-4996-9069}$^{2}$}
\author{Casey~Y.~Lam\,\orcidlink{0000-0002-6406-1924}$^{3}$}
\author{Natsuko~Yamaguchi\,\orcidlink{0000-0001-6970-1014}$^{1}$}
\author{Cheyanne~Shariat\,\orcidlink{0000-0003-1247-9349}$^{1}$}
\author{Leonardo~Betancourt\,\orcidlink{0009-0008-4616-1527}$^{1}$}
\author{Kevin~B.~Burdge\,\orcidlink{0000-0002-7226-836X}$^{4,5}$}
\author{Maude~Gull\,\orcidlink{0000-0003-3747-1394}$^{1,6}$}
\author{Jessica~R.~Lu\,\orcidlink{0000-0001-9611-0009}$^{7}$}
\author{Laurent~Mahy\,\orcidlink{0000-0003-0688-7987}$^{8}$}
\author{Tsevi~Mazeh\,\orcidlink{0000-0002-3569-3391}$^{9}$}
\author{Geoffrey~Mo\,\orcidlink{0000-0001-6331-112X}$^{6,1}$}
\author{Johanna~M\"uller-Horn\,\orcidlink{0000-0001-9590-3170}$^{2,10}$}
\author{Pranav~Nagarajan\,\orcidlink{0000-0002-1386-0603}$^{1}$}
\author{Ben~Pennell\,\orcidlink{0009-0005-6342-4040}$^{2,10}$}
\author{Dominick~Rowan\,\orcidlink{0000-0003-2431-981X}$^{7}$}
\author{Sahar~Shahaf\,\orcidlink{0000-0001-9298-8068}$^{2}$}
\author{Mitchel~Stoop\,\orcidlink{0000-0003-4723-0447}$^{2}$}

\affiliation{$^{1}$Department of Astronomy, California Institute of Technology, 1200 E. California Blvd., Pasadena, CA 91125, USA}
\affiliation{$^{2}$Max-Planck-Institut f\"ur Astronomie, K\"onigstuhl 17, 69117 Heidelberg, Germany}
\affiliation{$^{3}$IPAC, California Institute of Technology, 1200 E. California Blvd., Pasadena, CA 91125, USA}
\affiliation{$^{4}$Department of Physics, Massachusetts Institute of Technology, Cambridge, MA 02139, USA}
\affiliation{$^{5}$Kavli Institute for Astrophysics and Space Research, Massachusetts Institute of Technology, Cambridge, MA 02139, USA}
\affiliation{$^{6}$The Observatories of the Carnegie Institution for Science, 813 Santa Barbara Street, Pasadena, CA 91101, USA}
\affiliation{$^{7}$Department of Astronomy, University of California, Berkeley, CA 94720, USA}
\affiliation{$^{8}$Royal Observatory of Belgium, Avenue Circulaire/Ringlaan 3, B-1180 Brussels, Belgium}
\affiliation{$^{9}$School of Physics and Astronomy, Tel Aviv University, Tel Aviv 69978, Israel}
\affiliation{$^{10}$Fakult\"at f\"ur Physik und Astronomie, Universit\"at Heidelberg, Im Neuenheimer Feld 226, 69120 Heidelberg, Germany}
\email{kelbadry@caltech.edu}

\begin{abstract}
Gaia DR4 provides epoch astrometry for over two billion sources, many of which show evidence for nonlinear motion. We process these data with an open-source pipeline to construct a catalog of binary orbits, the OpenOrbit catalog. We empirically calibrate epoch-level uncertainties as a function of color and magnitude, accounting for covariances between CCD measurements within a transit and time-variable, color-dependent offsets between Gaia's two telescopes. After cuts on orbital significance, goodness of fit, and potential systematics, the search yields 4.14 million orbital solutions, of which 3.67 million pass all quality flags. The catalog contains 0.56 million sources without orbital or acceleration solutions in DR4, with the largest gains for faint sources ($G \gtrsim 16.5$) and short periods ($P_{\rm orb} \lesssim 10$ d). Our solutions mostly agree with those in DR4; where they do not, radial velocities (RVs) usually favor ours. As example applications, we identify 455 high-quality orbits of white dwarfs and 57,000 implying planetary or brown-dwarf mass companions ($\gtrsim 50\%$ of them actually twin binaries). We then search for binaries containing black holes (BHs). Our primary selection yields 34 candidates: 24 of the 26 published in DR4, and 10 others, three of which DR4 classified as uncertain. A broader search yields eleven more candidates that fail at least one primary cut. One is a G dwarf at 380 pc in a 1.31-day orbit with a $9.4\,M_\odot$ companion, confirmed by Gaia RVS spectra. Another is a red giant in a highly eccentric ($e=0.97$), 5.4-year orbit that passes within 10 stellar radii of its BH companion at periastron. Most candidates need ground-based follow-up to verify their orbits. The catalog's well-understood selection function makes it suitable for population modeling: for 10 $M_\odot$ companions to Sun-like stars, the BH search is $\gtrsim 50\%$ complete to 1.3 kpc at $P_{\rm orb} = 100$ d and 2.5 kpc at 1000 d, and to $\sim 8$ kpc for luminous giants.
\end{abstract}
\maketitle

\section{Introduction}
\label{sec:intro}

The {\it Gaia} mission \citep{GaiaCollaboration2016} has revolutionized stellar astrophysics and the study of stellar multiplicity \citep[for a review, see][]{El-Badry2024Review}. In addition to measuring precise parallaxes and proper motions for more than two billion stars, {\it Gaia} measures nonlinear motion of sources on the plane of the sky due to binary orbital motion. The unprecedented precision and scale of these measurements has allowed {\it Gaia} to measure orbits for millions of binaries \citep{GaiaCollaboration2023Multiplicity, Halbwachs2023, Arenou2026}. {\it Gaia} is most sensitive to binaries with periods of order its observing baseline, which is about 5.5 years for data in the recent 4th data release (DR4; \citealt{GaiaCollaboration2026DR4}). Before {\it Gaia}, binaries with few-year orbital periods (hereafter ``au-scale'' binaries) could be constrained primarily with resource-intensive, multi-year radial velocity (RV) monitoring programs \citep[e.g.,][]{Duquennoy1991, Raghavan2010, Moe2017}. Today, thanks primarily to {\it Gaia}, au-scale binaries outnumber binaries in all other separation regimes among systems with well-constrained orbits.

{\it Gaia} DR4 includes several catalogs of astrometric orbits for binaries, produced by two independent pipelines. The non-single star (NSS) pipeline \citep{Arenou2026Doc, Arenou2026} searched 118.5 million sources, selected mainly by distance and magnitude cuts. It produced 3.43 million purely astrometric orbits and 0.26 million \texttt{AstroSpectroSB1} solutions, which are based on joint constraints from astrometry and radial velocities (RVs) from the {\it Gaia} RVS spectrograph \citep{Cropper2018}. In addition, the NSS catalog includes 3.37 million acceleration solutions, which add acceleration and jerk terms to the single-star model instead of fitting a full orbit. These solutions primarily capture binaries with periods significantly longer than the DR4 baseline. The DR4 binary catalogs have already been used to study, for example, the multiplicity of massive stars \citep{GaiaCollaboration2026massive}, the mass--luminosity relation \citep{GaiaCollaboration2026MLR}, the brown-dwarf desert \citep{2026arXiv261206171G}, exoplanets \citep{GaiaCollaboration2026planet}, and dormant BHs \citep{GaiaCollaboration2026BH}.

A second pipeline, the ``exoplanet pipeline'',  was designed to detect low-mass companions and was run on a subset of the DR4 data \citep{Sahlmann2026}. It primarily searched sources within 200\,pc, using lower significance thresholds than the NSS pipeline and a different search algorithm. The exoplanet pipeline produced 0.15 million orbits, including several thousand for exoplanet candidates. Within 200 pc, there is significant overlap between the exoplanet catalog (\texttt{OrbitalAlternative} solutions) and the primary NSS catalog, but the exoplanet catalog contains more low-significance orbits.

The DR4 orbit catalogs are the first to deliver millions of astrometric orbits, and rest on the astrometric calibration and the NSS and exoplanet pipelines developed by the {\it Gaia} Data Processing and Analysis Consortium (DPAC). DR4 also releases epoch astrometry, with the aim of enabling independent analyses; this work is one such analysis. It differs from the DR4 processing in four main respects. First, we attempt to fit all epoch astrometry published in DR4; neither the NSS pipeline nor the exoplanet pipeline was run on all {\it Gaia} sources. Second, both pipelines do not find all high-quality orbits within their input samples; different fitting methods and quality cuts allow us to find orbits they missed. Third, the pipeline we produce here is publicly available,\footnote{DPAC has released code that reproduces the epoch preprocessing of the NSS pipeline and evaluates its published solutions (\texttt{nsstools}; \citealt{Arenou2026Doc}), but not the orbit search or the selection among models, and the preprocessing also uses flags that are not published.} making it relatively easy to model its selection function and use it for population modeling \citep[e.g.][]{Cantat-Gaudin2023, Castro-Ginard2023, El-Badry2024, Castro-Ginard2026}. Fourth, we use an empirically-calibrated noise model that accounts for the color- and magnitude-dependence of {\it Gaia} astrometric uncertainties, and we correct time-dependent systematics affecting epoch astrometry of some sources; this makes it easier to distinguish between reliable and spurious orbital solutions. We refer to the resulting catalog as the \textsc{OpenOrbit} catalog.

The remainder of this paper is organized as follows. Section~\ref{sec:epochs} describes how we select and process the epoch astrometry, rescale epoch-level uncertainties, and fit orbits. Section~\ref{sec:quality} describes the quality cuts used to define the catalog, flags to mark less reliable solutions, and the contents of the catalog. Section~\ref{sec:dr4-comparison} compares the \textsc{OpenOrbit} catalog with the orbit catalogs published in DR4. As example uses of the catalog, Section~\ref{sec:wd} describes binaries in which the luminous star is a white dwarf, and Section~\ref{sec:planets} examines solutions with planetary- and brown dwarf-mass companions. Section~\ref{sec:bh} is focused on a search for dormant black holes (BHs), and Section~\ref{sec:bh-extra} lists additional BH candidates that fail our cuts but merit follow-up. Section~\ref{sec:completeness} discusses the completeness of the catalog and the BH search, and Section~\ref{sec:purity} uses RVs to estimate its purity. We summarize our results and conclude in Section~\ref{sec:summary}.

\section{Preparation of the epoch astrometry}
\label{sec:epochs}

\subsection{Input catalog}
\label{sec:input}

We process the epoch astrometry of every source in the \texttt{epoch\_astrometry} table \citep{Hernandez2026}, which is available in the {\it Gaia} ESA archive \citep{deBruijne2026}. At this stage, we apply no cuts on apparent magnitude, distance, or astrometric quality.

\begin{figure*}[!t]
 \centering
 \includegraphics[width=\textwidth]{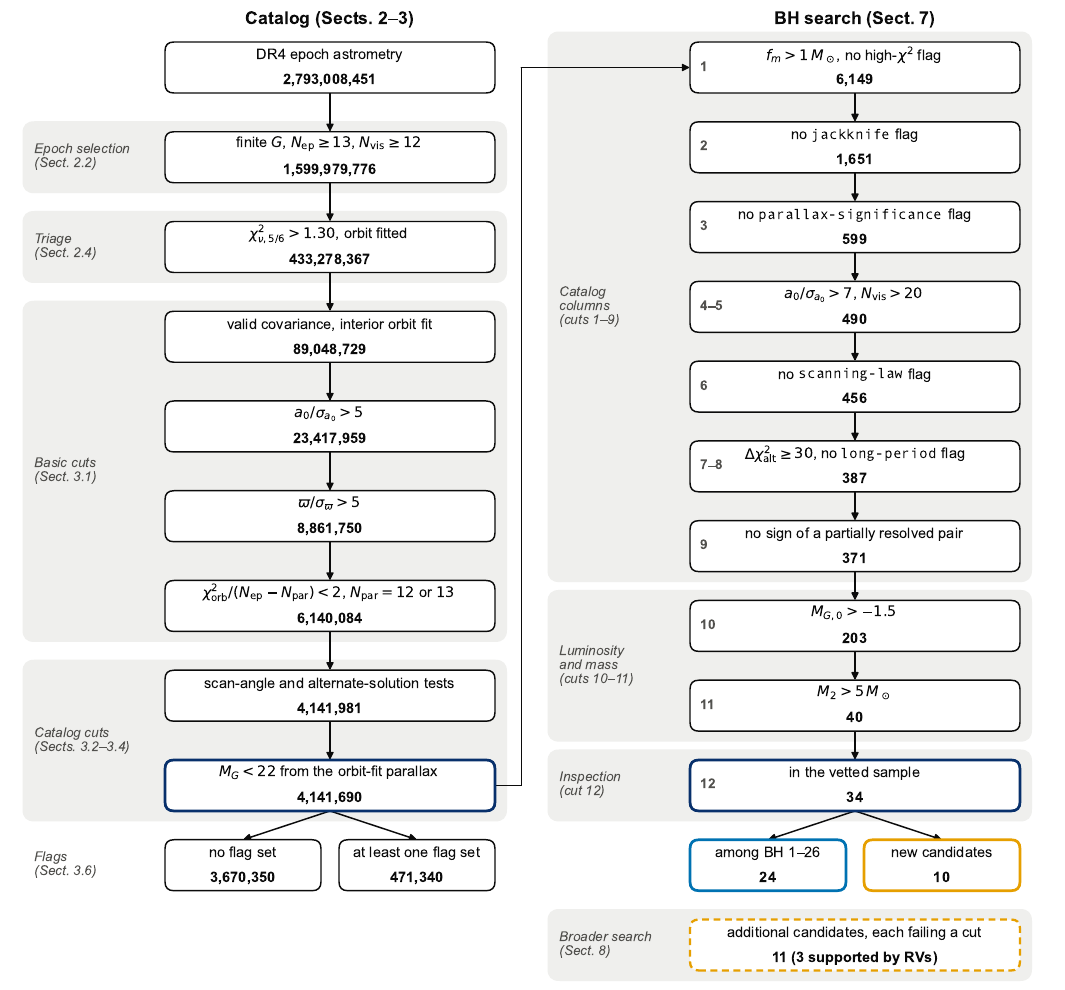}
 \caption{Construction of the catalog (left) and the BH search (right). Cuts are applied in sequence from top to bottom, and each box lists the number of solutions that pass that stage. Shaded regions group the cuts by the section that describes them. Numbers at the left of the boxes on the right identify the cuts of the BH search (Section~\ref{sec:bh}). The dashed box counts the additional candidates of Section~\ref{sec:bh-extra}, which each fail at least one cut and are not part of the BH sample.}
 \label{fig:flowchart}
\end{figure*}

DR4 contains epoch astrometry for 2,793,008,451 sources. Figure~\ref{fig:flowchart} shows the cuts and the number of sources that survive each. We summarize the primary cuts below.

\begin{figure*}[!t]
\centering
\includegraphics[width=\textwidth]{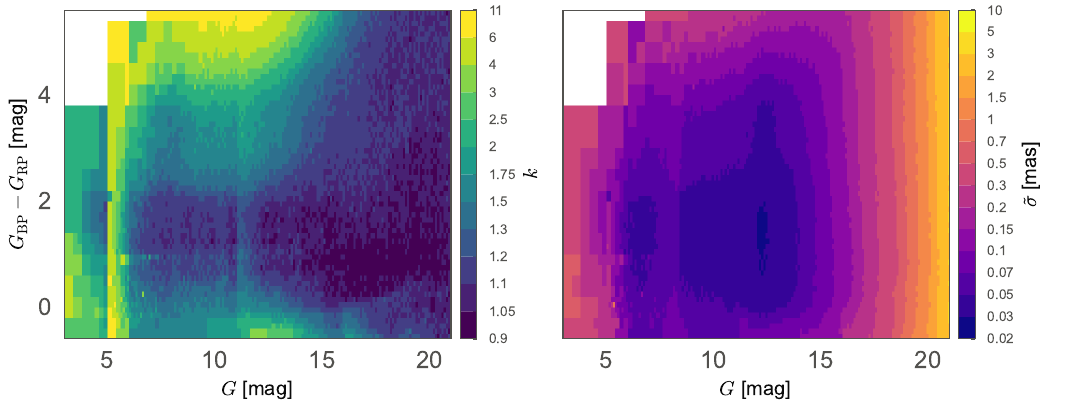}
\caption{Left: the epoch uncertainty rescaling factor $k$ (Equation~\ref{eq:scale}) as a function of $G$ and $G_{\rm BP}-G_{\rm RP}$. Right: the typical rescaled epoch uncertainty, $\tilde{\sigma}$. Cells with fewer than 20 sources are merged into larger pixels. }
\label{fig:epoch-scale}
\end{figure*}

\begin{figure*}[!t]
 \centering
 \includegraphics[width=\textwidth]{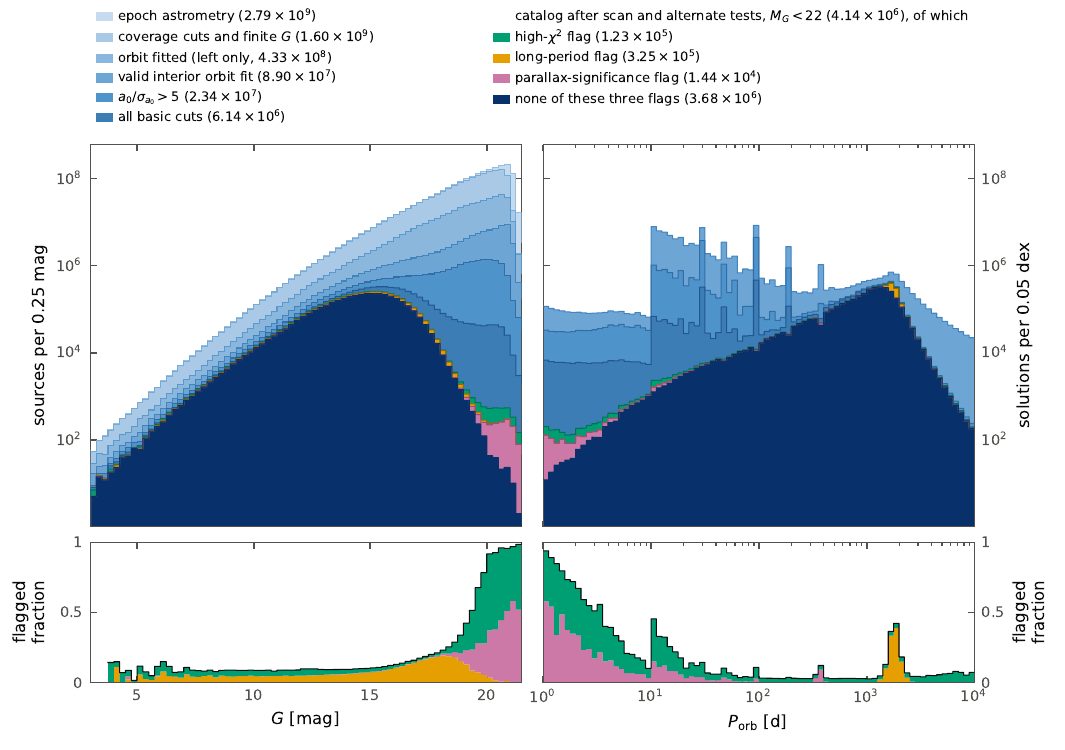}
 \caption{Magnitude- and period-distributions of sources retained at each stage of the pipeline. The published catalog (dark blue, green, orange, and purple) consists of solutions that pass the basic cuts (Section~\ref{sec:basic-cuts}), the scan-angle and non-unique solution tests, and the cut on implausibly large parallaxes (Sections~\ref{sec:scan-test}--\ref{sec:rules}). Solutions with the high-$\chi^2$, \texttt{long-period}, and \texttt{parallax-significance} flags are shown in green, orange, and purple, respectively (Section~\ref{sec:flags}). We assign each solution to the first applicable flag in this order. Lower panels show the corresponding fractions of catalog solutions.}
 \label{fig:funnel}
\end{figure*}

\begin{enumerate}
 \item After the selection of useable transits and CCD measurements (Section~\ref{sec:filtering}), 2.46 billion sources (88\%) have at least one accepted transit. We rescale the epoch-level uncertainties as described in Section~\ref{sec:rescaling} (Figure~\ref{fig:epoch-scale}).
 \item Of these, 1.6 billion have a reported $G$ magnitude and at least 13 accepted transits over at least 12 visibility periods, the minimum we require for a fit (Section~\ref{sec:filtering}).  Here a visibility period is a group of transits separated from other groups by at least 4\,d.  Of the sources that fail this requirement, 62\% have no entry in the \texttt{gaia\_source} catalog, and most of the rest are fainter than $G=20$.
 \item 433 million sources (27\%) are not well-fit by a single-star solution ($\chi^2_{\nu,5}>1.30$, after error rescaling) and are passed to the orbit fitting pipeline (Section~\ref{sec:triage}).
 \item 6.1 million solutions pass the basic cuts on significance and goodness of fit (Section~\ref{sec:basic-cuts}). Of the solutions removed at this step, 79\% fail the requirement of $a_0/\sigma_{a_0}>5$, where $a_0$ is the angular photocenter semimajor axis. The requirement of $\varpi/\sigma_\varpi>5$, where $\varpi$ is the parallax, removes most of the remaining solutions fainter than $G\approx18$.
 \item 4.1 million solutions pass scan-angle dependence and non-unique-solution tests (Sections~\ref{sec:scan-test}--\ref{sec:rules}),  forming the catalog. These tests remove 33\% of the solutions that pass the basic cuts (Section~\ref{sec:rules}).
 \item 3.7 million of the catalog solutions (89\%) have no flag set and are considered high-quality (Section~\ref{sec:flags}). Most flagged solutions have the \texttt{long-period} flag, which signifies a poorly constrained period.
\end{enumerate}
Figure~\ref{fig:funnel} shows how the survivors are distributed in magnitude and period.

\subsection{Epoch astrometry and filtering}
\label{sec:filtering}
The input data consist of CCD-level epoch astrometry from {\it Gaia} DR4, which spans 66 months. We use only the one-dimensional along-scan (AL) measurements. Each field of view (FOV) transit contains measurements from up to nine CCDs. Throughout, $i$ indexes transits and $j$ indexes the CCDs within a transit.

For CCD $j$ of transit $i$, the epoch astrometry consists of the observation time, $t_{i,j}$, the AL displacement, $\eta_{i,j}$, and its uncertainty, $\sigma_{i,j}$, and the scan angle, $\psi_{i,j}$. These quantities are provided for each CCD independently. A single AL parallax factor, $f_{\varpi,i}$, is provided for each transit. The CCD measurements within a given FOV transit span $\approx 39$ seconds, a period which is much shorter than the orbital periods of binaries for which {\it Gaia} can derive astrometric solutions. Therefore, we average all non-problematic CCD-level measurements within a given FOV transit. We perform all fitting using ``epoch-level'' astrometry, where an epoch represents an average of up to nine measurements from individual CCDs within a FOV transit. At this stage, we neglect correlations between CCDs within a transit; such correlations are accounted for by our empirical uncertainty inflation (Section~\ref{sec:rescaling}).

We process CCD-level measurements as follows. We consider only measurements from the Astrometric Field CCDs (AF1--AF9), discarding the measurement from the Sky Mapper (SM) CCD. We filter the data using both transit-level quality cuts and CCD-level flags. We discard the entire transit if the same image peak was matched to another source (\texttt{blended} = True) or the transit was classified as having more than one source within its CCD windows (\texttt{multipeak} = True). Within a transit, we use only CCD measurements used by the AGIS pipeline \citep{Lindegren2012AGIS, Hernandez2026} (\texttt{used\_by\_agis\_al} = True). We discard measurements for which \texttt{ccd\_proc\_flags} has either bit of the mask \texttt{0x0050} set, i.e., Bit~4 (IPD performed over a reduced window area) or Bit~6 (cosmetic issues). This choice of flags was chosen by trial and error: filtering on additional flags would result in somewhat cleaner astrometry but would also reduce the number of useable epochs.

We calculate the unweighted median AL centroid among surviving CCDs and discard CCD measurements that differ from this median by more than 5 times their reported uncertainties. If fewer than 3 CCD measurements survive after these cuts, we reject the whole transit. We combine surviving CCD-level measurements by defining normalized CCD weights $w_{i,j}=\sigma_{i,j}^{-2}/\sum_{j'} \sigma_{i,j'}^{-2}$ for each CCD. The epoch-averaged AL displacement and its formal error are then

\begin{equation}
  \eta_i=\sum_{j}w_{i,j}\, \eta_{i,j}, \qquad
  \sigma_i=\Big(\sum_{j} \sigma_{i,j}^{-2}\Big)^{-1/2},
  \label{eq:transit-average}
\end{equation}
where the sums run over the accepted CCDs of epoch $i$. We use the same weights to calculate epoch-averaged observing times, $t_i$, and scan angles, $\psi_i$. %
We apply barycentric corrections to $t_i$ and convert times to years from J2017.5 (JD~2457936.875).

83\% of the 129.6 billion transits survive the transit and CCD cuts. Transits are rejected for the following reasons:
\begin{itemize}
 \item 9.3\% of all transits: fewer than three AF measurements used by AGIS;
 \item 5.4\%: \texttt{blended} or \texttt{multipeak};
 \item 2.3\%: fewer than three surviving CCDs after removing flagged CCDs;
 \item 0.06\%: fewer than three surviving CCDs after outlier clipping.
\end{itemize}
We require a reported $G$ magnitude and at least 13 accepted transits distributed over at least 12 visibility periods. Of the 2.46 billion sources with at least one accepted transit, 1.60 billion meet these requirements (Section~\ref{sec:input}).

\subsubsection{Bright stars}
Stars brighter than $G\approx6$ are observed with shortened CCD integrations (gate 4), and nearly all of their CCD measurements have Bit~6 set, because saturated samples are discarded. With the cuts above, every transit would be rejected at $G\lesssim5.5$. For gate 4 measurements of stars with $G<6$, we therefore also accept the flag values accepted by the NSS pipeline in its supplementary run \citep[][Section~11.1.3.1]{Arenou2026Doc}.\footnote{832 in AF2--AF9 and 9024 or 9040 in AF1 (Bits 6, 8, and 9, plus 13 and 4 in AF1).   We do not fit stars with $G<3$, whose formal epoch uncertainties underestimate their scatter by a factor of $\approx20$.}

\subsection{Rescaling epoch-level uncertainties}
\label{sec:rescaling}

Equation~(\ref{eq:transit-average}) predicts the formal uncertainty, $\sigma_i$, if CCD-level measurements are independent and their reported uncertainties are reliable. Neither condition is expected to hold in general. We therefore apply a rescaling factor, $k(G, G_{\rm BP}-G_{\rm RP})$, to the formal uncertainties, where $G$ and $G_{\rm BP}-G_{\rm RP}$ are the source's apparent magnitude and color. We use the rescaled uncertainties, $\tilde{\sigma}_i = k(G, G_{\rm BP}-G_{\rm RP})\,\sigma_i$, in all fits.

We calculate $k(G, G_{\rm BP}-G_{\rm RP})$ from the epoch-level residuals of single-star fits to sources with similar magnitude and color, motivated by the approach used to calculate the renormalized unit weight error (\texttt{ruwe}) parameter \citep{Lindegren2018UWE}. For each source with at least 13 accepted transits over 12 visibility periods, we fit the five-parameter single-star model using the formal uncertainties from Equation~(\ref{eq:transit-average}), and calculate the reduced $\chi^2$,
\begin{equation}
 \chi^2_{\nu,{\rm formal}} =
 \frac{1}{N_{\rm ep}-5}\sum_i
 \frac{(\eta_i-\eta_{5,i})^2}{\sigma_i^2},
 \label{eq:formal-chi2}
\end{equation}
where $\eta_{5,i}$ is the fitted single-star AL position and $N_{\rm ep}$ is the number of accepted transits. We divide these sources into $0.1\times0.1$\,mag cells in $G$ and $G_{\rm BP}-G_{\rm RP}$; sources without a measured color go into a separate row of cells in $G$ alone. From each cell, we draw up to 100 sources at random and set
\begin{equation}
 k = \left[p_{41}\left(\chi^2_{\nu,{\rm formal}}\right)\right]^{1/2},
 \label{eq:scale}
\end{equation}
where $p_{41}$ is the 41st percentile. Following \citet{Lindegren2018UWE}, we use this percentile rather than the median to reduce the influence of binaries and other sources with perturbed astrometry, which populate the upper tail of the distribution. Between cells with at least 20 sources, we interpolate $k$ bilinearly in $\log k$. Sources with no such cell nearby, mostly very red or very blue, take $k$ from a larger pixel, formed by merging sparse cells into aligned blocks until they contain at least 20 sources. The DR4 pipelines instead add a jitter term fitted to each source, which absorbs excess residuals, including those of spurious solutions. Because our $k$ depends only on magnitude and color, excess residuals remain visible in $\chi^2_\nu$.\footnote{The NSS pipeline adds an astrometric jitter in quadrature to the epoch uncertainties until $F_2=0$ (74\% of its \texttt{Orbital} solutions) and multiplies the CCD uncertainties by the transit unit-weight error (TUWE) when this exceeds 1.1 (1.5\%; \citealt{Arenou2026Doc}, Sections~11.1.3.2 and 11.2.4.3.1). The exoplanet pipeline fits a jitter term in every model \citep{Sahlmann2026}. The TUWE measures the scatter of the CCD measurements about their transit mean, so it does not capture errors shared by all CCDs of a transit. For NSS orbits, its median is 0.96, compared to 1.06 for our $k$, and the two are nearly uncorrelated.}

Figure~\ref{fig:epoch-scale} shows $k$ and the resulting typical epoch uncertainty. For most sources, $k$ is close to 1: the median is 1.05, and 90\% of sources have $1.01<k<1.10$. $k$ is larger for bright sources, especially very red and very blue ones, reaching $\approx3$--7 for the reddest sources with $11<G<13$. For the saturated stars with $G<6$, $k\approx2$--3 at $3<G<5$ and $\approx5$ at $5<G<5.5$, where the formal epoch uncertainties drop abruptly from 0.11 to 0.04\,mas, and the rescaled epoch uncertainties are $\approx0.1$--0.3\,mas. After rescaling, the typical epoch uncertainty is $\approx0.05$\,mas at $G<13$, 0.10\,mas at $13<G<16$, 0.27\,mas at $16<G<18$, 0.78\,mas at $18<G<20$, and 2.2\,mas at $20<G<21$. We denote the median of $\tilde{\sigma}_i$ over all epochs of a given source by $\tilde{\sigma}$.

\subsection{Astrometric triage}
\label{sec:triage}

We begin by fitting the epoch-averaged astrometry of each source with a five-parameter single-star solution. We calculate the reduced $\chi^2$ of this fit, $\chi_{\nu,5}^{2}=\chi_{5}^{2}/\left(N_{{\rm ep}}-5\right)$, where $\chi^2_5$ is the sum of the squared AL residuals weighted by $1/\tilde{\sigma}_i^2$. Because $k$ is the same for all epochs of a source, this is the fit of Equation~(\ref{eq:formal-chi2}), and $\chi^2_{\nu,5}=\chi^2_{\nu,{\rm formal}}/k^2$.

Bright red stars, particularly M dwarfs, show time-variable offsets of up to 0.3\,mas between the positions measured by {\it Gaia}'s two telescopes -- large compared to their epoch uncertainties. Left uncorrected, these offsets degrade the fits, such that genuine orbits fail our goodness-of-fit cut. We therefore use a template to correct for these color-dependent offsets when a source shows strong evidence for them and has at least 20 accepted transits  (Appendix~\ref{app:al-template}).

We attempt to fit an orbital solution to all sources with $\chi_{\nu,5}^{2} > 1.30$. Through injection and recovery tests, we found that sources below this threshold have a negligible chance of ultimately receiving an orbital solution passing our significance cuts. On average, this cut is comparable to a cut of \texttt{ruwe > 1.02}, where the threshold for \texttt{ruwe} is lower than the threshold for $\chi_{\nu,5}^{2}$ because \texttt{ruwe} is the square root of a reduced $\chi^2$ and is calculated from the CCD-level data before averaging.\footnote{If \texttt{ruwe} were computed from the transit-level data, the equivalent threshold would be $\sqrt{1.30}\approx1.14$. But each of the $N_{\rm CCD}\approx8$ CCD-level measurements in a transit has $\sqrt{N_{\rm CCD}}$ times the uncertainty of the transit average, so excess scatter shared by all CCDs of a transit, such as a photocenter shift, is diluted: $\texttt{ruwe}^2\approx1+(\chi^2_{\nu,5}-1)/N_{\rm CCD}$, or $\texttt{ruwe}\approx1.02$ for $\chi^2_{\nu,5}=1.30$.} We found a cut on $\chi_{\nu,5}^{2}$ to be somewhat more effective than a cut on \texttt{ruwe}, because $\chi_{\nu,5}^{2}$ is calculated from rescaled epoch-level astrometric uncertainties. The relation between \texttt{ruwe} and $\chi_{\nu,5}^{2}$ varies somewhat with color and magnitude, likely due primarily to CCD-level covariances.

Of the 1,599,979,776 sources for which we calculate a five-parameter solution, $\approx$27\% have $\chi_{\nu,5}^{2} > 1.30$ and are fit with astrometric orbits.

\subsection{Orbital fits}
\label{sec:orbits}
We fit orbital solutions using \texttt{gaiamock} \citep{El-Badry2024}. The standard solution has 12 free parameters:

\begin{itemize}
    \item Five single-star parameters: position offsets, $\Delta\alpha^*$ and $\Delta\delta$,  proper motions, $\mu_{\alpha}^*$ and $\mu_{\delta}$, and parallax, $\varpi$.
    \item Four Thiele-Innes elements, $A$, $B$, $F$, and $G$, which describe the size and orientation of the photocenter orbit.
    \item Three nonlinear parameters: orbital period, $P_{\rm orb}$, eccentricity, $e$, and periastron phase, $\phi = 2\pi T_p/P_{\rm orb}$, where $T_p$ is the periastron time relative to J2017.5.
\end{itemize}

The model predicts the AL displacement at epoch $i$ as
\begin{equation}
 \begin{split}
  \eta_{{\rm orb},i} = \eta_{5,i} &+ (B X_i + G Y_i)\sin\psi_i \\
  &+ (A X_i + F Y_i)\cos\psi_i ,
 \end{split}
 \label{eq:orbit-model}
\end{equation}
where
\begin{equation}
 \begin{split}
  \eta_{5,i} = {} & (\Delta\alpha^* + \mu_{\alpha}^* t_i)\sin\psi_i \\
  & + (\Delta\delta + \mu_\delta t_i)\cos\psi_i + \varpi f_{\varpi,i}
 \end{split}
 \label{eq:five-par}
\end{equation}
is the five-parameter single-star model and $f_{\varpi,i}$ is the AL parallax factor. $X_i = \cos E_i - e$ and $Y_i = \sqrt{1-e^2}\,\sin E_i$ are the elliptical rectangular coordinates, where the eccentric anomaly $E_i$ solves Kepler's equation, $E_i - e\sin E_i = 2\pi t_i/P_{\rm orb} - \phi$ \citep[e.g.,][]{Murray1999}.

Equation~(\ref{eq:five-par}) assumes linear motion. For nearby stars with large radial velocities, the changing distance curves the path on the sky and changes the parallax during the DR4 baseline (``perspective acceleration''; \citealt{Hernandez2026}). We subtract this effect, to second order, from the epoch positions of the 132 fitted sources for which it changes $\chi^2$ by more than 1 after a five-parameter fit, using the DR4 parallax, proper motion, and radial velocity.\footnote{The AL displacement is $-\tau\mu_r[\tau(\mu_{\alpha}^*\sin\psi+\mu_\delta\cos\psi)+\varpi f_\varpi]$, where $\mu_r=v_r\varpi/A_u$ and $\tau$ is the time since J2017.5. We use \texttt{rv\_used\_in\_astrometry}, the radial velocity adopted in the DR4 astrometric solution, where it is nonzero, and otherwise \texttt{radial\_velocity} if its uncertainty is below 5\,km\,s$^{-1}$. Without this correction, the catalog would include spurious long-period orbits for Kapteyn's star and 61\,Cyg\,B. See \citet{GaiaCollaboration2026nearest} for further discussion. }

We search for the combination of $(P_{\rm orb}, e, \phi)$ that minimizes $\chi^2_{\rm orb}$, the $\chi^2$ of the 12-parameter astrometric orbital solution, calculated with the rescaled uncertainties $\tilde{\sigma}_i$. For each set of $(P_{\rm orb}, e, \phi)$, the other 9  parameters are linear and are solved via linear least squares. We calculate the photocenter semimajor axis, $a_0$, from the Thiele-Innes elements. We search periods between $P_{\rm min}$ and $10^4$\,d. Short-period orbits are only detectable for nearby sources, so we set $P_{\rm min}=1$\,d if the five-parameter parallax exceeds 2\,mas  with $\varpi/\sigma_\varpi>5$, and $P_{\rm min}=10$\,d otherwise. Here and throughout, we correct parallaxes for the DR4 parallax zeropoint by subtracting the \texttt{tentative\_parallax\_bias} given for each source in \texttt{gaia\_source} \citep{Lindegren2026}. DR4 provides no \texttt{tentative\_parallax\_bias} for 19,705 of the solutions in our catalog (0.48\%). For these, we adopt the median bias of the catalog solutions that have one in the same $0.25\times0.25$\,mag cell of $G$ and $G_{\rm BP}-G_{\rm RP}$. The median adopted bias is $-0.058$\,mas.

At the best fit, we calculate the covariance matrix of all 12 parameters from the curvature of the $\chi^2$ surface. We calculate the Jacobian $J$ of the normalized residuals, $(\eta_i-\eta_{{\rm orb},i})/\tilde{\sigma}_i$, with respect to the fitted parameters by central finite differences, and approximate the Hessian matrix of $\chi^2$ as $2J^{\rm T}J$, which gives the covariance matrix, $(J^{\rm T}J)^{-1}$. Because the linear and nonlinear parameters are treated together, the uncertainties of the Thiele-Innes elements include the effect of the uncertainties of $P_{\rm orb}$, $e$, and $\phi$. We scale the covariance matrix by a factor that depends on the goodness of fit, which is within 4\% of unity for solutions that pass the basic cuts (see \citealt{El-Badry2024}), and propagate it to $a_0$ and the other Campbell elements to first order. These uncertainties assume that $\chi^2$ is quadratic near its minimum. This assumption can fail when the period is comparable to or longer than the observing baseline (Section~\ref{sec:long-period}).

From $a_0$ and the parallax, we calculate the astrometric mass function,
\begin{equation}
 f_m = \left(\frac{a_0}{\varpi}\right)^3
 \left(\frac{P_{\rm orb}}{1\,{\rm yr}}\right)^{-2} M_\odot ,
 \label{eq:fm}
\end{equation}
using the parallax corrected for its zeropoint. Most astrophysical binaries have $f_m \lesssim 1\,M_\odot$.  Applying the zeropoint is very important for distant sources: because $f_m\propto\varpi^{-3}$, neglecting it will overestimate $f_m$ significantly at large distances. However, the uncertainty of the zeropoint is only 2--6\,$\mu$as for individual sources with $G\leq19$ \citep{Lindegren2026}, which changes $f_m$ by less than 5\% for 98\% of our catalog.

The fitting routines in \texttt{gaiamock} have been updated significantly since they were described by \citet{El-Badry2024}, improving the robustness and speed of the optimizer. The original version searched for the best $(P_{\rm orb}, e, \phi)$ with adaptive simulated annealing \citep{Ingber1989}, a stochastic algorithm. We now use a deterministic search that runs many local optimizations from carefully chosen starting points. The search proceeds in four steps:

\begin{enumerate}
    \item {\it Periodogram:} For a circular orbit, $e=0$, and changes in $\phi$ can be absorbed by the Thiele-Innes elements, so $\chi^2$ depends only on $P_{\rm orb}$. We calculate a periodogram of $\chi^2$ for circular orbits at $\approx 1100$ trial periods between $P_{\rm min}$ and $10^4$\,d, with a spacing of at most $1/(5T)$ in frequency and 2\% in period, where $T$ is the observing baseline.
    \item {\it Candidate periods:} We select $\approx 80$ periods to investigate further:
    \begin{enumerate}
        \item the 12 deepest minima of the periodogram;
        \item frequencies offset by $\pm 0.5/T$, $\pm 1/T$, and $\pm 2/T$ from each of the four deepest minima, since the best-fit frequency of an eccentric orbit can differ slightly from that of a circular orbit;
        \item periods 2 and 3 times longer than those of the four deepest minima, since the periodogram of an eccentric orbit can have its deepest minimum at a fraction of the true period;
        \item 40 logarithmically spaced periods between $T/4$ and $10^4$\,d, separated by 8\%, where the minima are broad.
    \end{enumerate}
    \item {\it Eccentric orbits:} At each candidate period, we evaluate $\chi^2$ on a grid of $e$ and $\phi$ and identify the best eccentric orbit. The grid consists of $e=0.2$, 0.4, 0.6, 0.8, and 0.95, with 36 values of $\phi$ uniformly spaced between 0 and $2\pi$ for candidates from steps 2(a), 2(b), and 2(c), and 18 for those from step 2(d).
    \item {\it Local optimization:} We run Levenberg--Marquardt optimization \citep{Levenberg1944, Marquardt1963} starting from circular orbits at the eight deepest minima of the periodogram, and from the 12 best eccentric orbits from step 3. We then refine the best solution with a Nelder--Mead search \citep{NelderMead1965}. These optimizations are carried out in $(\ln P_{\rm orb},\, e\cos\phi,\, e\sin\phi)$, which avoids the degeneracy of $\phi$ at $e=0$.
\end{enumerate}

We tested this search strategy, as well as the older simulated annealing search, on a simulated dataset of 3000 binaries with DR4-like epoch astrometry. The simulated systems have $10<P_{\rm orb}/{\rm d}<5000$, $0<e<0.95$, with $a_0$ ranging from 0.5 to 50 times $\tilde{\sigma}$. In 31\% of cases, the new version found a solution whose $\chi^2$ is lower by more than 1 than that of the original version; the reverse occurred in 0.4\% of cases. Of 901 mock binaries whose orbits are well constrained, with $a_0/\sigma_{a_0}>10$, the new version recovered all 901, while the original version recovered 783. These tests somewhat overstate the failures of the old version, because all 118 orbits it missed have $P_{\rm orb}<100$\,d, and binaries with such short periods are only rarely detectable with astrometry. Nevertheless, the new search represents a real improvement in robustness.

The new version is also faster due to several algorithmic improvements:

\begin{itemize}
    \item {\it Kepler solver:} We solve Kepler's equation using the method of \citet{RaposoPulido2017}, borrowed from \texttt{orvara} \citep{Brandt2021}, which does not require calculating trigonometric functions for each epoch.
    \item {\it Approximate grid search:} When searching the grid of $e$ and $\phi$, we estimate $\chi^2$ by interpolating tabulated solutions to Kepler's equation, and then solve it exactly for only the 12 best points at each period.
    \item {\it Analytic derivatives:} The Levenberg--Marquardt steps use analytic derivatives of the residuals that account for the dependence of the best-fit linear parameters on $(P_{\rm orb}, e, \phi)$ \citep{Golub1973}.
    \item {\it Projecting out the single-star model:} Five columns of the design matrix, corresponding to the position offsets, proper motions, and parallax, do not depend on $(P_{\rm orb}, e, \phi)$. Once per source, we calculate an orthonormal basis for the space spanned by these columns and subtract the projection of the data onto it, which is equivalent to fitting a single-star model. For each $(P_{\rm orb}, e, \phi)$, we subtract the same projection from the remaining four columns, which leaves a $4\times4$ linear system for the Thiele-Innes elements. This yields the same $\chi^2$ as solving for all nine or ten linear parameters simultaneously.
\end{itemize}

Thanks to these improvements, a single $\chi^2$ evaluation is now about 10 times faster than in the original code described by \citet{El-Badry2024}. A typical fit requires $\approx 3\times10^3$ exact and $\approx 1.1\times10^4$ approximate evaluations of $\chi^2$, compared to $\approx 7.5\times10^4$ exact evaluations in the original version. For the mock binaries described above, the new version is about 150 times faster than the original version. Fitting a single source on one core on a laptop typically takes 10 ms. It was therefore possible to fit 433 million sources with orbital solutions on a few 64-core nodes in only a few hours, at a total computing cost of about 25 USD.

\subsection{Outlier epochs}
\label{sec:clipping}

The filters described in Section~\ref{sec:filtering} remove CCD measurements that disagree with other measurements in the same transit, but not errors shared by all CCDs within a transit. A single outlier epoch can pull the fit to a wrong period or make an otherwise good orbital solution fail our goodness-of-fit cuts. We mitigate the effects of outliers using the outlier-clipping option in \texttt{gaiamock}, which clips up to three outlier epochs per source.

Clipping begins with an orbit-independent outlier screening in which we flag epochs that disagree strongly with other epochs taken within a few hours, or with a smooth model of the  source's motion. We then fit an orbit to the remaining epochs and keep epochs with normalized residuals $|z_i|=|\eta_i-\eta_{{\rm orb},i}|/\tilde{\sigma}_i<4s$, where $s=\max\left(1,\,1.4826\,{\rm median}|z_i|\right)$ is a robust estimate of the scatter of the residuals. If this changes the set of surviving epochs, we repeat the orbit search on the new set, up to four times. Epochs removed in early iterations can return if they fit a later orbit. If more than three epochs would be removed, or fewer than 20 would remain, we use the fit to all epochs instead, as a source whose orbit requires removing many epochs is more likely to have corrupted astrometry than to be a binary with a few outliers.

All subsequent fits and quality diagnostics use only the surviving epochs. For Gaussian noise with accurate uncertainties, an epoch exceeds $4\sigma$ with probability $6\times10^{-5}$, so about 0.6\% of sources with 100 epochs should have one epoch removed by chance. In the final catalog, 6.1\% of solutions have at least one epoch clipped, so outliers are much more common than expected due to white noise.

\section{Quality cuts}
\label{sec:quality}

The fit returns a best-fit solution for all sources where an astrometric orbit is attempted. Most of these solutions are not real orbits, but are the result of noise, astrometry biased by close companions, or other systematics. Spurious solutions concentrate at $f_m>1\,M_\odot$ and $P_{\rm orb}<300$\,d, most of them at periods tied to the scanning law. %
Of course, not all such orbits are spurious: Gaia BH1 \citep{El-Badry2023BH1, Chakrabarti2023}, the first BH discovered with {\it Gaia} data, lies in this region, with a period close to the scanning-law harmonic of 182.6\,d. We therefore design cuts that remove as many spurious solutions as possible while retaining real orbits.

We select reliable solutions in three steps: basic cuts on significance and goodness of fit (Section~\ref{sec:basic-cuts}), a test of whether the signal can be explained by a scan-angle-dependent centroid bias (Section~\ref{sec:scan-test}), and a test of whether the period is uniquely determined by the data (Section~\ref{sec:runner-up}). Finally, we sample from the posteriors of surviving long-period solutions with $P_{\rm orb}>1000$\,d, flagging systems with poorly constrained orbits (Section~\ref{sec:long-period}). We also flag solutions with high reduced $\chi^2$, solutions at periods tied to the scanning law, solutions with low-significance parallaxes at short periods, and solutions that are not robust to removing part of the data or show signs of blending (Section~\ref{sec:flags}).

\subsection{Basic cuts}
\label{sec:basic-cuts}

We apply the basic cuts in order to the 433,278,367 fitted solutions. They require
\begin{enumerate}
 \item a valid covariance matrix and a solution away from the edges of the search domain,
 $1.0001\,P_{\rm min}<P_{\rm orb}<9999$\,d and $e<0.9899$, which leaves 89,048,729 solutions;
 \item $a_0/\sigma_{a_0}>5$, which removes 65,630,770 solutions;
 \item $\varpi/\sigma_\varpi>5$, which removes a further 14,556,209;
 \item $\chi^2_{\nu}=\chi^2_{\rm orb}/(N_{\rm ep}-n_{\rm par})<2$, with $n_{\rm par}=12$ for normal Keplerian fits, which removes a further 2,721,666.
\end{enumerate}

These cuts leave 6,140,084 solutions. Figure~\ref{fig:funnel} shows their magnitude and period distributions. The requirement of $a_0/\sigma_{a_0}>5$; i.e. a significant detection of the astrometric orbit, shifts the peak of the magnitude distribution from $G \approx 20$ to $G\approx 16$, as most faint sources have too large epoch-level astrometric uncertainties to yield well-constrained orbits. The cuts reduce the number of spurious solutions at short periods by more than a factor of 10, but still leave a large number of them, particularly in narrow period bands related to the scanning law.

\begin{figure*}[!t]
\centering
\includegraphics[width=\textwidth]{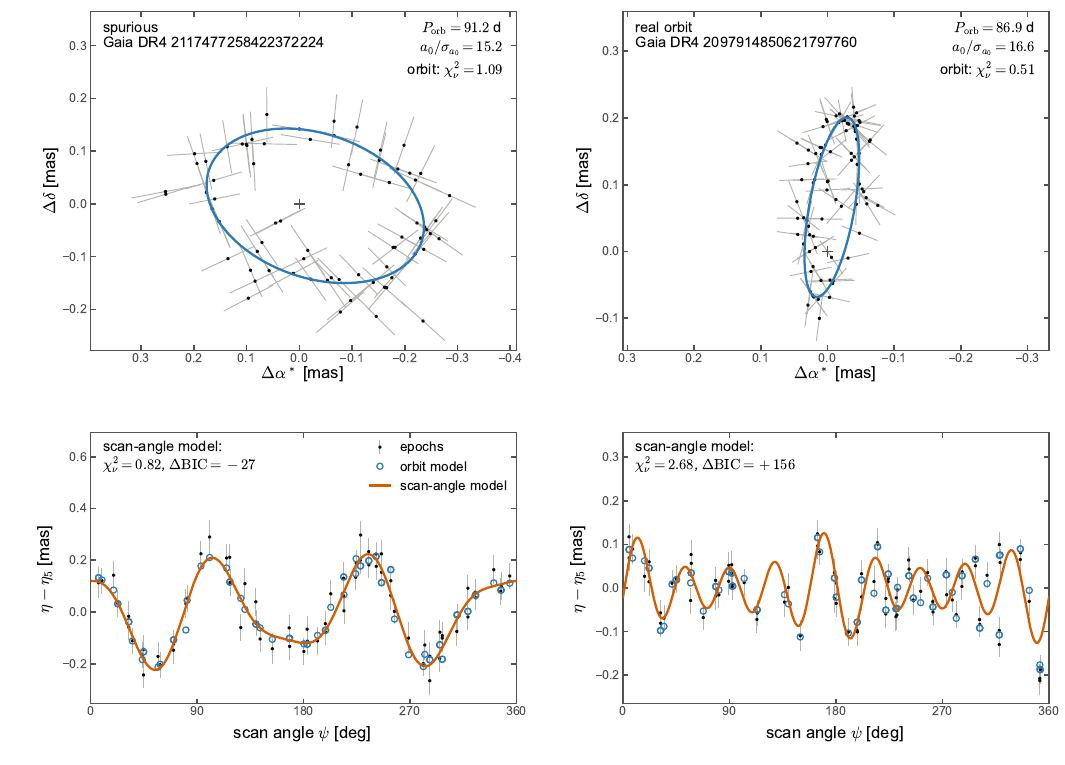}
\caption{Epoch astrometry of a spurious solution (left) and a real orbit (right) with similar $a_0/\sigma_{a_0}$. The two sources are close on the sky and thus are observed at similar scan angles. Top: fitted photocenter orbits. Both orbits fit the data well. Bottom: AL displacements $\eta$ minus the five-parameter term, $\eta_5$, of the best scan-angle model (Section~\ref{sec:scan-test}). Curves show the scan-angle models (harmonics 3 and 5 on the left, 3--9 on the right), and open circles show the orbit models. The spurious signal is better-fit by a scan angle model than an orbit; the opposite is true for the real orbit. }
\label{fig:scan-example}
\end{figure*}

\subsection{Scan-angle tests}
\label{sec:scan-test}

Centroid biases that depend on the scan angle $\psi$ can produce periodic signals that resemble an orbit \citep[e.g.][]{Holl2023}. Such biases are most commonly the result of marginally resolved pairs. We filter out such spurious orbits by searching for signals that depend strongly on scan angle.

For each solution, we compare two types of models: the best-fit orbital model (Equation~\ref{eq:orbit-model}), and a set of ``scan angle'' models, which replace the orbit in Equation~(\ref{eq:orbit-model}) with odd harmonics\footnote{Only odd harmonics are included because a centroid bias caused by a companion at a fixed position angle changes sign when the scan direction reverses ($\psi\to\psi+180^\circ$).} of the scan angle. This approach is closely inspired by that used in the DR4 NSS and exoplanet pipelines. With harmonic 3 alone,
\begin{equation}
 \eta_{{\rm scan},i}(3) = \eta_{5,i} + c_3\cos 3\psi_i + s_3\sin 3\psi_i ,
 \label{eq:scan3}
\end{equation}
and with harmonics 3 and 5,
\begin{equation}
\begin{aligned}
 \eta_{{\rm scan},i}(5) = \eta_{5,i} &+ c_3\cos 3\psi_i + s_3\sin 3\psi_i \\
 &+ c_5\cos 5\psi_i + s_5\sin 5\psi_i .
\end{aligned}
 \label{eq:scan5}
\end{equation}
The models $\eta_{\rm scan}(7)$ and $\eta_{\rm scan}(9)$ add harmonics 7 and 9 in the same way. All parameters of the scan models are linear. We do not include a $h=1$ term, which would be absorbed in the position offsets in $\eta_5$.

We fit all models with the rescaled uncertainties $\tilde{\sigma}_i$ and compute the Bayesian information criterion, ${\rm BIC} = \chi^2 + n_{\rm par}\ln N_{\rm ep}$. For most fits (those without the correction described in Appendix~\ref{app:al-template}), $n_{\rm par}=12$ for the orbital model, and $n_{\rm par}=7$, 9, 11, and 13 for the scan angle models with $h_{\max}=3$, 5, 7, and 9. We then define
\begin{equation}
 \Delta{\rm BIC} = \min_{h_{\max}\in\{3,5,7,9\}} {\rm BIC}_{\rm scan}(h_{\max})
 - {\rm BIC}_{\rm orb} ,
\end{equation}
so that positive values favor the orbital model. We use $\Delta{\rm BIC}_3$ to denote the same quantity calculated with $\eta_{\rm scan}(3)$ alone.

Figure~\ref{fig:scan-example} compares a solution rejected by this test with a real orbit of similar significance in the same region of the sky. Both are fit well by an orbit, and the two fitted orbits look similar. However, the AL displacements of the spurious solution are a smooth function of scan angle. Harmonics 3 and 5 describe them with three fewer parameters than the orbit, giving $\Delta{\rm BIC}=-27$. The best-fit period, 91.2\,d, is close to 1\,yr/4, one of the periods tied to the scanning law (Section~\ref{sec:flags}). The source has \texttt{ipd\_gof\_harmonic\_amplitude} $=0.95$, which suggests a marginally resolved pair. In contrast, no combination of harmonics up to 9 fits the displacements of the real orbit ($\Delta{\rm BIC}=+156$). %

In some cases, the scan model can mimic long-period orbits. Using simulations, we find that harmonics 5 and 7, sampled at {\it Gaia}'s cadence, can vary slowly enough to resemble an orbit with $P_{\rm orb}\gtrsim1400$\,d. This occurs most strongly near the ecliptic poles, where the scan angle advances by about one turn per year and a source is observed every $\approx$31\,d. We find that harmonics 3--7 can absorb most of the signal of such an orbit, but little of the signal for shorter periods. Harmonic 3 alone can absorb only 1--2\%. We therefore use $\Delta{\rm BIC}_3$ for $P_{\rm orb}>1000$\,d.

\subsection{Alternate solutions}
\label{sec:runner-up}

The period search (Section~\ref{sec:orbits}) returns, in addition to the best-fit solution, the best solution whose period differs from the best-fit period by more than 5\%. We call this the ``alternate solution'' and define
\begin{equation}
 \Delta\chi^2_{\rm alt} = \chi^2_{\rm alt} - \chi^2_{\rm orb},
\end{equation}
where $\chi^2_{\rm alt}$ is the total $\chi^2$ of the alternate solution.

If the alternate solution lies within the uncertainty of the adopted period, the two solutions belong to the same broad $\chi^2$ minimum. If not, the data allow two different orbits, and the orbit is not uniquely constrained unless  $\Delta\chi^2_{\rm alt}$ is large. We call the alternate solution {\it distinct} if $|P_{\rm alt}-P_{\rm orb}|\geq3\sigma_{P_{\rm orb}}$ and, for $P_{\rm orb}>1000$\,d, also $P_{\rm alt}<P_{\rm orb}/2$. The second condition is needed because for $P_{\rm orb}>1000$\,d, the $\chi^2$ surface is often nearly flat toward longer periods. The alternate solution then lies at more than twice the adopted period, often at the $10^4$\,d limit of the search, with $\Delta\chi^2_{\rm alt}\sim 1$. This does not indicate a competing orbit, but it does mean that the adopted period is effectively a lower limit, which the posterior sampling described in  Section~\ref{sec:long-period} flags. For $P_{\rm orb}<1000$\,d, the alternate solution is almost never within $3\sigma_{P_{\rm orb}}$ of the adopted period.

\subsection{Adopted cuts}
\label{sec:rules}

A solution that passes the basic cuts is retained if it satisfies
\begin{equation}
\begin{aligned}
 P_{\rm orb}\leq1000\,{\rm d}:&\quad \Delta{\rm BIC}\geq10 \ \ {\rm and}\ \
 \Delta{\rm BIC}+\Delta\chi^2_{\rm alt}\geq90 ,\\
 P_{\rm orb}>1000\,{\rm d}:&\quad \Delta{\rm BIC}_3\geq10 ,
\end{aligned}
\label{eq:rule}
\end{equation}
and, at any period, $\Delta\chi^2_{\rm alt}\geq5$ whenever the alternate period is distinct. Sources that satisfy these cuts, the basic cuts, and the absolute-magnitude cut below enter the catalog.

\begin{figure*}[!t]
\centering
\includegraphics[width=\textwidth]{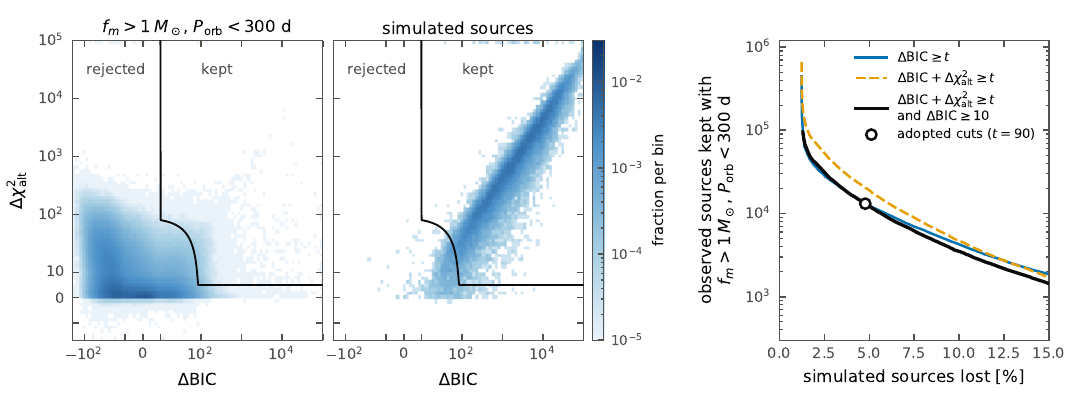}
\caption{Motivation for the cuts in Equation~\ref{eq:rule} for $P_{\rm orb}\leq1000$\,d. Left: observed sources with $f_m>1\,M_\odot$ and $P_{\rm orb}<300$\,d, which are mostly spurious. Middle: simulated sources whose fitted period is correct. The black line marks the adopted cuts (Equation~\ref{eq:rule}). Axes are linear between $-10$ and 10 and logarithmic outside this range. Right: tradeoff between completeness and purity. Each curve shows, as its threshold $t$ varies, the number of observed sources with $f_m>1\,M_\odot$ and $P_{\rm orb}<300$\,d (representing spurious solutions) that pass against the fraction of simulated sources that fail. All curves include the floor $\Delta\chi^2_{\rm alt}\geq5$. The white dot marks Equation~\ref{eq:rule}.}
\label{fig:rules}
\end{figure*}

These cuts are motivated by simulations and are designed to filter out most spurious solutions while retaining most real solutions. Figure~\ref{fig:rules} shows their effects. In the left panel, we show observed sources with $f_m>1\,M_\odot$ and $P_{\rm orb}<300$\,d, which at this stage are mostly spurious. Most, but not all, of these solutions are filtered out by the adopted cuts. The middle panel shows simulated sources (Section~\ref{sec:completeness}), most of which pass the cut. The right panel shows the tradeoff between completeness and purity for a range of possible cuts; the white dot shows Equation~\ref{eq:rule}.

Applied to all solutions that pass the basic cuts, these cuts retain 67.5\%. They reduce the number of solutions with $f_m>1\,M_\odot$ and $P_{\rm orb}<300$\,d (representing mostly spurious solutions) from 1,485,570 to 13,125 and remove the excess of solutions in several period stripes associated with the scan angle. The simulated binaries allow us to assess how many real orbits the cuts remove. Of the injected orbits with $10<P_{\rm orb}<1500$\,d that pass the basic cuts with the correct period, the catalog cuts remove 4.4\%. Most of these are weakly constrained solutions: the cuts remove 21\% of the orbits with $a_0/\sigma_{a_0}<10$, 1.4\% of those with $10<a_0/\sigma_{a_0}<20$, and 0.1\% with $a_0/\sigma_{a_0}>20$.

Finally, we remove 291 solutions whose fitted parallax implies $M_G=G+5\log_{10}(\varpi_{\rm fit}/100\,{\rm mas})\geq22$. No reliable DR4 source is this faint \citep[e.g.][]{GaiaCollaboration2026msbottom}.Most of the solutions rejected by this cut are faint sources (median $G\approx 20.8$) with few transits whose epoch astrometry mixes measurements of two or three stars $0.2$--$1.4''$ apart. The orbit absorbs the jumps between them with parallaxes and photocenter orbits of hundreds to thousands of mas.

\subsection{Poorly constrained long-period orbits}
\label{sec:long-period}

When the orbital period is longer than the $\approx 5.5$\,yr DR4 baseline, the data cover less than one orbit, and the $\chi^2$ surface is often nearly flat toward long periods. The Gaussian uncertainties from the Hessian matrix (Section~\ref{sec:orbits}) can be significantly underestimated in this regime. The affected sources are mostly real binaries, but their fitted $P_{\rm orb}$ and $a_0$ are typically too small, and many have spuriously low $f_m$.

The effect of such sources first became apparent to us due to a narrow peak in the orbital period distribution near 1800\,d, just below the baseline (Figure~\ref{fig:fm-porb-flags}, top left). The injected binaries of Section~\ref{sec:injections} show the same peak in their fitted periods, but not in their true periods. Most of the excess consists of orbits whose true periods are longer, by a median factor of 2.1. We defined the \texttt{long-period} flag, which is described below, to filter out such orbits.

\subsubsection{Posterior sampling}

To identify long-period orbits with poorly constrained solutions, we sample from the posterior of $(P_{\rm orb}, e, \phi)$ for every catalog solution with $P_{\rm orb}>1000$\,d. The prior is uniform in $1/P_{\rm orb}$, $e$, and $\phi$. The period range is $1000-10^4$ d, extended to 0.7 and 2.5 times the best-fit $P_{\rm orb}$ where necessary. The likelihood is proportional to $\exp(-\chi^2/2)$, with the nine or ten linear parameters optimized\footnote{Optimizing rather than marginalizing the linear parameters amounts to a particular prior on the Thiele--Innes elements. Marginalizing them with flat priors would instead imply $p(a_0)\propto a_0^3$, which pushes poorly constrained solutions to the longest allowed periods and very large $a_0$.} at each $(P_{\rm orb}, e, \phi)$. We use adaptive importance sampling. For each posterior sample, we draw the linear parameters from their Gaussian distribution and calculate $a_0$, $\varpi$, and $f_m$. We define
\begin{equation}
 \left(\frac{a_0}{\sigma_{a_0}}\right)_{\rm samp} = \frac{a_{0,50}}{\left(a_{0,84}-a_{0,16}\right)/2} ,
 \label{eq:a0-sampled}
\end{equation}
where $a_{0,16}$, $a_{0,50}$, and $a_{0,84}$ are the 16th, 50th, and 84th percentiles of $a_0$.

\begin{figure*}[!t]
\centering
\includegraphics[width=\textwidth]{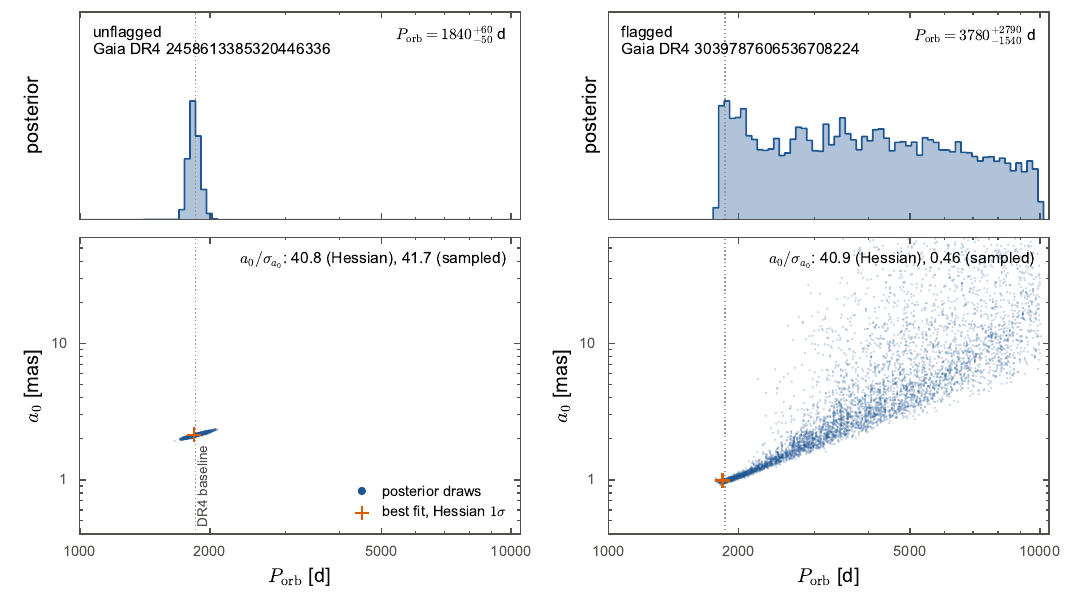}
\caption{Posteriors of two catalog solutions with nearly the same best-fit period and the same $a_0/\sigma_{a_0}\approx40$ according to the Hessian matrix. Left: a well-constrained orbit. Right: an orbit whose period and $a_0$ should only be regarded as lower limits, which has the \texttt{long-period} flag. Top: marginal posteriors of $P_{\rm orb}$; the values quoted are the 16th, 50th, and 84th percentiles listed in the catalog. Bottom: posterior draws of $a_0$ against $P_{\rm orb}$ (points), and the best fit with its $1\sigma$ uncertainties from the Hessian matrix (crosses). Dotted lines mark the time span of each source's epoch astrometry (5.1\,yr). The source on the right also has an NSS \texttt{Orbital} solution, with $P_{\rm orb}=1818\pm45$\,d.}
\label{fig:long-period-examples} %
\end{figure*}

Figure~\ref{fig:long-period-examples} shows the posterior samples of two catalog solutions that have nearly the same best-fit period and the same $a_0/\sigma_{a_0}\approx40$ according to the Hessian matrix. For the source in the left panel, sampling confirms the Hessian uncertainties: $(a_0/\sigma_{a_0})_{\rm samp}=42$ and $P_{\rm orb}=1838^{+59}_{-46}$\,d. For the source in the right panel, the data only set lower limits on $P_{\rm orb}$ and $a_0$. Longer periods with larger $a_0$ fit almost as well, and $e$ is poorly constrained for $P_{\rm orb}\gtrsim3000$\,d. This solution has $(a_0/\sigma_{a_0})_{\rm samp}=0.46$. DR4 also contains an NSS orbit for this source, with $P_{\rm orb}=1818\pm45$\,d and $a_0/\sigma_{a_0}=45$, similar to our best fit and its Hessian uncertainties.

\subsubsection{The \texttt{long-period} flag}

We set the \texttt{long-period} flag (bit 4 of \texttt{flag\_bits}, also given as the column \texttt{long\_period\_flag}) for solutions with $P_{\rm orb}>1000$\,d and $(a_0/\sigma_{a_0})_{\rm samp}<3$. We flag these solutions rather than removing them, because most are real binaries. Their best-fit $P_{\rm orb}$ and $a_0$ should not be used. For all solutions with $P_{\rm orb}>1000$\,d, we provide $(a_0/\sigma_{a_0})_{\rm samp}$, the 16th, 50th, and 84th percentiles of $P_{\rm orb}$, $a_0$, and $f_m$, and the 2.5th and 97.5th percentiles of $P_{\rm orb}$, which should be preferred over the uncertainties from the Hessian matrix.

\begin{figure*}[!t]
\centering
\includegraphics[width=\textwidth]{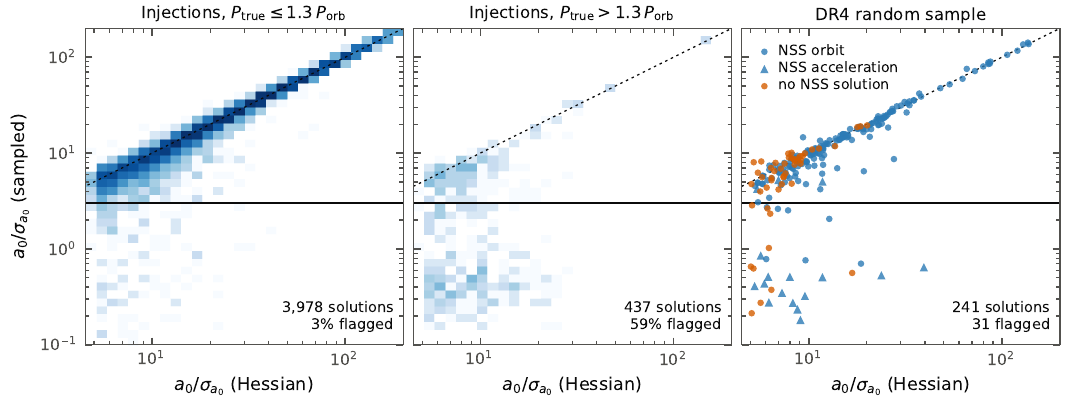}
\caption{Ratio of $a_0$ to its uncertainty from posterior sampling (Equation~\ref{eq:a0-sampled}) and from the Hessian matrix, for solutions with $P_{\rm orb}>1000$\,d that pass the catalog cuts. Left and middle: injected binaries (Section~\ref{sec:injections}) whose true period is shorter and longer than 1.3 times the fitted period (logarithmic color scale).  Right: catalog solutions of a random sample of DR4 sources, separated by NSS solution type. Solid lines mark the threshold below which we flag solutions with \texttt{long\_period\_flag}. Many, but not all, sources with this flag received acceleration solutions in DR4.}
\label{fig:sampled-a0}
\end{figure*}

We tested the flag with the injections of Section~\ref{sec:injections}. For 9.9\% of sources with fitted $P_{\rm orb} > 1000$\,d, the true period exceeds the fitted period by more than a factor of 1.3. These are the types of solutions we wish to exclude.

Figure~\ref{fig:sampled-a0} compares the sampled $a_0/\sigma_{a_0}$ to the values from the Hessian matrix. For good solutions with $a_0/\sigma_{a_0}>20$, the median ratio of the two is 1.00, with a middle 68\% range of 0.95--1.04. The flag is set for 59\% of solutions with  $P_{\rm true}/P_{\rm orb}>1.3$ and 3\% of the rest. The best-fit $a_0$ of flagged solutions is a median of 0.56 times the true value, compared to 1.00 for the others. The percentiles from sampling are much more reliable than the Hessian uncertainties. Among all injected binaries with fitted $P_{\rm orb}>1000$\,d, the 68\% (95\%) interval from sampling contains the true value for 65\% (92\%) of solutions.  For flagged solutions, these fractions are 13\% (22\%) and 66\% (88\%).

We also examined the catalog solutions of a random sample of 120,000 DR4 sources with \texttt{visibility\_periods\_used}~$>20$ and \texttt{ipd\_frac\_multi\_peak}~$<3$ (Figure~\ref{fig:sampled-a0}, right panel). The catalog contains 390 solutions for these sources, of which 241 have $P_{\rm orb}>1000$\,d. The flag is set for 31 of them: 14 of the 18 sources that have an acceleration solution but no orbital solution in the NSS catalog, 7 of the 173 with an NSS orbit, and 10 of the 50 with neither.

\subsection{Flags}
\label{sec:flags}

Some catalog solutions are likely spurious or poorly constrained, but could only be removed at the cost of also removing many real orbits. The catalog contains several flags to identify potentially problematic solutions. These are listed in Table~\ref{tab:flags} and stored as bits of the column \texttt{flag\_bits}. In total, 11.4\% of solutions have at least one flag set, while 88.6\% have none.

\begin{figure*}
\centering
\includegraphics[width=\textwidth]{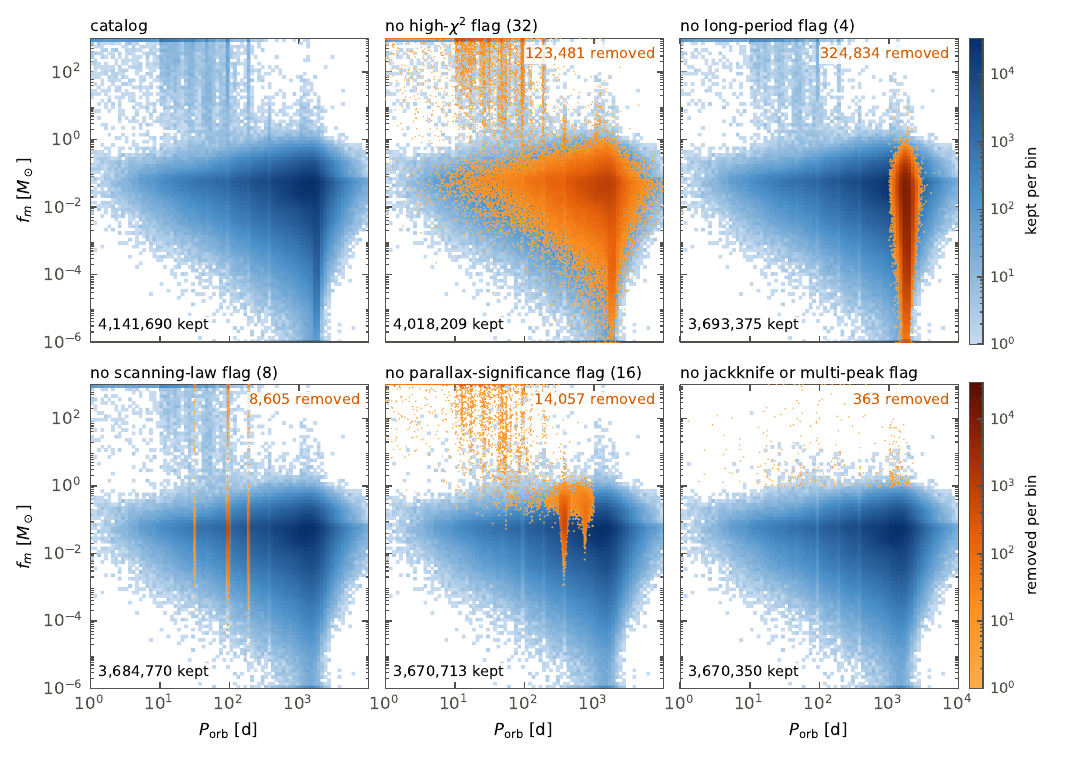}
\caption{Astrometric mass function and orbital period in the final catalog. Panels show sources removed by each of several sequential flags and quality cuts. Top left shows all solutions. The next five panels show the solutions that remain after removing, in turn, those with the high-$\chi^2$ flag (bit 32), the \texttt{long-period} flag (bit 4), the \texttt{scanning-law} flag (bit 8), the \texttt{parallax-significance} flag (bit 16), and the \texttt{jackknife} or \texttt{multi-peak} flag (bits 1 and 2). The bottom right panel shows the unflagged solutions. Blue shows the density of remaining solutions, and orange shows the density of the solutions removed by each flag. }
\label{fig:fm-porb-flags} %
\end{figure*}

\begin{table*}
\centering
\caption{Flags, stored as bits of \texttt{flag\_bits}, and the names we use for them. ``All'' counts the catalog solutions with each bit set, and the last column counts those that also have $f_m>1\,M_\odot$ and $P_{\rm orb}<300$ d, a region of parameter space where most sources are spurious.}
\label{tab:flags}
\begin{tabular}{rllrr}
\hline
Bit & Name & Condition & All & $f_m>1$, $P_{\rm orb}<300$\,d \\
\hline
1 & \texttt{jackknife} & $f_m>1\,M_\odot$, jackknife fraction $<0.7$ & 10,583 & 10,135 \\
2 & \texttt{multi-peak} & $f_m>1\,M_\odot$, \texttt{ipd\_frac\_multi\_peak} $\geq5$ & 3,462 & 3,326 \\
4 & \texttt{long-period} & $P_{\rm orb}>1000$\,d, $(a_0/\sigma_{a_0})_{\rm samp}<3$ & 334,001 & 0 \\
8 & \texttt{scanning-law} & $P_{\rm orb}$ in a scanning-law window & 9,736 & 1,291 \\
16 & \texttt{parallax-significance} & $\varpi/\sigma_\varpi\leq\max[5,\,500\,(P_{\rm orb}/{\rm d})^{-2/3}]$ & 21,745 & 11,982 \\
32 & high-$\chi^2$ & $1.5\leq\chi^2_\nu<2$ & 123,481 & 7,453 \\
\hline
any & & & 471,340 & 12,742 \\
\hline
\end{tabular}
\end{table*}

Figure~\ref{fig:fm-porb-flags} shows how the distribution of solutions in the $f_m$--$P_{\rm orb}$ plane changes as flags are applied in turn. Before any flags are applied, the $f_m$--$P_{\rm orb}$ plane divides into two primary clusters: a triangular region containing mainly real solutions, and a cloud of solutions with high $f_m$ and short $P_{\rm orb}$, preferentially clustered at periods related to the scan angle, containing mostly spurious solutions. A narrow overdensity is present at $P_{\rm orb} \approx 1800$\,d, extending down to very low mass functions. We discuss each flag below:

{\it The high-$\chi^2$ flag (bit 32):} We flag solutions with $1.5\leq\chi^2_\nu<2$ (Figure~\ref{fig:fm-porb-flags}, top middle). Such solutions in most cases correspond to real orbits, but $\chi^2_\nu > 1.5$ generally implies a formally poor fit and a mismatch between model and data (Figure~\ref{fig:gof-comparison}).

{\it The \texttt{long-period} flag (bit 4):} This flag (Section~\ref{sec:long-period}) marks solutions with $P_{\rm orb}>1000$\,d whose period and $a_0$ are poorly constrained. It removes more solutions than any other flag, most of them with $1700<P_{\rm orb}<2000$\,d and $f_m<1\,M_\odot$ (Figure~\ref{fig:fm-porb-flags}, top right).

{\it The \texttt{scanning-law} flag (bit 8):} The measured positions of partially resolved sources will depend on the scan angle. Because the {\it Gaia} scanning law is nearly periodic, such biases can produce spurious orbits at periods tied to the scanning law: combinations of the frequency of the 63\,d precession of the spin axis, 5.8\,yr$^{-1}$, and 1\,yr$^{-1}$ \citep[][Section~2.6]{Arenou2026}. In the \textsc{OpenOrbit} catalog, spurious solutions with $f_m>1\,M_\odot$ cluster most strongly near 1\,yr/4 and 1\,yr/2. We flag solutions with periods of 31.2--31.8, 90.0--92.7, 95.4--96.8, and 181.2--184.6\,d. These windows contain only 0.24\% of the catalog.

{\it The \texttt{parallax-significance} flag (bit 16):} We set this flag if
\begin{equation}
 \varpi/\sigma_\varpi \leq \max\left[5,\ 500\left(P_{\rm orb}/{\rm d}\right)^{-2/3}\right],
 \label{eq:plx-flag}
\end{equation}
where $\varpi/\sigma_\varpi$ is from the orbital solution. This is the general acceptance criterion of the NSS pipeline, which was tightened to $\max[7,\ 700\,(P_{\rm orb}/{\rm d})^{-2/3}]$ for the orbits published in DR4 \citep[][Appendix~B]{Arenou2026}. We use the weaker threshold to retain more real orbits with large $f_m$, since one of our primary goals is to search for binaries with high $f_m$. As discussed by \citet{Arenou2026}, since $f_m\propto(a_0/\varpi)^3P_{\rm orb}^{-2}$, Equation~(\ref{eq:plx-flag}) effectively sets an upper limit on $f_m$ at a given $a_0/\sigma_{a_0}$. For the typical ratio $\sigma_{a_0}\approx1.4\,\sigma_\varpi$, it flags solutions with $f_m\gtrsim[(a_0/\sigma_{a_0})/7]^3\,M_\odot$. Spurious solutions usually have large $f_m$ but only modest $a_0/\sigma_{a_0}$, so this flag is very effective at removing them. It removes 93\% of the solutions with $f_m>1\,M_\odot$ and $P_{\rm orb}<300$\,d that remain after the high-$\chi^2$, \texttt{long-period}, and \texttt{scanning-law} flags (Figure~\ref{fig:fm-porb-flags}, bottom middle). Most of the solutions with $f_m<1\,M_\odot$ that it flags have $330<P_{\rm orb}<400$\,d, where parallax and orbital motion are nearly degenerate and typical parallax uncertainties are large.

{\it The \texttt{jackknife} flag (bit 1):} Some spurious solutions are driven by a few corrupted epochs, or by a signal that is present in only part of the data. To identify such solutions, we divide the epochs into visibility periods and repeat the fit and cuts once per visibility period, each time leaving out that period's epochs. This approach is motivated by \citet{GaiaCollaboration2026BH}. We set the flag if fewer than 70\% of these refits recover the orbit, meaning that they pass the catalog cuts with a period within 0.05\,dex of the period fitted to all epochs. We use the $\chi^2_\nu<1.5$ cut for the jackknife refits of solutions below this threshold and $\chi^2_\nu<2$ for those with bit 32 set. Of the solutions with $f_m>1\,M_\odot$, 76\% fail. Among solutions with $f_m<1\,M_\odot$ and $\chi^2_\nu<1.5$, 6.5\% fail, and these failures are concentrated at low significance: 30\% of the solutions with $5<a_0/\sigma_{a_0}<7$ fail, compared to 1.2\% of those with $10<a_0/\sigma_{a_0}<20$. Most of these failures are likely real orbits which simply drop below our significance cuts when a visibility period is left out.
When we run the same test on the injected binaries described in Section~\ref{sec:completeness} that pass the catalog cuts at the correct period, 26\% of those with $5<a_0/\sigma_{a_0}<7$ fail. We therefore set the flag only for solutions with $f_m>1\,M_\odot$, where spurious solutions are more common and most solutions fail at every $a_0/\sigma_{a_0}$.

{\it The \texttt{multi-peak} flag (bit 2):} \texttt{ipd\_frac\_multi\_peak} is the percentage of transits in which the image parameter determination detected more than one peak, which usually indicates a close neighbor. We flag solutions with $f_m>1\,M_\odot$ and \texttt{ipd\_frac\_multi\_peak}~$\geq5$. This affects 25\% of the solutions with $f_m>1\,M_\odot$, compared to only 0.4\% of those with $f_m<1\,M_\odot$ and 6\% of random DR4 sources with the same brightness and coverage. The low fraction of good solutions with \texttt{ipd\_frac\_multi\_peak}~$\geq5$ reflects the fact that close neighbors lead to biased epoch astrometry if they are not modeled self-consistently. We do not flag solutions with $f_m<1\,M_\odot$, because they fail the jackknife test at about the same rate as injected binaries around stars with \texttt{ipd\_frac\_multi\_peak}~$\geq5$, suggesting that most are real.

The flags overlap substantially. Most solutions with the \texttt{jackknife} or \texttt{multi-peak} flag also have the \texttt{parallax-significance} flag, so these two flags remove only 363 additional solutions (Figure~\ref{fig:fm-porb-flags}, bottom right). %

\subsection{Catalog contents}
\label{sec:catalog}

The final \textsc{OpenOrbit} catalog contains 4,141,690 orbital solutions. For each solution, it provides the best-fit values and uncertainties of the fitted parameters and their covariance matrix, stored as correlation coefficients in the same format as the NSS tables. We also provide the Campbell elements ($a_0$, $i$, $\Omega$, $\omega$, and the time of periastron) with propagated uncertainties, $f_m$ (Equation~\ref{eq:fm}), the statistics used in the quality cuts ($\Delta{\rm BIC}$, $\Delta{\rm BIC}_3$, $\Delta\chi^2_{\rm alt}$, and the period of the alternate solution), the posterior percentiles for solutions with $P_{\rm orb}>1000$\,d (Section~\ref{sec:long-period}), and the flags (Section~\ref{sec:flags}). The columns \texttt{bh\_search} and \texttt{bh\_solid} mark the candidates of our BH search (Section~\ref{sec:bh}).

\section{Comparison to DR4 catalogs}
\label{sec:dr4-comparison}

\subsection{Astrometric orbits in DR4}
Astrometric orbits from two different pipelines were published in DR4, both based on the same epoch astrometry we use:

\begin{itemize}
    \item {\it NSS pipeline} \citep{Arenou2026Doc, Arenou2026}: Orbits were fit for 118.5 million sources, selected mainly by distance ($\varpi + 2\sigma_{\varpi} > 2$\,mas) and magnitude ($G<16.5$). Including the supplementary tables from a later reprocessing (suffix \texttt{\_supp}), there are 3.43 million solutions of type \texttt{Orbital}, 0.26 million of type \texttt{AstroSpectroSB1}, and 0.55 million of type \texttt{OrbitalPoorlyConstrained} ($a_0/\sigma_{a_0} < 5$). Solutions were required to have goodness of fit $F_2 < 25$ and $\varpi/\sigma_{\varpi} > \max\left[7, 700\,(P_{\rm orb}/{\rm d})^{-2/3}\right]$. Those with $P_{\rm orb} < 1$\,yr were also required to show no signs of blended images or scan-angle-dependent signals.
    \item {\it Exoplanet pipeline} \citep[][and Section~11.3 of \citealt{Arenou2026Doc}]{Sahlmann2026}: Astrometric orbits were fit for 5.8 million sources, almost all with $\varpi + \sigma_{\varpi} > 5$\,mas. This produced 0.15 million solutions, most of type \texttt{OrbitalAlternative}. Solutions were required to have $f_m < 0.5\,M_{\odot}$, a period that does not change significantly when scan-angle terms are added to the model, and a lower BIC than any model without an orbit.
\end{itemize}

Both input lists were selected using parallaxes from AGIS solutions, which do not include orbital motion. We refer to these as $\varpi_{\rm AGIS}$ and take them from \texttt{all\_source\_astrometry}, since the parallaxes in \texttt{gaia\_source} come from the NSS solution when they exist. We compare the \textsc{OpenOrbit} catalog only to the astrometric orbits, not to spectroscopic solutions, which are based on different data.

\subsection{Overlap between catalogs}
\label{sec:dr4-overlap}

\begin{figure*}[!t]
\centering
\includegraphics[width=\textwidth]{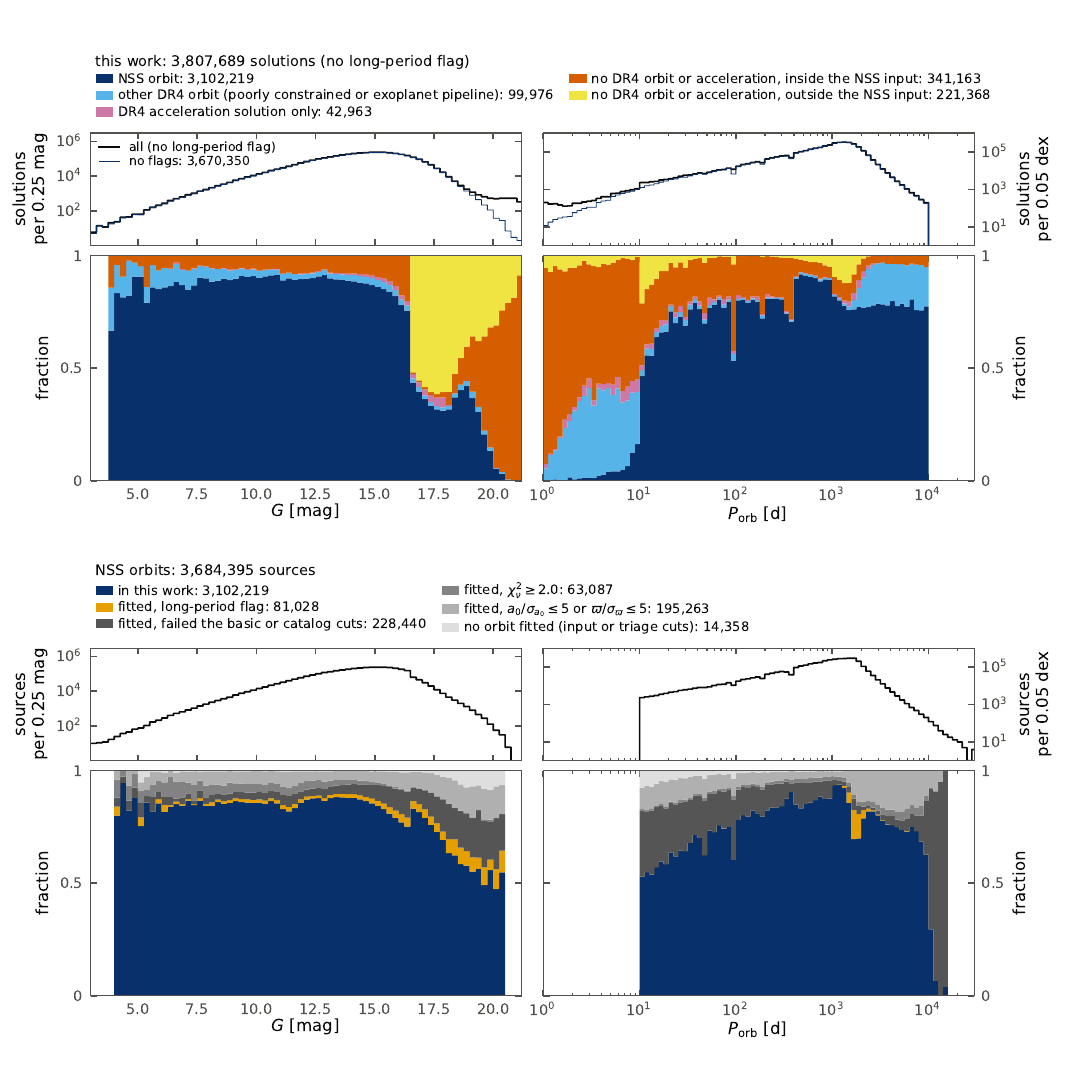}
\caption{Comparison of the \textsc{OpenOrbit} catalog with the astrometric orbits from the NSS pipeline, as a function of $G$ (left) and $P_{\rm orb}$ (right). Upper group: solutions in the \textsc{OpenOrbit} catalog without the \texttt{long-period} flag, divided according to their DR4 solution. Lower group: sources with an NSS orbit, divided according to the last step of our pipeline that they pass, with the NSS period on the right. The regimes in which the \textsc{OpenOrbit} catalog shows the largest gains compared to catalogs published in DR4 are sources with $G > 16.5$, which were not fit by the NSS pipeline unless they passed other cuts, and those with periods $P_{\rm orb} < 10$ d, because the NSS pipeline only searched down to periods of 10 d.  }
\label{fig:nss-comparison}
\end{figure*}

Figure~\ref{fig:nss-comparison} compares the \textsc{OpenOrbit} catalog with the NSS orbits. Here ``NSS orbit'' includes solutions of type \texttt{Orbital}, \texttt{AstroSpectroSB1}, \texttt{AstroSpectroSB2}, and \texttt{VIMO}, including those whose NSS period differs from ours (Section~\ref{sec:dr4-periods}).\footnote{The NSS orbits shown at $P_{\rm orb}<10$\,d are all of this kind: the NSS pipeline did not search below 10\,d \citep[][Section~11.2.5]{Arenou2026Doc}, so its periods for these sources are aliases.} ``Other DR4 orbit'' includes \texttt{OrbitalPoorlyConstrained} solutions and solutions from the exoplanet pipeline. We exclude solutions with the \texttt{long-period} flag, leaving 3,807,689 solutions. We consider two periods consistent if they differ by less than 5\% or by less than three times their combined uncertainty.

A majority of our solutions (81\%) have an NSS orbit, and nearly all of these have a period consistent with ours (Section~\ref{sec:dr4-periods}). Another 2.6\% have no NSS orbit but do have another DR4 orbital solution: either a poorly constrained NSS orbit (type \texttt{OrbitalPoorlyConstrained}, with $a_0/\sigma_{a_0}<5$), or an orbit from the exoplanet pipeline. A further 1.1\% have only an acceleration solution. The remaining 15\% (562,531 solutions) have no orbit or acceleration solution in DR4. About 60\% of these were in the NSS input samples, nearly all because they have $G<16.5$, and the rest were outside them. The latter make up most of our solutions at $G>16.5$. At $P_{\rm orb}<10$\,d, which the NSS pipeline did not search, most of our orbits either have no DR4 solution, were found only by the exoplanet pipeline, or have an NSS solution with an incorrect period.

Conversely, 84\% of the 3.68 million sources with NSS orbits are in the \textsc{OpenOrbit} catalog without the \texttt{long-period} flag, and another 2.2\% are in it with the flag. Most of the remaining NSS orbits fail our cuts on significance (5.3\%), goodness of fit (1.7\%), or our other cuts (6.2\%). 0.4\% were not fit with an orbit, in most cases because they are well-fit by a single-star model.

\begin{figure*}[!t]
\centering
\includegraphics[width=\textwidth]{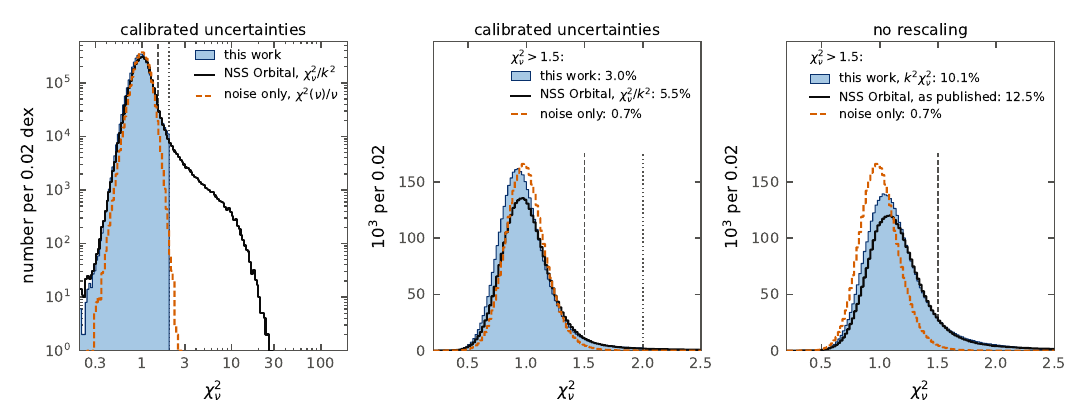}
\caption{Goodness of fit of the \textsc{OpenOrbit} catalog and of the NSS \texttt{Orbital} solutions. Left and middle: $\chi^2_\nu$ with our rescaled uncertainties, on logarithmic and linear axes; for the NSS solutions, this is the published value divided by $k^2$. Right: $\chi^2_\nu$ with the formal uncertainties, without rescaling; for the NSS solutions, this is the published value. Dashed curves show the distribution expected from random noise alone, and vertical lines mark our flag threshold ($\chi^2_\nu=1.5$) and catalog cut ($\chi^2_\nu=2$) for rescaled uncertainties. The close agreement between the \textsc{OpenOrbit} catalog and the prediction for random noise suggests that our uncertainties are in most cases reliable. Statistical noise cannot explain the long tail of solutions with large $\chi^2_\nu$ in the NSS catalog; we exclude solutions with rescaled $\chi^2_\nu\geq2$.  }
\label{fig:gof-comparison}
\end{figure*}

We flag solutions with $1.5\leq\chi^2_\nu<2$ and exclude those with $\chi^2_\nu\geq2$. Our threshold of $\chi^2_\nu<1.5$ for unflagged solutions is roughly equivalent to $F_2 < 2.6$, where $F_2$ is the \texttt{gof} statistic of the NSS tables.\footnote{$F_2$ is the Wilson--Hilferty transform of $\chi^2$, $F_2=\sqrt{9\nu/2}\,\left[(\chi^2/\nu)^{1/3}+2/(9\nu)-1\right]$, which follows approximately a standard normal distribution for a good fit. Here $\nu$ is the number of transits minus the 12 or 13 free parameters, which is about 70 for a typical solution in both catalogs. For $\nu=70$, $\chi^2_\nu=1.5$ corresponds to $F_2=2.6$, and over the range $\nu=50$--100 it corresponds to $F_2=2.2$--3.1. Because the two catalogs use different uncertainties (Section~\ref{sec:rescaling}), this equivalence refers to the significance of the excess scatter, not to its size.} This is much stricter than the NSS requirement of $F_2<25$, which admits solutions with significant excess residuals. RV follow-up of astrometric binaries from DR3 showed that many solutions with large $F_2$ are spurious \citep{Simon2026, El-Badry2026}. The \textsc{OpenOrbit} catalog therefore prioritizes purity.

Figure~\ref{fig:gof-comparison} shows the goodness-of-fit distributions of the two catalogs. The published $\chi^2$ values of the NSS solutions are calculated with the formal uncertainties, while we rescale them (Section~\ref{sec:rescaling}), so the two cannot be compared directly. We therefore compare them in two ways. First, we put the NSS values on our scale. For each NSS \texttt{Orbital} solution, we divide the published $\chi^2_\nu$ by $k^2$, where $k$ is the factor by which we inflate the formal uncertainties of that source. For the 2.9 million sources for which both catalogs find the same period, the ratio of this value to our own $\chi^2_\nu$ has a median of 1.05 and a scatter of 11\%. Below our flag threshold at $\chi^2_\nu=1.5$, the distributions of the two catalogs are similar, and close to what is expected from Gaussian noise.\footnote{The distribution peaks at a value slightly below 1, with a median of 0.96, compared to 0.99 for pure noise. This is primarily a selection effect: the noise level varies among sources with the same magnitude and color, and the cut at $\chi^2_\nu=2$ preferentially removes sources that are noisier than average. Injected orbits (Section~\ref{sec:injections}) show the same effect.} However, 5.5\% of the NSS solutions have $\chi^2_\nu>1.5$, compared to 3.0\% of our solutions and 0.7\% expected from noise alone. Many solutions in this tail may be spurious or affected by signals not included in the orbit model; they should be interpreted with caution. %

Second, we compare the published $\chi^2_\nu$ of the NSS solutions with our $\chi^2_\nu$ calculated with the formal uncertainties.\footnote{The NSS tables list the $\chi^2$ of each solution with the formal uncertainties (\texttt{obj\_func\_value}) and $F_2$ (\texttt{gof}), but not $\nu$. For each solution, we find the integer $\nu$ for which $F_2$ calculated from \texttt{obj\_func\_value} matches the published value to within $10^{-3}$, and take $\chi^2_\nu=\texttt{obj\_func\_value}/\nu$. Such a $\nu$ exists for every NSS \texttt{Orbital} solution, and it is typically two smaller than ours for the same source. Neither column includes the astrometric jitter, which the NSS pipeline adds to 74\% of its solutions. For the 1.5\% whose uncertainties were rescaled by the TUWE, both use the rescaled uncertainties.} Both distributions peak near $\chi^2_\nu\approx1.1$, because the formal uncertainties are underestimated; 12.5\% of the NSS solutions have $\chi^2_\nu>1.5$, compared to 10.1\% of ours. For NSS solutions without added astrometric jitter, the published $\chi^2_\nu$ agrees with ours for the same source to within 1\%.

\subsection{Orbits with different periods}
\label{sec:dr4-periods}

\begin{figure*}[!t]
\centering
\includegraphics[width=\textwidth]{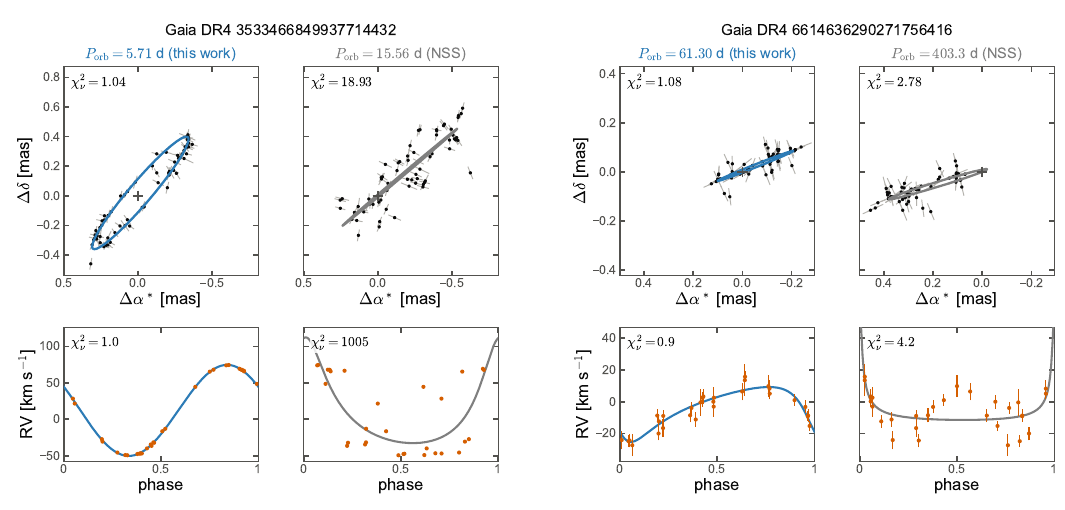}
\caption{Two example sources whose NSS period differs from ours. For each source, the left column shows our solution and the right column the best orbit at the NSS period. Top: astrometric photocenter orbits. Bottom: {\it Gaia} DR4 epoch RVs phased at the same period, with the best-fitting RV orbit. Left: a source whose period is below the 10\,d minimum of the NSS search. Right: a source whose NSS period corresponds to a local $\chi^2$ minimum. In both cases, the RVs favor the \textsc{OpenOrbit} solution.}
\label{fig:period-mismatch}
\end{figure*}

For 1,134 solutions in the \textsc{OpenOrbit} catalog (only 0.03\%!), the NSS period is significantly inconsistent with ours. For 1,036 of these (those with $\chi^2_\nu<1.5$ and no template correction from Appendix~\ref{app:al-template}), we compared our solution with the best orbit at the NSS period and used DR4 SB1 orbits \citep{Damerdji2026} and epoch RVs \citep{Sartoretti2026, Blomme2026} as independent checks where they were available. The data favor our period for 690 of these sources and the NSS period for 122; 224 sources are ambiguous. We identified four main reasons for disagreement:
\begin{itemize}
    \item 461 of our solutions have $P_{\rm orb}<10$\,d, which the NSS pipeline did not search, so the NSS periods are aliases. Where SB1 orbits or epoch RVs are available, they nearly always confirm our period.
    \item For 236 solutions, both periods lie in the same minimum of $\chi^2$. In most of these cases, the difference arises because the NSS pipeline did not use the first $\approx$50\,d of data, which \citet[][Section~4.1]{Arenou2026} recommended including in future processing. When we remove these epochs, we recover the NSS period. Since the early epochs are consistent with our solutions, we consider our periods more reliable for these sources.
    \item For 159 \texttt{AstroSpectroSB1} solutions, the NSS period is also constrained by RVs, which are not fit in our search, and our astrometry only weakly excludes it. For most of these sources, the epoch RVs favor the NSS period.
    \item For the remaining 180 solutions, the NSS period corresponds to a separate minimum of $\chi^2$, usually one of our alternate solutions (Section~\ref{sec:runner-up}). The data favor our period (i.e., it corresponds to a deeper $\chi^2$ minimum).
\end{itemize}
Figure~\ref{fig:period-mismatch} shows two examples of sources with NSS orbits that disagree with ours. For source 3533466849937714432, our orbit has $P_{\rm orb}=5.71$\,d, while the NSS pipeline found 15.56\,d. The best orbit at the NSS period fits our data with $\chi^2_\nu=18.9$, compared to 1.04 for ours. For source 6614636290271756416, the best orbit at the NSS period of 403\,d requires $e\approx0.99$ and still has $\chi^2_\nu=2.78$, compared to 1.08 for our 61.3\,d orbit. In both cases, the epoch RVs confirm our period.

Despite the handful of discrepant solutions, our primary conclusion from this comparison is that within its input sample, the NSS pipeline recovers the same orbits as the \textsc{OpenOrbit} catalog in the vast majority of cases.

\subsection{Examples of orbits missing from DR4}
\label{sec:dr4-missing}

\begin{figure*}[!t]
\centering
\includegraphics[width=\textwidth]{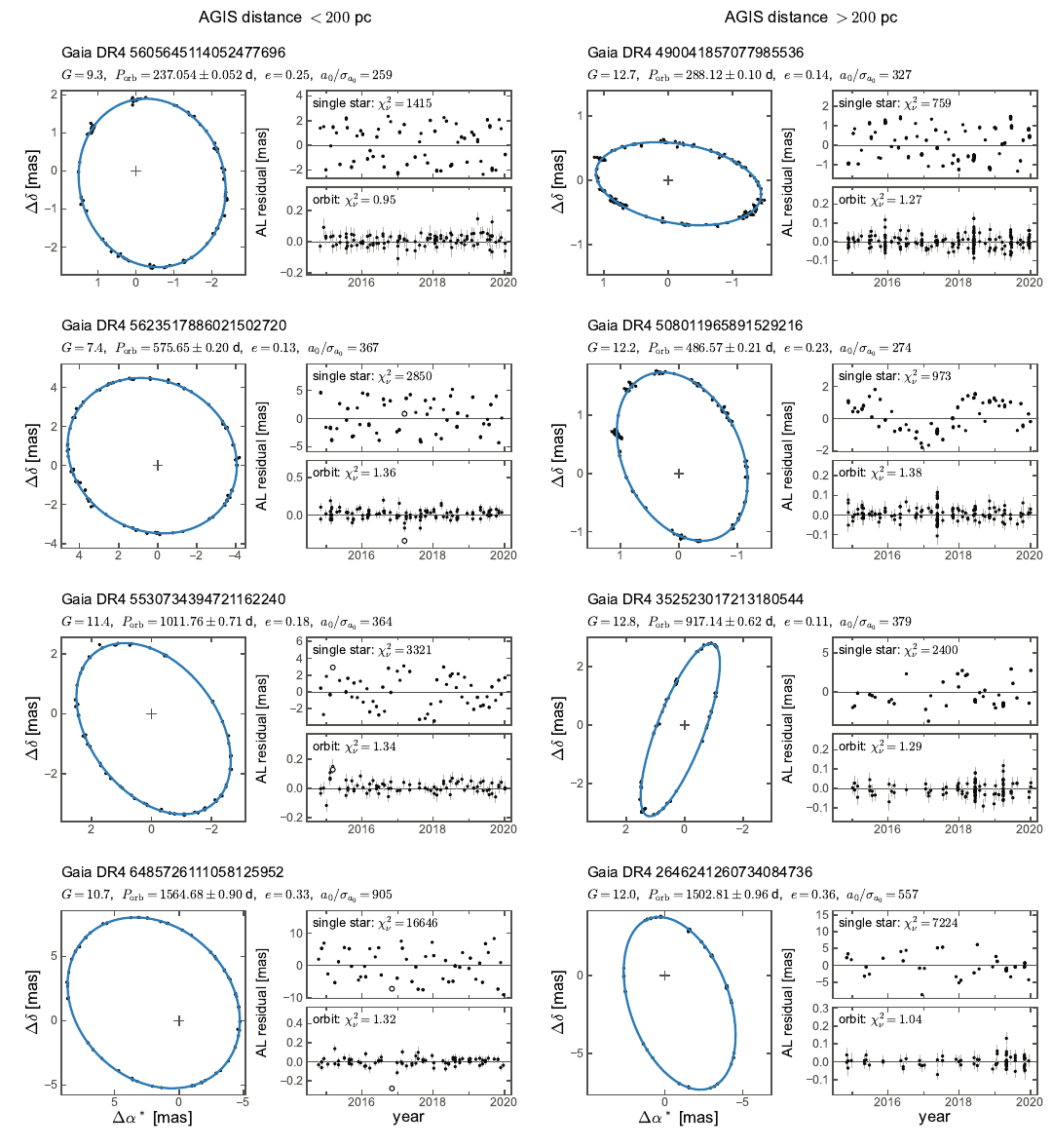}
\caption{Examples of high-significance orbits in the \textsc{OpenOrbit} catalog that have no astrometric solution in DR4. Left: sources with $\varpi_{\rm AGIS} > 5$\,mas, which were in the input lists of both the NSS and exoplanet pipelines. Right: sources with $\varpi_{\rm AGIS} < 5$\,mas, which were only in the input list of the NSS pipeline. Open circles mark epochs removed as outliers (Section~\ref{sec:clipping}). All eight sources exhibit RV variations consistent with their astrometric orbits (not shown).}
\label{fig:missed-orbits}
\end{figure*}

About half a million sources with unambiguous orbits in the \textsc{OpenOrbit} catalog have no astrometric solution in DR4. Figure~\ref{fig:missed-orbits} shows eight examples, which are selected among the most significant solutions missing from the DR4 catalogs. All eight are fit reasonably well by an orbit and very poorly by a single-star model.  All eight sources were in the input list of the NSS pipeline \citep[][Appendix~A]{Arenou2026}. The four in the left panels were also in the input list of the exoplanet pipeline, and their orbits satisfy its published acceptance criteria. None of these sources satisfies the acceptance criteria of the NSS pipeline, because all have transits with multiple image peaks. The four sources in the right panels were beyond the distance limit of the exoplanet pipeline, but their orbits satisfy the published acceptance criteria of the NSS pipeline, and they do not have transits with multiple image peaks.

To test whether differences in the selection of the data explain the missing solutions, we applied the DR4 preprocessing (\citealt[][Section~11.1.3.1]{Arenou2026Doc}; \citealt[][Section~2.2.1]{Sahlmann2026}) to the CCD-level epoch astrometry of these eight sources. Fitting these data with the formal uncertainties recovers our periods to within 0.1\%, with $a_0/\sigma_{a_0}\gtrsim 300$ and $F_2\leq8$ for all sources. Neither the selection of the data nor the goodness of fit seems to be able to explain why these orbits are missing.

Such cases are rare, however. Of the unflagged catalog solutions with well-constrained periods, $a_0/\sigma_{a_0}>20$, and $10<P_{\rm orb}<1600$\,d that satisfy the criteria for the NSS input list and NSS acceptance that we can evaluate, 98.2\% have an NSS orbit, and only 1.6\% have no DR4 solution. The missing fraction is higher below 1\,yr (3--7\%), where the NSS pipeline applied further tests that we are unable to fully reproduce, and for sources with fewer than 40 epochs (about 20\%). It decreases with significance, from 2.1\% for $20<a_0/\sigma_{a_0}<30$ to 0.1\% for $a_0/\sigma_{a_0}>500$.

Within 200\,pc, most of the missing high-quality solutions have transits with multiple image peaks. Nearby solutions with \texttt{ipd\_frac\_multi\_peak}~$\geq1$ have no DR4 solution 70\% of the time, compared to 0.3\% for those with \texttt{ipd\_frac\_multi\_peak}~$=0$. Image peaks are not among the published criteria of the exoplanet pipeline, but its solutions appear to have been filtered on them, or another quantity correlated with them.

Beyond 200\,pc, we find no published criterion that explains the missing solutions. Sources whose DR4 SB1 orbit was not combined with the astrometry, and sources flagged as photometrically variable, lack a DR4 solution somewhat more often than others, but these account for only a minority of the missing solutions. The rest are presumably lost in steps of the DR4 processing that we cannot reproduce, such as the rejection of transits based on unpublished flags \citep[][Section~11.1.3.1]{Arenou2026Doc}, the grid search over period, eccentricity, and time of periastron, the rejection of outliers, or the selection among models.

\section{White dwarf binaries}
\label{sec:wd}

As an example use of the catalog, we consider binaries in which the luminous star is a white dwarf (WD). We select these with a cut of $M_G>3.25\,(G_{\rm BP}-G_{\rm RP})+9.625$, calculating $M_G$ from the orbit-fit parallax. This selects 1,940 solutions. Most of the 1,480 with flags are faint ($G\gtrsim20$) and have either  parallaxes that place them well below the WD sequence or $f_m>1\,M_\odot$; these are likely spurious. We therefore use the 460 solutions without flags, and exclude 5 more with $M_G>17$, which lie far below the WD sequence. This leaves 455 solutions, with $12.8<G<20.5$ and a median distance of 190\,pc.

\begin{figure*}[!t]
\centering
\includegraphics[width=\textwidth]{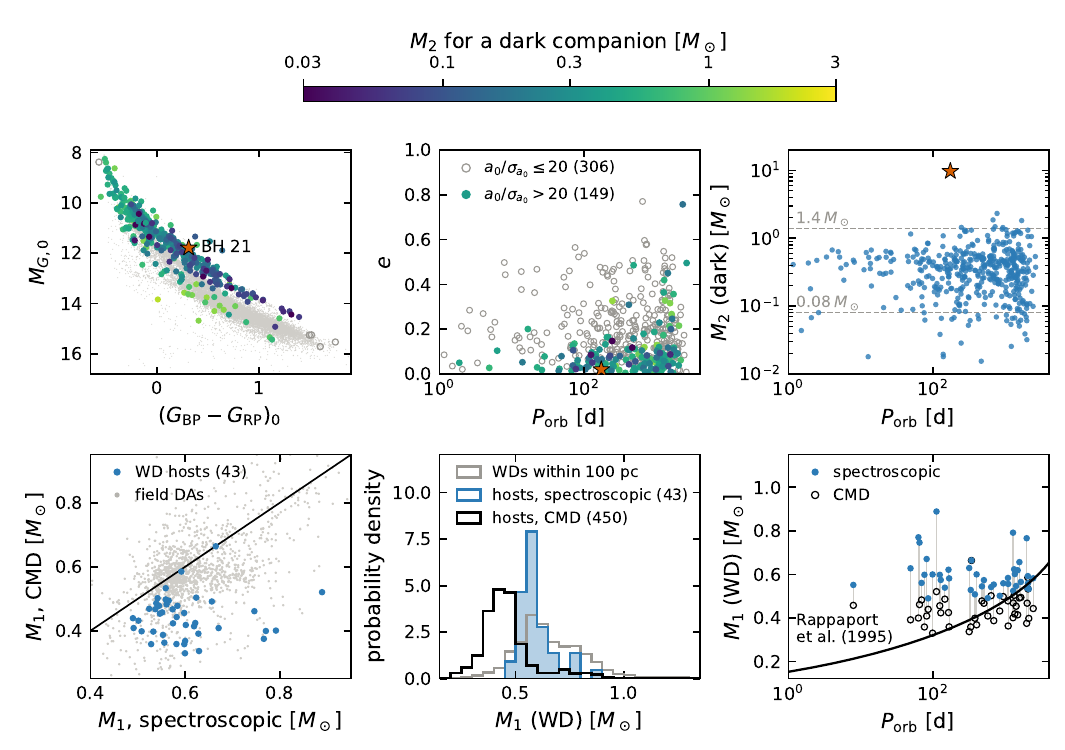}
\caption{Unflagged astrometric orbits in the WD cooling track. Top left: dereddened color--magnitude diagram, with WDs within 100\,pc \citep{GentileFusillo2021} shown in gray. Top middle: period--eccentricity relation; orbits with $a_0/\sigma_{a_0} < 20$ are open due to their larger eccentricity errors. Top right: implied companion mass versus orbital period, assuming that the companion is dark; dashed lines mark $0.08$ and $1.4\,M_\odot$. The bottom row shows the 43 WDs with spectroscopic fits from SDSS \citep{Crumpler2025}. CMD-based masses are generally underestimated, because in most cases both WDs contribute light, making the unresolved source overluminous. Bottom left: WD mass inferred from the CMD versus spectroscopic mass, compared to field DA WDs with similar temperatures, spectral signal-to-noise ratios, and distances. Bottom middle: distributions of WD masses from the CMD (all WDs) and from spectroscopy, compared to WDs within 100\,pc. Bottom right: WD mass versus orbital period, compared to the relation of \citet{Rappaport1995} for WDs formed through stable mass transfer from a red giant; gray lines connect the CMD and spectroscopic masses of each WD.}
\label{fig:wd-hosts}
\end{figure*}

We estimate the mass of each WD, $M_1$, from its dereddened color and absolute magnitude using the La Plata cooling models for WDs with hydrogen atmospheres, with He cores below $0.44\,M_\odot$ \citep{Althaus2013}, CO cores up to $1.05\,M_\odot$ \citep{Camisassa2016}, and ONe cores above \citep{Camisassa2019}. We take the extinction from \citet{GentileFusillo2021}, convert it to the {\it Gaia} bands following \citet{GaiaCollaboration2018HRD}, and propagate the uncertainties in parallax, color, and extinction with Monte Carlo draws. This yields masses for 450 of the 455 WDs covered by the models. We then calculate the mass of the companion, $M_2$, assuming that it is dark, by solving $f_m=M_2^3/(M_1+M_2)^2$. Both estimates assume that all light comes from a single WD. If the companion contributes light, the WD will appear larger and therefore less massive, and the photocenter orbit will be smaller than the orbit of the WD, so both components' masses will underestimated. We show below that this is the case for many of these binaries. Figure~\ref{fig:wd-hosts} summarizes the sample.

{\it Orbits:} The periods range from 1.2 to 2,600\,d, and 234 of the 455 have $100<P_{\rm orb}<1000$\,d. Orbits with $a_0/\sigma_{a_0}>20$ are nearly circular. Their median eccentricity is 0.06, and only 3\% of those with $P_{\rm orb}<1000$\,d have $e>0.3$, compared to 17\% of those with longer periods. The less significant orbits have a median eccentricity of 0.18, but this is comparable to their typical uncertainty of 0.15, so most of these eccentricities are probably overestimated.

{\it Masses:} The WDs have a median CMD-inferred mass of $0.44\,M_\odot$, compared to $0.63\,M_\odot$ for WDs within 100\,pc, and 53\% have $M_1<0.45\,M_\odot$. Taken at face value, this would imply that many are He-core WDs that lost their envelopes to their companions \citep{Marsh1995, Kilic2007, Brown2016}. However, most of these masses are likely underestimated because the companions contribute light. For 43 of the WDs, \citet{Crumpler2024, Crumpler2025} measured effective temperatures and surface gravities from the Balmer lines in SDSS spectra \citep{SDSSCollaboration2026DR19}. Their spectroscopic masses have a median of $0.58\,M_\odot$, and none is below $0.49\,M_\odot$. Their CMD masses have a median of $0.44\,M_\odot$, and 23 are below $0.45\,M_\odot$ (Figure~\ref{fig:wd-hosts}, bottom left). For ordinary DA WDs in the same catalog with similar temperatures, spectral signal-to-noise ratios, and distances, but without astrometric orbits, the two masses typically agree, with a median difference of $0.03\,M_\odot$. The WDs in our sample are also redder than their spectroscopic solutions predict, by a median of 0.11\,mag in $G_{\rm BP}-G_{\rm RP}$, compared to 0.03\,mag for the field WDs. This is the signature of a cooler companion that contributes light mainly at red wavelengths: at fixed $M_G$, a redder WD must be cooler and larger, and therefore less massive.  A main-sequence companion massive enough to produce these orbits would be brighter than most of these WDs and would move the system off the WD sequence, so most of the companions must be other WDs.

Light from a companion also reduces the size of the photocenter orbit. The implied companion masses, which assume no light from the companion and have a median of $0.36\,M_\odot$, are therefore lower limits. To estimate the size of this effect, we fit the {\it Gaia} photometry and the orbit of each of the 43 WDs with spectra with a model of two WDs, using the La Plata models, the spectroscopic temperature and surface gravity as priors on the primary WD, and broad priors on the mass and temperature of the companion. In this model, the companions contribute a median of 12\% of the $G$-band flux, and their masses are larger than for a dark companion by a median factor of 1.8 (1.3--2.8): typically $M_2\approx0.6\,M_\odot$ rather than $0.34\,M_\odot$. The effect is largest for the smallest implied masses. In all eight systems with $M_2<0.2\,M_\odot$ for a dark companion, the companion contributes 11--60\% of the light, so that the photocenter barely moves, and the companion masses are 0.4--$0.75\,M_\odot$.  We conclude that typical primaries and secondaries in the sample are both normal CO WDs with masses of $\sim 0.6\,M_\odot$.

Seven solutions imply $M_2>1.4\,M_\odot$. One is BH\,21 of \citet{GaiaCollaboration2026BH}, a WD with a BH companion \citep[see also][]{Santos-Garcia2026, Nelemans2026b}. Four of the others have NSS orbits and $a_0/\sigma_{a_0}>12$, with $M_2=1.4$--$1.8\,M_\odot$, making them candidates for WDs orbiting neutron stars \citep[e.g.][]{2026arXiv261136976N} or unresolved pairs of WDs. All four are also among the WD + NS candidates of \citet{Nelemans2026b}. One of these, {\it Gaia} DR4 2909342818326298112, has a very well constrained orbit ($a_0/\sigma_{a_0} = 183$) and implied companion mass $M_2 = 1.44\pm 0.03$, at a distance of only 84 pc. It was first identified as a candidate in DR3 by \citet{2026arXiv261136976N}. Further study of this system is warranted.

{\it The mass--period relation:} If a WD formed through stable mass transfer from a red giant, its mass and the orbital period are predicted to fall along a narrow sequence, because the radius of the giant at the end of mass transfer depends on the mass of its core \citep{Rappaport1995, Tauris1999}. Because the CMD masses are biased, we compare only the 43 WDs with spectroscopic masses to this relation (Figure~\ref{fig:wd-hosts}, bottom right). 41 of the 43 observed systems lie below it, and there is little evidence for a correlation between period and mass. Most of these WDs are thus too massive for their orbital periods to be explained by stable mass transfer from a red giant, as was also found for WD + main sequence binaries with {\it Gaia} orbits \citep{Shahaf2024, Yamaguchi2024}.

{\it Intrinsic period distribution:} Most of the orbits have long periods, but this is primarily a selection effect. At fixed masses and distance, $a_0\propto P_{\rm orb}^{2/3}$, and at short periods the \texttt{parallax-significance} flag requires a very significant parallax. To correct for this, we weight each binary by $1/V_{\rm max}$, where $V_{\rm max}$ is the volume within which it would have entered the catalog without flags at its observed period. To calculate $V_{\rm max}$, we move each binary to other distances, $d$. Its $G$ changes accordingly, and its $a_0/\sigma_{a_0}$ and $\varpi/\sigma_\varpi$ scale with $1/d$ and with $\tilde{\sigma}$ at the new magnitude. At each distance, we take the probability of recovery from the injections of Section~\ref{sec:completeness} with $e<0.3$, as a function of $P_{\rm orb}$ and $a_0/\sigma_{a_0}$. We also require $\varpi/\sigma_\varpi>5$. We weight the volume by the density of a disk with a scale height of 300\,pc. The median $V_{\rm max}$ is 25 times smaller for $P_{\rm orb}<10$\,d than for $100<P_{\rm orb}<1000$\,d. After this correction, the fractions of binaries with $P_{\rm orb}$ of 1--10, 10--100, 100--1000, and 1000--2000 are 0.26, 0.32, 0.26, and 0.12, compared to 0.03, 0.13, 0.52, 0.29, in the observed sample. The corrected distribution is thus approximately flat in $\log P_{\rm orb}$ across periods of $1-2000$ d, similar to the period distribution of WD + main sequence binaries \citep{Shariat2026Global, Yamaguchi2026}. It is uncertain at the shortest periods, where a few nearby binaries with small $V_{\rm max}$ carry most of the weight; the 16th--84th percentile range of the 1--10\,d fraction from bootstrap resampling is 0.16--0.36. We exclude WD\,0135$-$052 (2480523216087975040), a binary containing two luminous WDs with $P_{\rm orb} = 1.5$ d at 12.6\,pc \citep{Saffer1988}, which alone would carry 28\% of the total weight.

{\it Comparison with NSS:} Of the 455 solutions, 373 (82\%) have an NSS \texttt{Orbital} solution, in all cases with a consistent period. Another 36, which are mostly nearby (median distance 100\,pc) and have short periods (median 35\,d), have only a solution from the exoplanet pipeline or an \texttt{OrbitalPoorlyConstrained} solution, and two have only an acceleration solution. The remaining 44 have no astrometric solution in DR4. They are fainter (median $G=19.2$, compared to 18.1 for those with NSS orbits). Three of them have $a_0/\sigma_{a_0}>20$, including 2049898387570046336, with $a_0/\sigma_{a_0}=54$ and $P_{\rm orb}=156$\,d.

\section{Planetary and brown dwarf companions}
\label{sec:planets}

As a second example use case, we consider solutions whose implied companions have planetary or brown dwarf (BD) masses. We select solutions without flags within 500\,pc and estimate the mass of the luminous star, $M_1$, from its absolute magnitude along a solar-metallicity, 3\,Gyr MIST main sequence \citep{Dotter2016, Choi2016}. We then calculate $M_2$ assuming that the companion is dark, as in Section~\ref{sec:wd}. We divide the solutions into four bins: $M_2<13\,M_{\rm Jup}$, below the deuterium-burning limit, and 13--30, 30--50, and 50--80\,$M_{\rm Jup}$, up to the hydrogen-burning limit. The bins contain 2,125, 6,206, 13,885, and 35,055 solutions, and 70--85\% of the solutions in each bin have NSS orbits.

\begin{figure*}[!t]
\centering
\includegraphics[width=\textwidth]{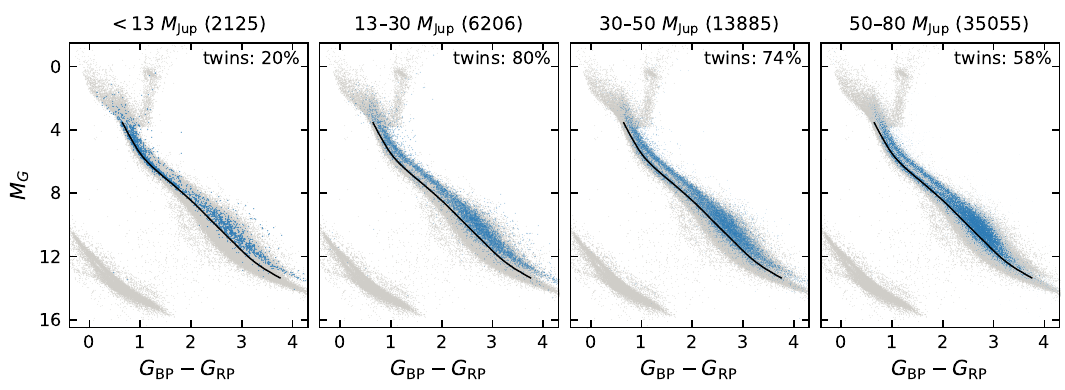}
\caption{Systems within 500\,pc whose implied dark companions have $M_2<13$, 13--30, 30--50, and 50--80\,$M_{\rm Jup}$ (left to right), compared on the color--magnitude diagram to the 100\,pc sample (gray). The black line is the main sequence of the 100\,pc sample. Each panel gives the fraction of near-equal-mass binaries from the mixture model described in the text, for $0.8<G_{\rm BP}-G_{\rm RP}<3.2$.}
\label{fig:planet-bd-cmd}
\end{figure*}

As is well-documented in the literature \citep[e.g.][]{GaiaCollaboration2026planet}, low-mass companions can be mimicked by twin binary imposters.  Such near-equal-mass twins are about 0.75\,mag brighter than single stars of the same color. Figure~\ref{fig:planet-bd-cmd} shows the luminous stars of the four bins on the color--magnitude diagram. Following \citet{2026arXiv261206171G}, we model the distribution of their offsets from the main sequence of the 100\,pc sample as a mixture of the distribution of the 100\,pc sample itself and the same distribution shifted to brighter magnitudes. The best-fitting shift of the second component is 0.675\,mag, close to the expectation for twins. In the three BD bins, 81, 74, and 58\% of the solutions belong to this component, so most solutions with BD-mass companions are near-equal-mass stellar binaries, whose implied companion masses are meaningless. Only 20\% of the solutions with $M_2<13\,M_{\rm Jup}$ belong to it, though the fraction is much higher on the lower main sequence. We do not model the low-mass companion population further, as this has been done elsewhere \citep[e.g.][]{2026arXiv261206171G}.

The exoplanet pipeline \citep{Sahlmann2026} published orbits for 2,753 sources whose implied companions, calculated in approximately the same way, have $M_2<13\,M_{\rm Jup}$. Of these, 1,258 (46\%) are among our solutions without flags. For these, the periods agree in 99\% of cases, and our companion masses agree with theirs to within 6\% for two thirds of them. Most of the others have lower significance (median $a_0/\sigma_{a_0}=4.6$ in DR4, compared to 8.6 for those in our catalog): of all 2,753, 23\% fail our cuts on the significance of $a_0$ or the parallax, and 5\% fail our cut on $\chi^2_\nu$. Conversely, 77\% of our solutions with $M_2<13\,M_{\rm Jup}$ within 200\,pc have an exoplanet-pipeline solution. Beyond 200\,pc, where the exoplanet pipeline did not search, a third of them have no orbital solution in DR4.

\section{A search for dormant BHs}
\label{sec:bh}

We now turn to the selection of dormant BHs. For a luminous star of mass $M_1$ with a dark companion of mass $M_2$, the astrometric mass function is
\begin{equation}
 f_m = \frac{M_2^3}{\left(M_1+M_2\right)^2} .
 \label{eq:fm-dark}
\end{equation}
Since $f_m<M_2$, the mass function is a lower limit on the mass of a dark companion. If the companion is luminous, the photocenter moves toward the barycenter, and $f_m$ is reduced further. Solutions with large $f_m$ are therefore candidates for binaries containing dormant BHs. {\it Gaia} was long expected to find such binaries \citep{Breivik2017, Mashian2017, Yamaguchi2018, Yalinewich2018, Andrews2019, Chawla2022, Janssens2022, Shikauchi2022}. The first three were found in DR3 and in pre-release DR4 astrometry \citep{El-Badry2023BH1, Chakrabarti2023, El-Badry2023BH2, Tanikawa2023, GaiaCollaboration2024BH3}. Recently, \citet{GaiaCollaboration2026BH} searched the DR4 binary catalogs for unseen companions with $M_2>5\,M_\odot$ and $M_2>2M_1$, identifying 26 high-confidence BHs. We refer to these as BH\,1--BH\,26, following their Table~1, and use them to assess this independent search.

Our search consists of a sequence of cuts, which are shown in the right half of Figure~\ref{fig:flowchart}. Cuts 1--9 use only catalog columns. Cuts 10 and 11 use photometric estimates of the luminosity and mass of the luminous star, and cut 12 is a visual inspection.

\begin{table*}
\centering
\footnotesize
\setlength{\tabcolsep}{4pt}
\renewcommand{\arraystretch}{1.45}
\caption{34 BH candidates from the primary search. Names of the known BHs are from Table~1 of \citet{GaiaCollaboration2026BH}, and BH\,28--BH\,37 are the new candidates. $\varpi$ is the orbital parallax, corrected for the zeropoint, and $M_{G,0}$ is based on it. $P_{\rm orb}$, $e$, $f_m$, $M_1$, and $M_2$ are medians of the posterior, with uncertainties from its 16th and 84th percentiles. $M_1$ is drawn from the isochrone posterior, and $M_2$ follows from Equation~(\ref{eq:fm-dark}) for each pair of $f_m$ and $M_1$ draws, so its uncertainty includes uncertainties in both $f_m$ and $M_1$. Note that BH4 and BH15 are not included, because their orbits can only be constrained with the addition of RVs; BH27 is not included, because its orbit can only be constrained with additional astrometry.  \\
$^a$Assumed $M_1$ for a white dwarf ($0.37\pm0.03\,M_\odot$) or hot subdwarf ($0.45\pm0.10\,M_\odot$), as in \citet{GaiaCollaboration2026BH}.\\
$^b$Solar-metallicity isochrones only, with $E(B-V)$ from the $Q$ method instead of the 3D dust maps (Section~\ref{sec:bh}).\\
$^c$The extinction is a lower limit.\\
$^d$Listed by \citet{GaiaCollaboration2026BH} as a candidate of lower confidence: Gaia-BHOI-079 (BH\,28), Gaia-BHOI-059 (BH\,29), and Gaia-BHOI-039 (BH\,37).\\
$^e$From a joint fit to the astrometry and the DR4 epoch RVs (for BH\,31, the epoch RVS spectra), assuming a dark companion (Section~\ref{sec:bh}).\\
$^f$Extinction and $T_{\rm eff}$ from ESP-HS or GSP-Phot (Section~\ref{sec:bh}).}
\label{tab:bh}
\begin{tabular}{lccccccccc}
\hline
source\_id & Name & $G$ & $\varpi$ & $P_{\rm orb}$ & $e$ & $f_m$ & $M_{G,0}$ & $M_1$ & $M_2$ \\
 & & & [mas] & [d] & & [$M_\odot$] & & [$M_\odot$] & [$M_\odot$] \\
\hline
4373465352415301632 & BH\,1$^e$ & 13.8 & $2.110\pm0.014$ & $185.45^{+0.13}_{-0.13}$ & $0.464^{+0.039}_{-0.035}$ & $8.27^{+1.06}_{-0.79}$ & $4.7$ & $0.94^{+0.07}_{-0.07}$ & $9.90^{+1.10}_{-0.83}$ \\
5870569352746779008 & BH\,2$^e$ & 12.3 & $0.847\pm0.006$ & $1277.40^{+0.61}_{-0.58}$ & $0.519^{+0.002}_{-0.002}$ & $6.75^{+0.16}_{-0.15}$ & $1.5$ & $1.06^{+0.25}_{-0.12}$ & $8.57^{+0.37}_{-0.26}$ \\
4318465066420528000 & BH\,3$^e$ & 11.2 & $1.712\pm0.010$ & $4190^{+85}_{-78}$ & $0.729^{+0.004}_{-0.004}$ & $30.49^{+0.46}_{-0.47}$ & $1.8$ & $0.89^{+0.15}_{-0.09}$ & $32.26^{+0.49}_{-0.52}$ \\
269409795101728128 & BH\,5 & 17.1 & $0.717\pm0.066$ & $1171^{+13}_{-11}$ & $0.774^{+0.068}_{-0.065}$ & $10.7^{+8.6}_{-4.0}$ & $5.3$ & $0.82^{+0.06}_{-0.05}$ & $12.2^{+8.6}_{-4.1}$ \\
482419939396318208 & BH\,6 & 14.8 & $1.258\pm0.020$ & $3037^{+308}_{-214}$ & $0.490^{+0.010}_{-0.011}$ & $9.3^{+1.6}_{-1.2}$ & $4.5$ & $0.45^{+0.10}_{-0.10}\;{}^a$ & $10.1^{+1.7}_{-1.2}$ \\
1107730481491145216 & BH\,7 & 15.4 & $0.461\pm0.019$ & $1818^{+23}_{-20}$ & $0.195^{+0.022}_{-0.021}$ & $13.3^{+1.9}_{-1.5}$ & $3.2$ & $1.02^{+0.12}_{-0.09}$ & $15.2^{+1.9}_{-1.6}$ \\
1857856724589659776 & BH\,8 & 14.3 & $0.656\pm0.014$ & $1829^{+26}_{-23}$ & $0.478^{+0.010}_{-0.010}$ & $8.79^{+0.56}_{-0.50}$ & $3.1$ & $1.34^{+0.10}_{-0.11}$ & $11.05^{+0.59}_{-0.54}$ \\
1967933059893033472 & BH\,9 & 16.8 & $0.378\pm0.035$ & $1335.6^{+6.1}_{-6.2}$ & $0.653^{+0.034}_{-0.036}$ & $8.4^{+2.9}_{-2.0}$ & $3.9$ & $0.90^{+0.08}_{-0.05}$ & $10.0^{+3.0}_{-2.0}$ \\
2047645660063606144 & BH\,10 & 16.4 & $0.426\pm0.031$ & $1809^{+73}_{-55}$ & $0.139^{+0.034}_{-0.031}$ & $8.9^{+2.3}_{-1.8}$ & $3.9$ & $0.45^{+0.10}_{-0.09}\;{}^a$ & $9.7^{+2.4}_{-1.8}$ \\
2078568806098099840 & BH\,11 & 15.7 & $0.870\pm0.019$ & $164.21^{+0.14}_{-0.14}$ & $0.664^{+0.046}_{-0.044}$ & $6.53^{+0.88}_{-0.75}$ & $5.1$ & $0.89^{+0.06}_{-0.06}$ & $8.05^{+0.91}_{-0.79}$ \\
2898663433685425024 & BH\,12$^e$ & 12.1 & $1.817\pm0.006$ & $1789.5^{+2.8}_{-2.5}$ & $0.426^{+0.001}_{-0.001}$ & $8.13^{+0.08}_{-0.08}$ & $3.4$ & $1.18^{+0.11}_{-0.12}$ & $10.13^{+0.18}_{-0.18}$ \\
3454703849879783936 & BH\,13 & 16.3 & $0.448\pm0.042$ & $1153^{+22}_{-19}$ & $0.159^{+0.055}_{-0.053}$ & $4.1^{+1.5}_{-1.1}$ & $2.7^f$ & $1.40^{+0.15}_{-0.14}$ & $6.2^{+1.7}_{-1.3}$ \\
4103755493819511168 & BH\,14 & 14.3 & $0.560\pm0.018$ & $1235.7^{+3.2}_{-3.1}$ & $0.212^{+0.010}_{-0.010}$ & $6.58^{+0.67}_{-0.57}$ & $1.6^f$ & $1.87^{+0.17}_{-0.16}$ & $9.45^{+0.78}_{-0.69}$ \\
4235627310590648832 & BH\,16 & 14.3 & $1.235\pm0.016$ & $925.07^{+0.94}_{-0.89}$ & $0.904^{+0.028}_{-0.016}$ & $6.18^{+1.70}_{-0.66}$ & $4.2$ & $0.96^{+0.11}_{-0.08}$ & $7.81^{+1.76}_{-0.70}$ \\
4306674419080509312 & BH\,17$^e$ & 12.6 & $1.279\pm0.009$ & $21.648^{+0.003}_{-0.003}$ & $0.041^{+0.041}_{-0.026}$ & $5.62^{+0.47}_{-0.43}$ & $1.6$ & $1.92^{+0.23}_{-0.20}$ & $8.46^{+0.56}_{-0.53}$ \\
4631221011454900864 & BH\,18 & 14.5 & $0.899\pm0.011$ & $1901^{+16}_{-15}$ & $0.066^{+0.006}_{-0.006}$ & $15.40^{+0.62}_{-0.57}$ & $4.1$ & $1.02^{+0.11}_{-0.10}$ & $17.28^{+0.65}_{-0.59}$ \\
4649839827835173120 & BH\,19 & 16.2 & $0.807\pm0.025$ & $620.2^{+1.7}_{-1.7}$ & $0.019^{+0.025}_{-0.015}$ & $5.89^{+0.67}_{-0.57}$ & $5.4$ & $0.85^{+0.05}_{-0.04}$ & $7.34^{+0.70}_{-0.59}$ \\
4794771545020267136 & BH\,20 & 16.4 & $0.844\pm0.027$ & $587.1^{+1.4}_{-1.4}$ & $0.432^{+0.031}_{-0.030}$ & $6.41^{+0.79}_{-0.63}$ & $5.8$ & $0.73^{+0.04}_{-0.03}$ & $7.69^{+0.81}_{-0.64}$ \\
4967649197068254080 & BH\,21 & 18.3 & $5.030\pm0.097$ & $172.69^{+0.12}_{-0.12}$ & $0.018^{+0.020}_{-0.013}$ & $9.17^{+0.64}_{-0.60}$ & $11.8$ & $0.37^{+0.03}_{-0.03}\;{}^a$ & $9.87^{+0.65}_{-0.61}$ \\
5318768172295153664 & BH\,22 & 14.7 & $1.046\pm0.012$ & $104.182^{+0.057}_{-0.054}$ & $0.722^{+0.037}_{-0.037}$ & $11.0^{+2.5}_{-1.7}$ & $4.1$ & $1.01^{+0.08}_{-0.09}$ & $12.8^{+2.5}_{-1.8}$ \\
5370984769776187008 & BH\,23 & 16.7 & $0.727\pm0.044$ & $2108^{+85}_{-74}$ & $0.866^{+0.025}_{-0.024}$ & $6.5^{+2.2}_{-1.4}$ & $5.9$ & $0.79^{+0.04}_{-0.04}$ & $7.9^{+2.3}_{-1.4}$ \\
5599968713481553664 & BH\,24 & 16.0 & $0.672\pm0.026$ & $2075^{+60}_{-48}$ & $0.767^{+0.014}_{-0.015}$ & $7.6^{+1.3}_{-1.0}$ & $5.0$ & $0.85^{+0.06}_{-0.05}$ & $9.1^{+1.3}_{-1.1}$ \\
5842914917272391424 & BH\,25 & 15.6 & $0.689\pm0.019$ & $1405.1^{+6.8}_{-6.4}$ & $0.322^{+0.016}_{-0.016}$ & $5.86^{+0.54}_{-0.47}$ & $3.9$ & $0.98^{+0.12}_{-0.10}$ & $7.49^{+0.57}_{-0.48}$ \\
6905816175086865792 & BH\,26$^e$ & 13.4 & $3.395\pm0.012$ & $1990.5^{+3.9}_{-4.1}$ & $0.343^{+0.002}_{-0.002}$ & $7.10^{+0.08}_{-0.08}$ & $5.8$ & $0.81^{+0.04}_{-0.04}$ & $8.52^{+0.10}_{-0.10}$ \\
\hline
4254464831022874240 & BH\,28$^{d,e}$ & 13.5 & $0.531\pm0.013$ & $83.662^{+0.047}_{-0.049}$ & $0.028^{+0.032}_{-0.019}$ & $6.39^{+0.61}_{-0.56}$ & $0.6^f$ & $1.43^{+0.70}_{-0.42}$ & $8.77^{+0.96}_{-0.87}$ \\
2232326539342829056 & BH\,29$^d$ & 11.6 & $0.541\pm0.007$ & $141.510^{+0.090}_{-0.085}$ & $0.368^{+0.032}_{-0.031}$ & $3.56^{+0.35}_{-0.31}$ & $-0.7$ & $4.40^{+0.71}_{-0.61}\;{}^b$ & $8.32^{+0.68}_{-0.63}$ \\
5861156055765390080 & BH\,30 & 14.2 & $0.382\pm0.013$ & $480.5^{+1.0}_{-1.1}$ & $0.442^{+0.033}_{-0.033}$ & $5.47^{+0.59}_{-0.55}$ & $1.3^c$ & $1.94^{+0.19}_{-0.16}$ & $8.33^{+0.69}_{-0.67}$ \\
2041023954339515648 & BH\,31$^e$ & 14.9 & $0.170\pm0.015$ & $602.9^{+3.1}_{-2.9}$ & $0.534^{+0.041}_{-0.041}$ & $9.9^{+2.9}_{-2.0}$ & $0.6$ & $0.97^{+0.28}_{-0.12}$ & $11.8^{+2.9}_{-2.1}$ \\
1960994248163670912 & BH\,32 & 15.9 & $0.488\pm0.027$ & $684.5^{+2.4}_{-2.4}$ & $0.616^{+0.037}_{-0.039}$ & $8.1^{+1.4}_{-1.2}$ & $3.8$ & $0.86^{+0.05}_{-0.03}$ & $9.6^{+1.4}_{-1.2}$ \\
5926663687170359168 & BH\,33 & 17.1 & $0.451\pm0.065$ & $965^{+12}_{-12}$ & $0.146^{+0.083}_{-0.079}$ & $6.2^{+3.8}_{-2.1}$ & $4.3^c$ & $0.98^{+0.12}_{-0.09}$ & $7.9^{+3.9}_{-2.2}$ \\
5255027490392587136 & BH\,34 & 15.7 & $0.201\pm0.024$ & $1071.6^{+8.5}_{-9.0}$ & $0.622^{+0.064}_{-0.070}$ & $9.0^{+3.7}_{-2.4}$ & $-0.1^f$ & $2.66^{+0.25}_{-0.24}$ & $13.1^{+4.1}_{-2.8}$ \\
2039913962995878784 & BH\,35 & 17.0 & $0.541\pm0.037$ & $1293^{+17}_{-15}$ & $0.849^{+0.093}_{-0.081}$ & $10.7^{+5.8}_{-2.8}$ & $5.2$ & $0.80^{+0.05}_{-0.05}$ & $12.2^{+5.8}_{-2.8}$ \\
1823058487259243392 & BH\,36 & 15.5 & $0.440\pm0.026$ & $1739.5^{+5.9}_{-6.9}$ & $0.928^{+0.031}_{-0.030}$ & $6.3^{+3.3}_{-1.3}$ & $3.2$ & $1.28^{+0.11}_{-0.15}$ & $8.3^{+3.4}_{-1.4}$ \\
2008025716301531392 & BH\,37$^d$ & 12.3 & $0.388\pm0.006$ & $2381^{+161}_{-122}$ & $0.471^{+0.015}_{-0.014}$ & $2.48^{+0.19}_{-0.16}$ & $-1.5$ & $6.14^{+0.80}_{-0.89}\;{}^b$ & $7.87^{+0.55}_{-0.62}$ \\
\hline
\end{tabular}
\end{table*}

{\it Automated cuts (1--9).} We experimented with a variety of quality cuts, motivated by a goal to filter out most spurious orbits while retaining most true BHs. Since sources with large $f_m$ are astrophysically rare, contamination from false solutions is more severe at large $f_m$, so we apply more stringent cuts in the selection of BH candidates than in construction of the full catalog.  Cuts 1, 2, 3, 6, and 8 remove solutions with the corresponding flags (Section~\ref{sec:flags}). Cut 4 strengthens the catalog requirement of $a_0/\sigma_{a_0}>5$. Cut 7 requires that no orbit at a different period fits the data nearly as well as the adopted one. Cut 9 removes likely partially resolved pairs with blended astrometry (DR4 provides dedicated two-source solutions for resolved pairs; \citealt{Dsilva2026}). We require \texttt{ipd\_frac\_multi\_peak}~$<3$, which is stricter than the \texttt{multi-peak} flag, and \texttt{ipd\_frac\_odd\_win}~$<5$, since large values usually indicate a bright neighbor. For $P_{\rm orb}<1$\,yr, we also require \texttt{ipd\_gof\_harmonic\_amplitude}~$<0.5$, since this quantity is large for marginally resolved pairs. \citet{Arenou2026} applied similar cuts to NSS orbits with $P_{\rm orb}<1$\,yr. The 371 solutions that pass cuts 1--9 are marked by the column \texttt{bh\_search} in our catalog.

\begin{figure*}[!t]
\centering
\includegraphics[width=\textwidth]{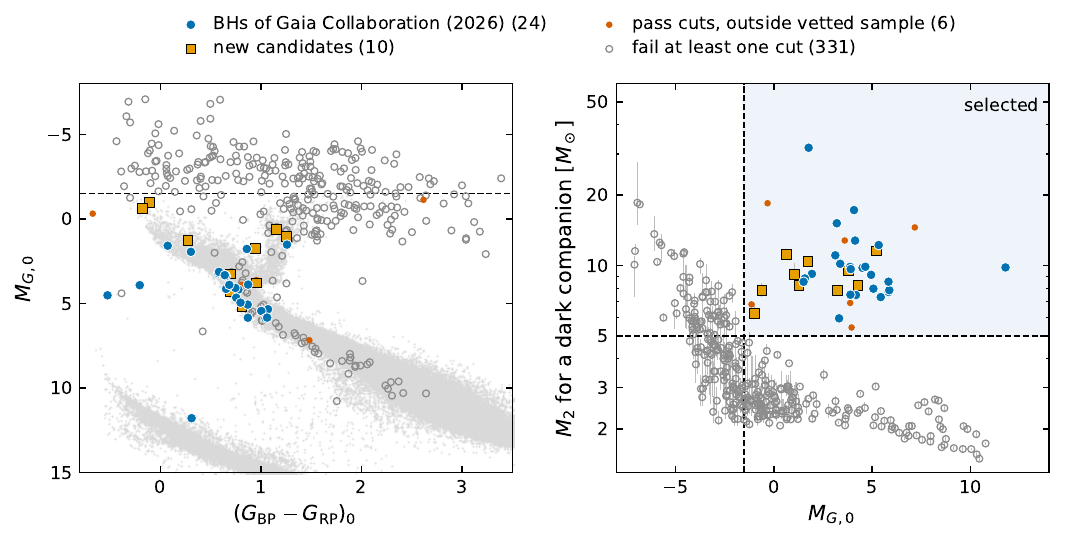}
\caption{Cuts 10 and 11 of the BH search, using the 3D dust maps for all 371 candidates that pass cuts 1--9. Left: dereddened color--magnitude diagram, with sources within 100\,pc shown in gray. Right: implied mass of a dark companion versus $M_{G,0}$; error bars show the uncertainty from $M_1$. Dashed lines show the cuts, and the shaded region is selected. Blue circles are among the 26 BHs of \citet{GaiaCollaboration2026BH}, and orange squares are new candidates. The six red points pass both cuts but are outside the vetted sample, and open circles fail at least one cut.}
\label{fig:m2-cmd}
\end{figure*}

{\it Luminosity and companion mass (cuts 10 and 11):} We visually inspected diagnostic plots of the candidates that pass cuts 1--9, showing the orbit and residuals, the posterior, and DR4 epoch RVs where available. A majority of these candidates appear to have reliable orbits but are unlikely to contain BHs: on the main sequence, many sources with $f_m \sim 1\,M_\odot$ likely have compact object companions that are massive white dwarfs (WDs), neutron stars (NSs), or WD+WD binaries. Among evolved sources, the most common contaminants are likely post-mass transfer binaries and triples, in which the flux ratio is low but nonzero \citep[e.g.][]{El-Badry2022}. Cuts 10 and 11 filter out these sources  (Figure~\ref{fig:m2-cmd}). They may also filter out a few genuine BH binaries, but additional data would be required to identify them.

We calculate the absolute magnitude, $M_{G,0}$, from the orbital parallax and correct it for extinction using 3D dust maps: Bayestar19 \citep{Green2019} at declinations above $-30^\circ$, and the map of \citet{Edenhofer2024} elsewhere. We convert reddening to extinction in the {\it Gaia} bands following \citet{GaiaCollaboration2018HRD}. The \citet{Edenhofer2024} map only extends to 2\,kpc, so for more distant sources in the south the extinction is a lower limit. Cut 10 requires $M_{G,0}>-1.5$. Most brighter candidates are luminous giants and supergiants (Figure~\ref{fig:m2-cmd}, left), whose masses are poorly constrained by photometry and whose extinction is uncertain. Nineteen of the candidates that fail cut 10 have $f_m>3\,M_\odot$, so their companions would be BHs if they were dark. Appendix~\ref{app:bright} lists 18 of them and notes which have DR4 NSS orbits; the 19th is an RV Tauri variable whose astrometric signal is probably caused by pulsations.

We estimate $M_1$ by comparing the dereddened absolute magnitude and color to MIST isochrones \citep{Dotter2016, Choi2016}, assuming a \citet{Kroupa2001} initial mass function and a constant star formation rate, and marginalizing over the extinction. Where possible, we use a prior on the metallicity centered on the value that \citet{Andrae2023} estimated from {\it Gaia} XP spectra. For the two B stars among the final candidates, we use only solar-metallicity isochrones, since the \citet{Andrae2023} metallicities are unlikely to be reliable. For these two stars, Table~\ref{tab:bh} also uses a different estimate of the extinction, which we describe below. We fix $M_1=0.37\,M_\odot$ for the white dwarf in BH\,21, and $M_1=0.45\,M_\odot$ for the hot subdwarfs in BH\,6 and BH\,10. We then solve Equation~(\ref{eq:fm-dark}) for $M_2$, using the median $M_1$ and the best-fit $f_m$. The cuts on $M_2$ and $M_{G,0}$ are based on the best-fit value of each quantity; Table~\ref{tab:bh} includes uncertainties on $M_2$ calculated from rejection sampling \citep[e.g.,][]{Price-Whelan2017}.  For the 21 BHs from \citet{GaiaCollaboration2026BH} among our candidates whose $M_1$ they estimated from isochrones, our estimates are broadly consistent with theirs, with a scatter of 7\%.

For candidates with informative RVs, we fit the astrometry and RVs jointly, assuming a dark companion, so that $K_1$ follows from $a_0$, $\varpi$, $i$, $P_{\rm orb}$, and $e$. These are the candidates whose DR4 epoch RVs follow the astrometric orbit (BH\,1, 2, 3, 12, 17, 26, and 28) and BH\,31, for which we use the epoch RVS spectra. Epoch RVs enter with their uncertainties and a fitted jitter term, and each RVS spectrum through its $\chi^2$ against a Ca\,{\sc ii} triplet template as a function of RV. The priors are the same as for the astrometry-only fits. Table~\ref{tab:bh} and the figures use these joint posteriors, which change $M_2$ by at most 10\%; the cuts use the astrometry-only fits.

The thresholds in $M_2$ and $M_{G,0}$ fall in gaps in the distribution of candidates (Figure~\ref{fig:m2-cmd}, right), so the results are not very sensitive to their exact values. All 34 final candidates have $M_2\geq5.9\,M_\odot$, while the candidates that fail cut 11 but have $M_{G,0}>-1.5$ all have $M_2\leq4.7\,M_\odot$. With the map extinctions used for selection, all 34 final candidates have $M_{G,0}\geq-1.0$, while all candidates with $M_2>5\,M_\odot$ that fail cut 10 have $M_{G,0}<-1.9$. We also experimented with selections to find mass-gap BHs ($M_2 = 3-5\,M_\odot$). Although there are many candidates for such objects with luminous giant companions \citep[e.g.][]{Zhuofu2026}, we do not find any very convincing.

{\it Inspection (cut 12).} Cuts 10 and 11 keep all 34 candidates that passed our inspection, and six others. We consider these likely spurious. Three (4065673938560094848, 2866258592630724480, and 2641938906094184448) have periods of 54.3, 47.3, and 61.1\,d, near combinations of scanning-law frequencies that are not covered by the \texttt{scanning-law} flag. For two of them, DR4 includes epoch RVs that are inconsistent with the astrometric orbit. The fourth, 6757443987239962624, has $P_{\rm orb}=10.5$\,d, just above the lower limit of the period search for sources beyond 500\,pc, where spurious solutions are common. The fifth, 4263985257359572736, has a close neighbor and an orbit that rests on a few epochs near periastron. For the sixth, 5350828522636862976, our extinction estimate is a lower limit, and the star is likely a luminous giant with $M_{G,0}<-1.5$. The 34 candidates that pass all cuts are marked by the column \texttt{bh\_solid} in our catalog.

\subsection{Summary of the primary BH sample}
Table~\ref{tab:bh} lists the 34 candidates. They include 24 of the 26 BHs of \citet{GaiaCollaboration2026BH}, several of which have since been studied further, for example with RVS cross-correlation functions \citep{Bashi2026}, archival spectra \citep{An2026, Qi2026}, and searches for bound tertiary companions \citep{Tanikawa2026}. The other two, BH\,4 and BH\,15, have orbits that can only be well-constrained with RVs. BH\,4 has an SB1 orbit and a predicted photocenter orbit of only 0.07\,mas. BH\,15 has $P_{\rm orb}=2620$\,d, longer than the DR4 baseline. Without RVs, our fit to its astrometry constrains neither the period nor $a_0$ ($a_0/\sigma_{a_0}=0.6$), so it fails our significance cut. %

For four stars besides the B stars discussed below, DR4 GSP-Phot \citep{Creevey2026} gives $A_G$ more than 0.4\,mag above the map estimate. We refit these stars at the orbital distance using $T_{\rm eff}$ in place of color. We adopt $T_{\rm eff}$ and $A_G$ from ESP-HS for BH\,14 and 34 ($A_G=1.47$ and 2.37\,mag) and GSP-Phot for BH\,13 and 28 ($A_G=1.83$ and 1.45\,mag), with independent uncertainties of 5\% and 0.2\,mag. We assume $[\mathrm{Fe/H}]=-0.1\pm0.3$ for the three hotter stars and retain the \citet{Andrae2023} prior for BH\,28. We draw $M_1$ conditional on the orbital parallax to preserve its covariance with $f_m$.

\begin{figure*}[!t]
\centering
\includegraphics[width=\textwidth]{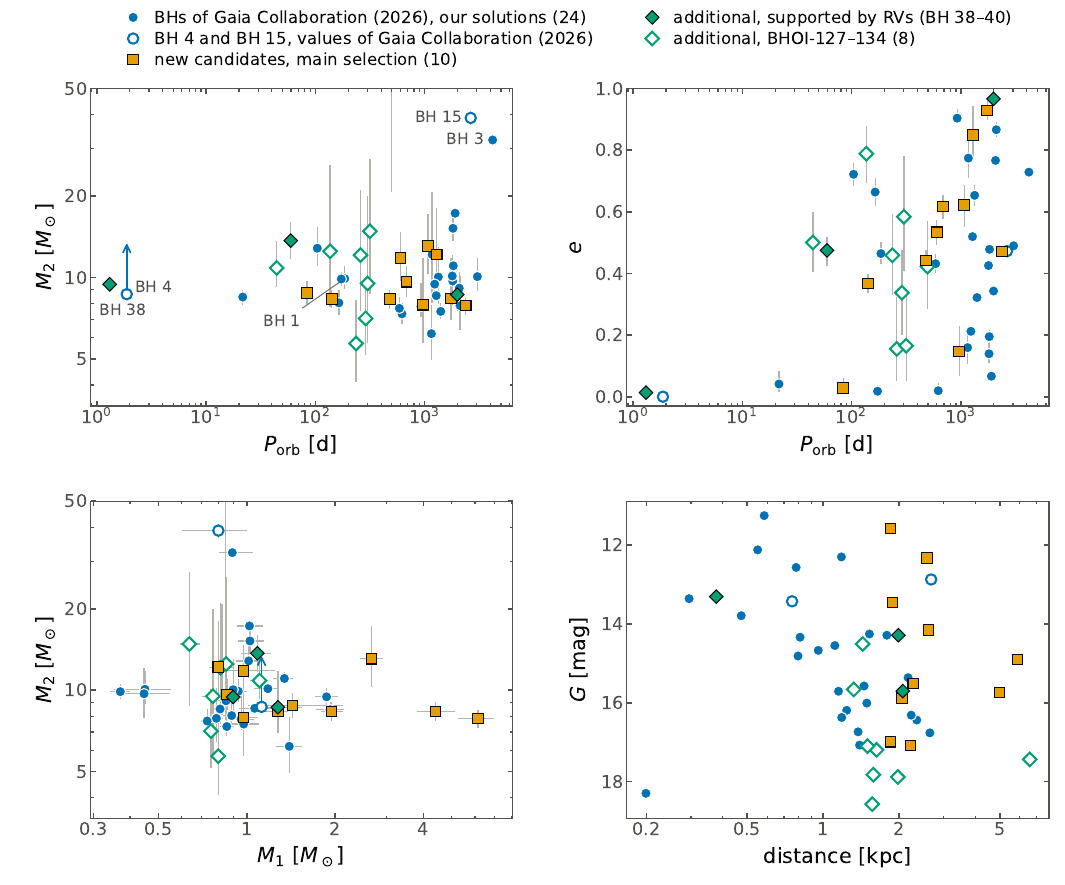}
\caption{Basic properties of the BH candidates. Top left: mass of the dark companion versus orbital period. Top right: eccentricity versus orbital period. Bottom left: mass of the dark companion versus mass of the luminous star. Bottom right: $G$ magnitude versus distance. Filled blue circles show the 24 BHs of \citet{GaiaCollaboration2026BH} that are in the \textsc{OpenOrbit} catalog, and orange squares show the 10 new candidates of the main selection. Green diamonds show the 11 additional candidates of Section~\ref{sec:bh-extra}: filled for BH\,38--BH\,40, whose orbits are supported by RVs, and open for BHOI-127 to BHOI-134. Points and error bars show the medians and 16th--84th percentiles of the posterior (Tables~\ref{tab:bh} and \ref{tab:bh-extra}). Open circles show BH\,4 and BH\,15, which are not in the \textsc{OpenOrbit} catalog, with the values of \citet{GaiaCollaboration2026BH}.}
\label{fig:bh-properties} %
\end{figure*}

Figure~\ref{fig:bh-properties} compares the properties of the candidates. The new candidates have companion masses, periods, and eccentricities similar to those of the 24 known BHs in the \textsc{OpenOrbit} catalog, and their luminous stars have similar apparent magnitudes. However, the new candidates are typically about twice as distant (median 2.2\,kpc, compared to 1.2\,kpc), and their luminous stars are more luminous (median $M_{G,0}=1.0$, compared to 4.1). Our search reaches about twice as far for such stars (Section~\ref{sec:completeness}). The additional candidates of Section~\ref{sec:bh-extra} typically have shorter periods (median 260\,d) and fainter stars (median $G=17.1$).

Figures~\ref{fig:bh-new-1}--\ref{fig:bh-new-3} show the data and fits for the 10 new candidates, and Appendix~\ref{app:bh-dpac} shows the same for the 24 BHs already presented by \citet{GaiaCollaboration2026BH}. All 34 are fit well by an orbit ($0.65\leq\chi^2_\nu\leq1.36$) and very poorly by a single-star model ($\chi^2_{\nu,5}\geq10.6$).

\subsection{New candidates with NSS orbits} Three of the new candidates, BH\,28, BH\,29, and BH\,37, have NSS \texttt{Orbital} solutions with periods consistent with ours. All three are in the full catalog of \citet{GaiaCollaboration2026BH}, as Gaia-BHOI-079, Gaia-BHOI-059, and Gaia-BHOI-039, but not among their 26 high-confidence BHs. The other seven new candidates have no NSS orbit.

BH\,28 (4254464831022874240) is a red giant in an 84\,d orbit, and the only new candidate with usable DR4 epoch RVs. \citet{GaiaCollaboration2026BH} considered it potentially unreliable, because the RVs vary at the astrometric period but with a semi-amplitude of only 7\,km\,s$^{-1}$, much smaller than the 42\,km\,s$^{-1}$ predicted by the best-fit astrometric orbit. As they showed (their Appendix~B), both data sets can be fit if the orbit is nearly face-on, since the astrometry alone constrains the inclination, and thus the predicted RV amplitude, only poorly. Our joint fit gives $i=4.7\pm0.6^\circ$ and $K_1=7.4\pm0.9$\,km\,s$^{-1}$, consistent with a dark companion. They regarded this interpretation as uncertain because such a low inclination is a priori improbable: only 0.4\% of randomly oriented orbits have $i<5^\circ$. Among 34 candidates, however, the probability that at least one is this close to face-on is 12\%, so we retain BH\,28 as a candidate.

BH\,29 (2232326539342829056) and BH\,37 (2008025716301531392) are B stars, for which our isochrone fits are less reliable than for cooler stars. Their $G_{\rm BP}-G_{\rm RP}$ color changes little with $T_{\rm eff}$, so a small error in the extinction leads to a large error in $T_{\rm eff}$, and thus in $M_1$. For these two stars, we therefore estimate the extinction from the reddening-free parameter $Q=(U-B)-0.72(B-V)$ \citep{Johnson1953}, using Johnson $UBV$ magnitudes synthesized from their XP spectra \citep{GaiaCollaboration2023GSPC} and the relation between $Q$ and intrinsic color of \citet{Pecaut2013}. This gives $E(B-V)=0.34\pm0.04$ for BH\,29 and $0.63\pm0.05$ for BH\,37, larger than the values of 0.29 and 0.44 from Bayestar19. With these extinctions, the isochrone fits give $T_{\rm eff}\approx14{,}800$ and 18,600\,K, similar to the 15,800 and 21,500\,K that the DR4 hot-star pipeline (ESP-HS; \citealt{Creevey2023, Creevey2026}) inferred from the XP and RVS spectra. $M_1$ increases from 3.8 to $4.4\,M_\odot$ for BH\,29 and from 3.7 to $6.1\,M_\odot$ for BH\,37 (Table~\ref{tab:bh}). \citet{GaiaCollaboration2026BH} found a similar $M_1=6.0\,M_\odot$ for BH\,37, using an extinction estimated from its XP spectrum. Both stars may rotate rapidly (ESP-HS finds $v\sin i$ of several hundred km\,s$^{-1}$), which our non-rotating models do not account for. With the larger extinction, BH\,37 has $M_{G,0}=-1.5$, near the limit of cut 10, which uses the 3D maps for all sources. We retain it, because cut 10 is meant to remove evolved stars, whose masses are poorly constrained by photometry, and BH\,37 is on the main sequence.

BH\,29 has $M_1\approx4.4\,M_\odot$ and $P_{\rm orb}=142$\,d. \citet{GaiaCollaboration2026BH} classified it as uncertain, because the companion is only about twice as massive as the luminous star, so they could not exclude an evolved or stripped luminous star with a main-sequence companion. Our isochrone fit places the star on the main sequence, with $\log g\approx4.1$. Its astrometric mass-ratio function, $\mathcal{A}=(f_m/M_1)^{1/3}=0.93$, is far above the largest value possible for a luminous companion \citep{Shahaf2019}. Using MIST models for the companion at the zero-age main sequence, where it is faintest, and the observed luminosity of the star, we find a maximum of 0.25 for a single main-sequence companion and 0.41 for an unresolved pair of main-sequence stars. Archival spectra show RVs consistent with the astrometric orbit and a dark companion \citep{Qi2026, Mathur2026}, and the source is being analyzed in detail by Mahy et al.\ (in prep.), so we do not discuss it further here.

BH\,37 is a similar star, with $M_1\approx6.1\,M_\odot$ and $\log g\approx4.1$, in a 6.4\,yr orbit. \citet{GaiaCollaboration2026BH} also classified it as uncertain, because the companion appears less than twice as massive as the luminous star. Its $\mathcal{A}=0.73$ is likewise too large for a luminous companion, for which the maxima are 0.24 (single star) and 0.37 (pair). \citet{An2026} found its DR4 epoch RVs inconclusive. %

\subsection{Validation with RVS spectra}
\begin{figure}[!t]
\centering
\includegraphics[width=\columnwidth]{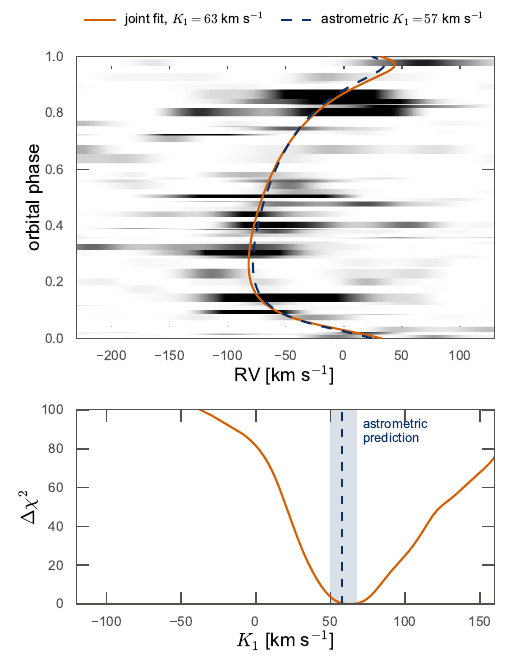}
\caption{Joint fit to the 61 DR4 epoch RVS spectra of BH\,31 (2041023954339515648). Top: $\chi^2$ of each spectrum as a function of RV, at its phase of the astrometric orbit; darker shading means lower $\chi^2$. The solid curve is the best-fit RV curve, and the dashed curve has the amplitude predicted by the astrometry. Bottom: $\chi^2$ of the joint fit as a function of $K_1$. The shaded band shows the 16th--84th percentile range of $K_1$ predicted by the astrometric posterior.}
\label{fig:rv-2041}
\end{figure}

For fainter candidates, the DR4 epoch RVS spectra \citep{Blomme2026} can still be useful when they are analyzed together. For BH\,31 (2041023954339515648, $G=14.9$), the individual spectra have a signal-to-noise ratio of about 1 per pixel, too low to measure reliable RVs. We therefore fit all 61 spectra jointly (Figure~\ref{fig:rv-2041}). We model the RVs as $\gamma+K_1u(t)$, where $u(t)$ is the RV curve predicted by the best-fit astrometric orbit with unit amplitude. For each spectrum, we calculate $\chi^2$ as a function of RV against a template of the Ca\,{\sc ii} triplet, and we then minimize the sum of the $\chi^2$ curves of all spectra over $K_1$ and $\gamma$, similar in spirit to the line-integral analysis of RVS cross-correlation functions by \citet{Bashi2026}. This yields $K_1=63\pm7.5$\,km\,s$^{-1}$, while a constant RV is worse by $\Delta\chi^2=82$. The astrometric orbit predicts $K_1=57$\,km\,s$^{-1}$, with a 16th--84th percentile range of 50--68\,km\,s$^{-1}$. The RVs thus vary as the astrometric orbit predicts, with an amplitude consistent with a dark companion. The joint fit to the astrometry and spectra gives $K_1=58^{+6}_{-5}$\,km\,s$^{-1}$.

\begin{figure*}[!t]
\centering
\includegraphics[width=0.97\textwidth]{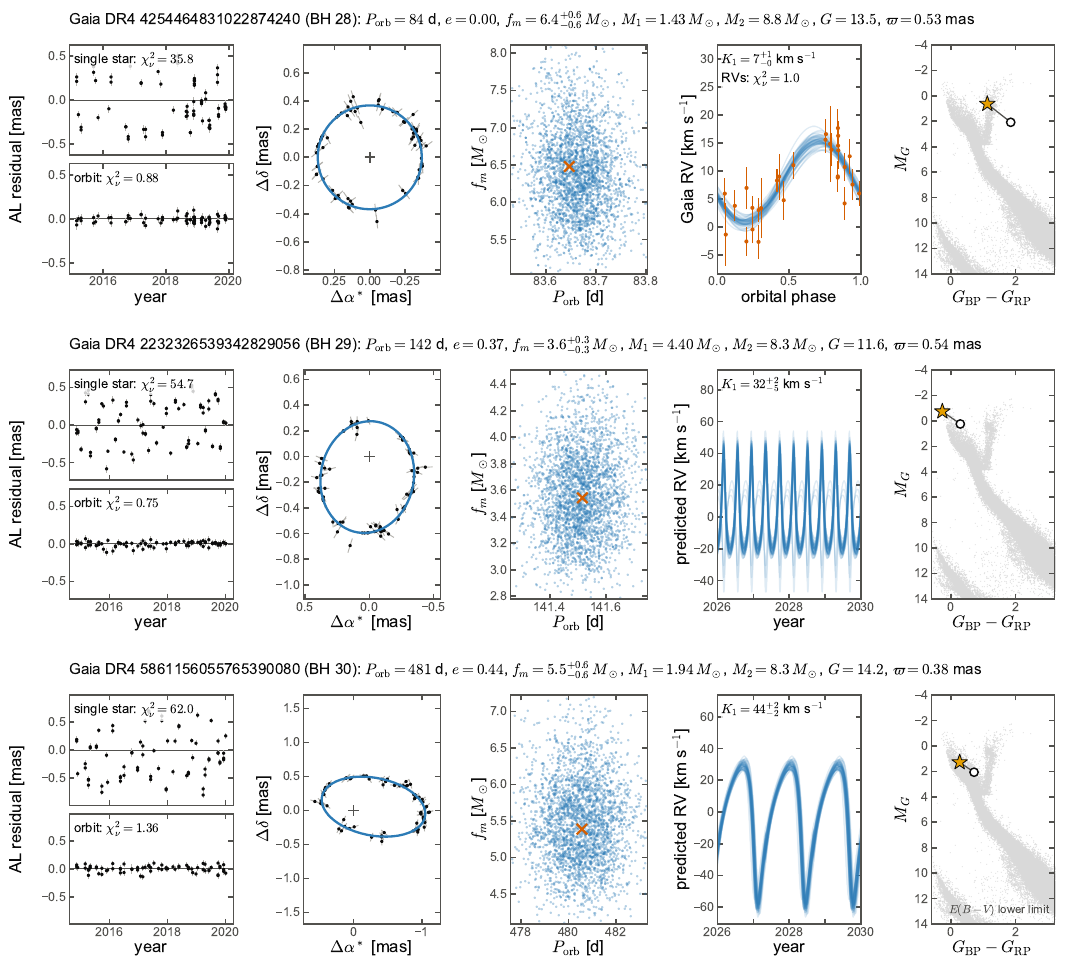}
\caption{Data and fits for the new BH candidates (1 of 3), in the order of Table~\ref{tab:bh}. Each row shows one source; the line above it gives the best-fit $P_{\rm orb}$ and $e$, $f_m$ (median and 16th--84th percentiles of the posterior), $M_1$, $M_2$, $G$, and the orbital parallax. From left to right: residuals of the single-star (top) and orbital (bottom) solutions; the photocenter orbit; posterior samples of $f_m$ versus $P_{\rm orb}$, with the best fit marked by a cross; RVs of the luminous star; and the color--magnitude diagram, with the observed (open circle) and dereddened (star) position of the source. The RV panel shows the curves predicted by 50 posterior samples, whose sign is not determined by the astrometry. Where DR4 epoch RVs are usable, they are shown in orange, with the sign and systemic velocity of the predicted curves fitted. For sources with joint fits to the astrometry and RVs (Table~\ref{tab:bh}, note $e$), all panels show the joint posterior.}
\label{fig:bh-new-1}
\end{figure*}

\begin{figure*}[!t]
\centering
\includegraphics[width=\textwidth]{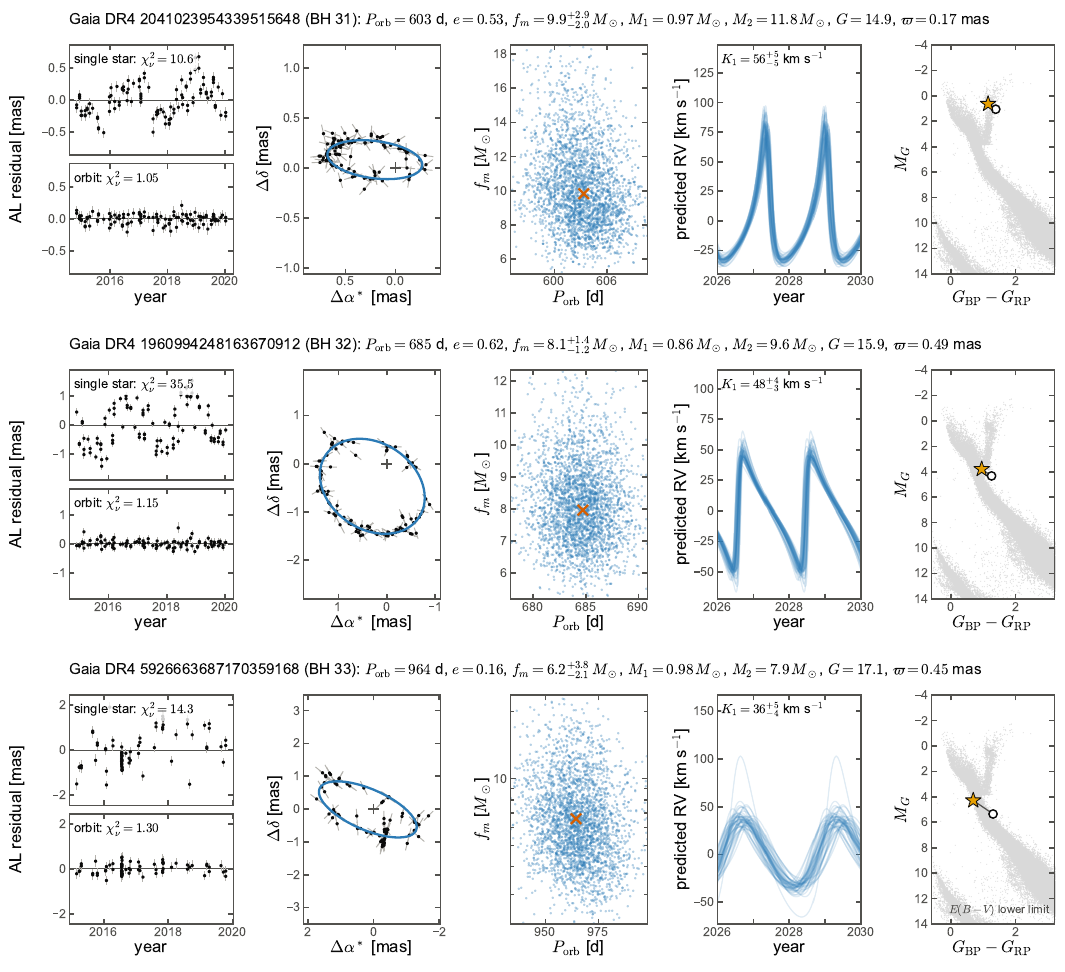}
\caption{Same as Figure~\ref{fig:bh-new-1}, for the new BH candidates (2 of 3).}
\label{fig:bh-new-2}
\end{figure*}

\begin{figure*}[!t]
\centering
\includegraphics[width=\textwidth]{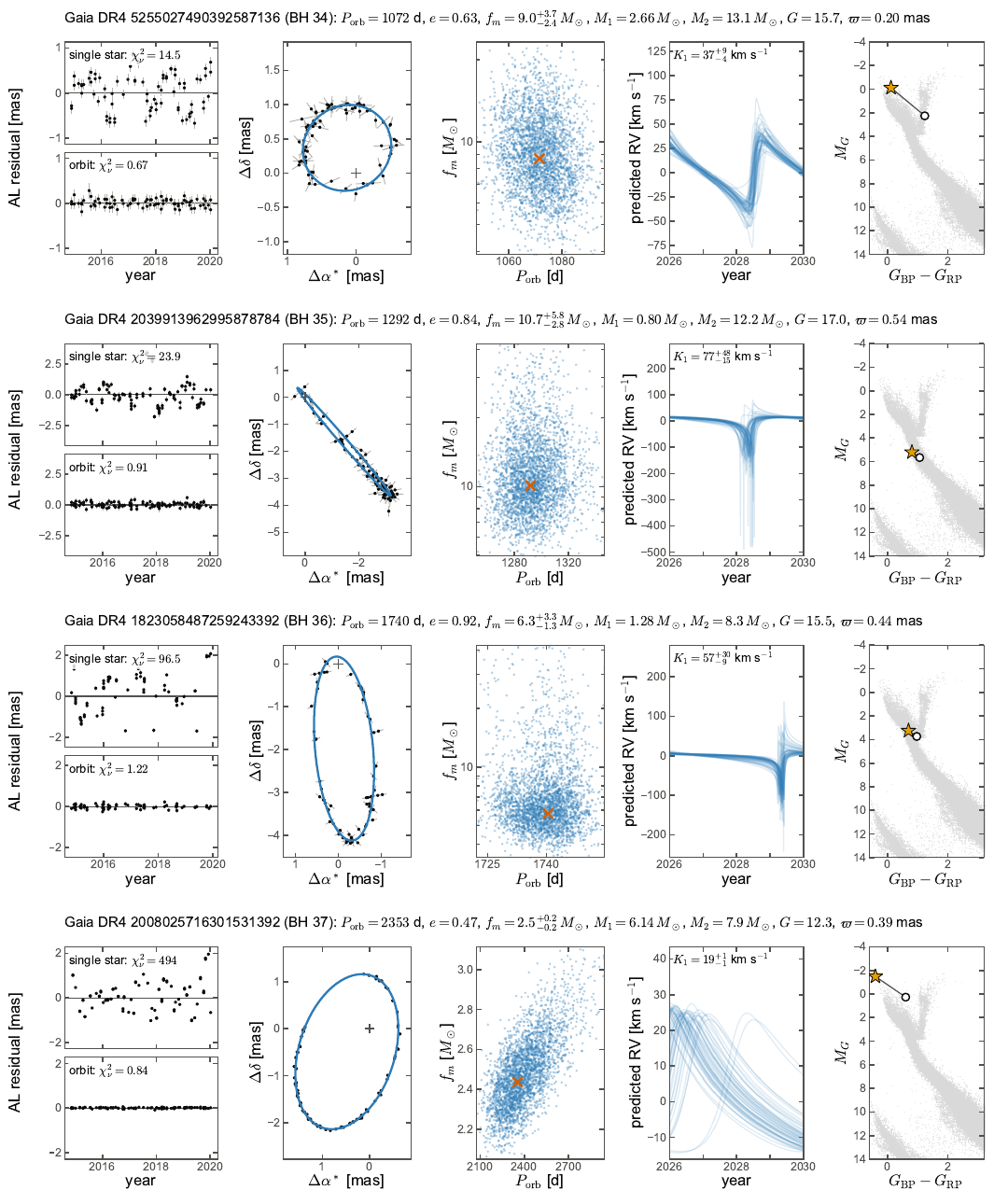}
\caption{Same as Figure~\ref{fig:bh-new-1}, for the new BH candidates (3 of 3).}
\label{fig:bh-new-3}
\end{figure*}

\subsection{False positives due to noise}
Because we search millions of solutions, sources in the noise tail could push binaries with ordinary companions past our mass cut. We estimate how often this is likely to occur from orbits injected into real epoch astrometry with realistic parallaxes: the injections of Section~\ref{sec:completeness-bh} and similar sets with other luminous stars and companions. Of the 167,000 injected orbits that pass cuts 3--8, $5\times10^{-4}$ have a fitted $f_m$ more than $5\sigma$ above the true value, compared to $3\times10^{-7}$ expected for Gaussian errors. For $6\times10^{-5}$, the fitted $f_m$ is more than five times the true value. Most of these large errors, however, occur at long fitted periods (70\% at $P_{\rm orb}>2000$\,d and 90\% at $P_{\rm orb}>1300$\,d), and mostly for sources with relatively low $\varpi/\sigma_\varpi$, where $a_0$, $P_{\rm orb}$, and $\varpi$ are partially degenerate. Applying these error rates, in bins of $P_{\rm orb}$, $\varpi/\sigma_\varpi$, and $a_0/\sigma_{a_0}$, to the 2.9 million catalog solutions without the high-$\chi^2$ flag that pass cuts 3--8 and imply $M_2<2\,M_\odot$ predicts about 19 false positives with $M_2>5\,M_\odot$,  all with $P_{\rm orb}>1300$\,d, $\varpi/\sigma_\varpi<20$, and $a_0/\sigma_{a_0}<20$. However, only two catalog solutions without the high-$\chi^2$ flag in this range pass cuts 3--8 and imply $M_2>5\,M_\odot$: BH\,23 (one of the candidates of \citealt{GaiaCollaboration2026BH}) and BH\,36. The injections, whose largest errors come mostly from luminous giants, which we do not consider in the BH search, thus overestimate the error rate for the catalog sources, and at most these two candidates could be false positives of this kind. For all other candidates, the expected number of false positives with $M_2$ at least as large is below 0.01. None of the simulated outliers pass visual inspection.

We conclude that it is unlikely any of our candidates are false-positives due to noise, but RV follow-up in the coming years will be important for validating their orbits and tightening constraints on the companion masses.

\section{Additional BH candidates}
\label{sec:bh-extra}

\begin{figure*}[!t]
\centering
\includegraphics[width=\textwidth]{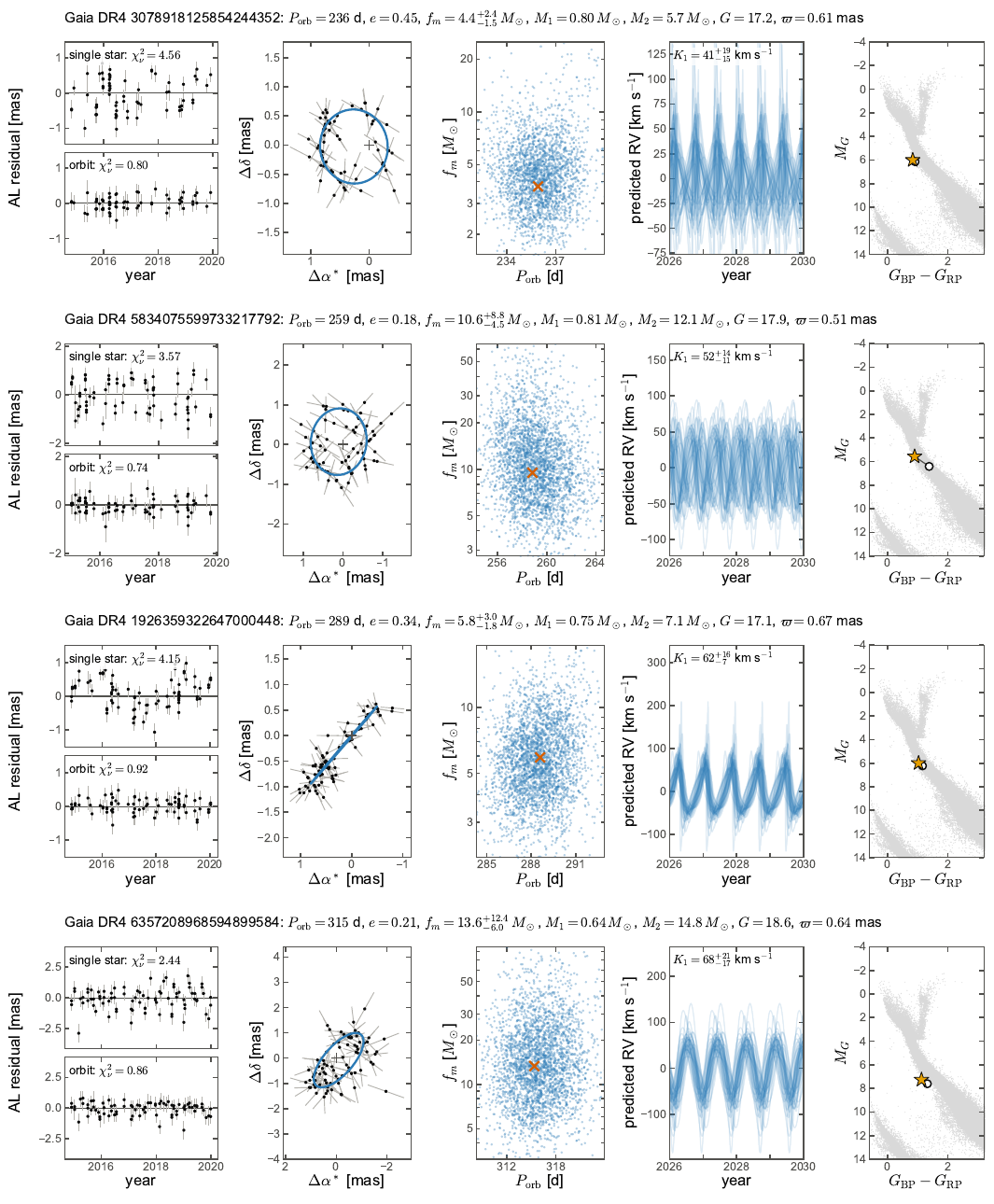}
\caption{Same as Figure~\ref{fig:bh-new-1}, for the four additional candidates that pass all cuts of the BH search except cut~3 and have $P_{\rm orb}>100$\,d (Section~\ref{sec:bh-extra}).}
\label{fig:bh-extra-1}
\end{figure*}

\begin{figure*}[!t]
\centering
\includegraphics[width=\textwidth]{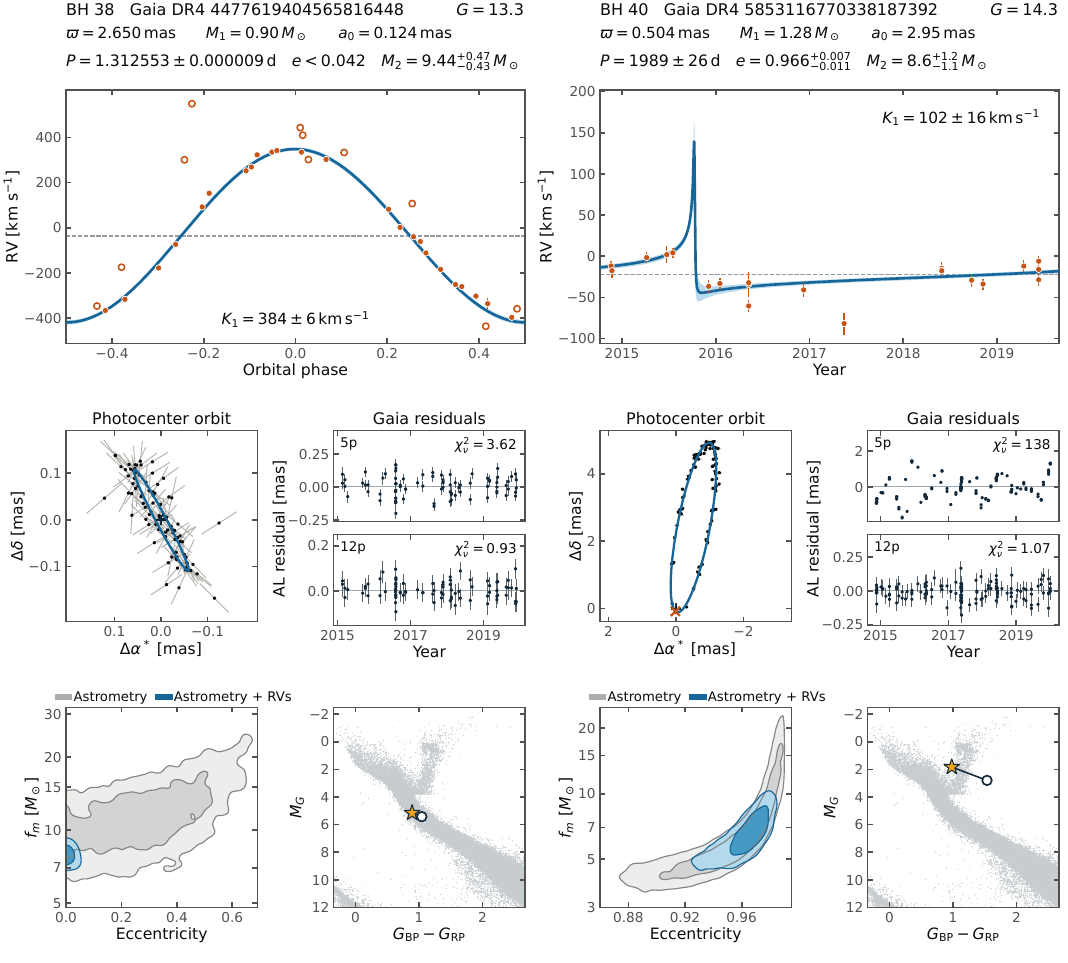}
\caption{BH\,38 (left) and BH\,40 (right).  BH 38 is a G dwarf orbiting a BH in a 1.3 d orbit, detected in both astrometry and RVs. We fit the 35 RVS spectra directly. The DR4 RVs (all flagged) are shown for comparison, with open orange circles marking deviations exceeding three times the quadrature sum of the RV error and half the central 68\% model interval. The orbit appears circular, with $e< 0.042$ at 95\% credibility. BH 40 is a rather eccentric giant + BH binary whose orbit is also confirmed by RVs; it will become a low-mass X-ray binary within $\sim$100 Myr.}
\label{fig:bh-extra-2}
\end{figure*}

\begin{figure*}[!t]
\centering
\includegraphics[width=\textwidth]{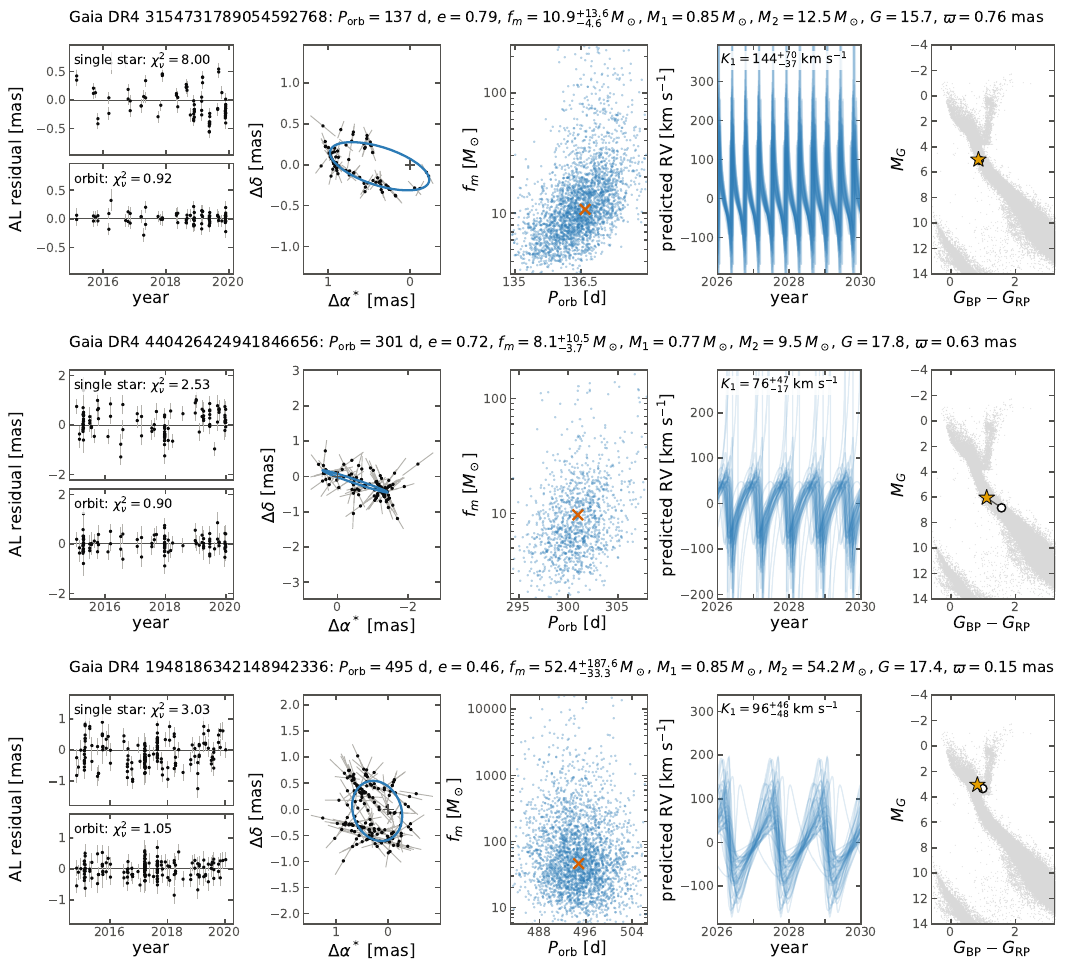}
\caption{Same as Figure~\ref{fig:bh-new-1} for the three additional candidates found by relaxing the basic cuts on the significance of the photocenter orbit or parallax (BHOI-128, BHOI-132, and BHOI-134, from top to bottom).}
\label{fig:bh-extra-3}
\end{figure*}

\begin{figure*}[!t]
\centering
\includegraphics[width=\textwidth]{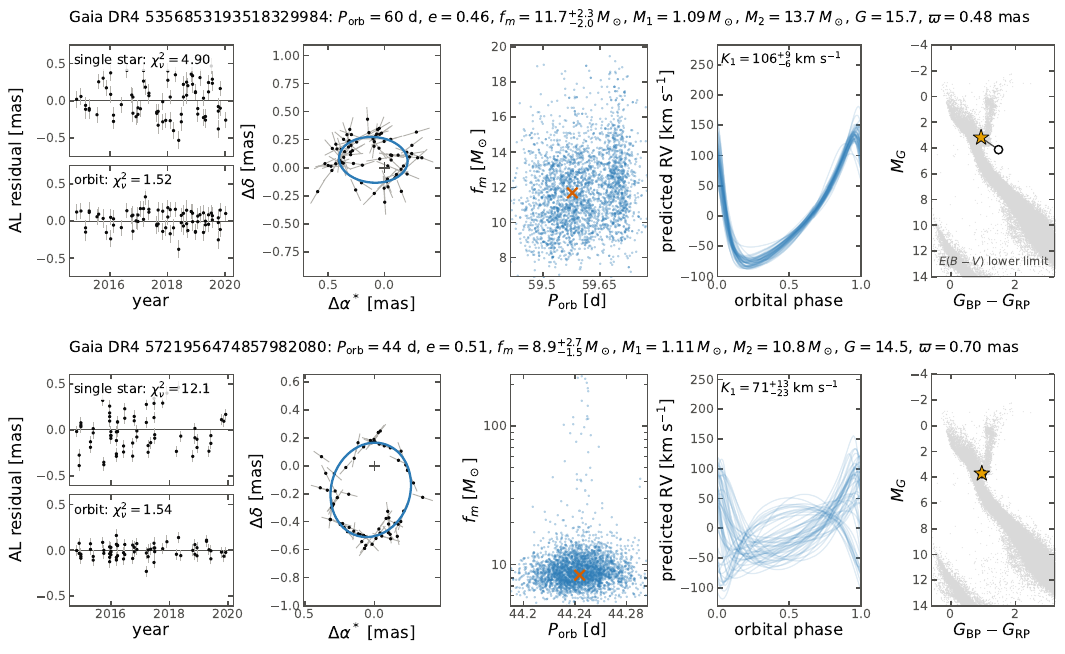}
\caption{Same as Figure~\ref{fig:bh-new-1}, for BH\,39 (top) and BHOI-127 (bottom). The fit for BH\,39 includes the RVS spectra. BHOI-127 (5721956474857982080) is in the catalog with the high-$\chi^2$ and \texttt{parallax-significance} flags (Section~\ref{sec:bh-extra}). The title and orbit show the best fit with $e\leq0.9$, which is the catalog solution; without this restriction, the fit reaches $e=0.99$, with $\chi^2$ lower by 4.1, by fitting the single deviant epoch near periastron. Both RV panels show the predicted curves folded at the best-fit period.}
\label{fig:bh-extra-4}
\end{figure*}

In the course of constructing and testing the catalog, we identified eleven {\it more} sources that we consider likely to host dormant BHs. They are not part of the BH sample of Section~\ref{sec:bh}: each fails at least one of its cuts, and four are not in the catalog at all. Their selection was not fixed in advance and is not described by a single sequence of cuts, so they should not be combined with the main sample in analyses that rely on its selection function (Section~\ref{sec:completeness}). We list them here because they will benefit from follow-up. We refer to the three systems whose orbits are independently supported by RVs as BH\,38, 39, and 40. We refer to the other eight as BHOI-127 to BHOI-134, continuing the numbering of the candidates listed by \citet{GaiaCollaboration2026BH}, whose identifiers run from Gaia-BHOI-001 to Gaia-BHOI-126. Table~\ref{tab:bh-extra} lists their properties, calculated in the same way as for Table~\ref{tab:bh}, and Figures~\ref{fig:bh-extra-1}--\ref{fig:bh-extra-4} show their data and fits. All but one of the luminous stars are dwarfs or subgiants, with $M_{G,0}=3.1$--7.3 and $M_1=0.64$--$1.11\,M_\odot$; the exception is a red giant. We selected them in five ways.

{\it Orbits with less significant parallaxes:} Four catalog solutions pass all cuts of the BH search except cut~3. Their orbital parallaxes have $\varpi/\sigma_\varpi=5.2$--11.0, below the thresholds of the \texttt{parallax-significance} flag at their periods (10.8--13.1; Equation~\ref{eq:plx-flag}). This flag mainly removes spurious short-period solutions with implausibly large $f_m$ (Section~\ref{sec:flags}). Of the 198 solutions that fail only cut~3, 101 also pass cuts 10 and 11, and only six of these have $P_{\rm orb}>100$\,d. Requiring in addition $f_m<50\,M_\odot$ and $M_{G,0}>2$ selects exactly the four. Because their parallaxes are less significant, their $f_m$ are less precise than those of the main candidates; these constraints can be tightened by RV follow-up.

{\it Short-period orbits supported by RVS spectra:} Two more catalog solutions, 4477619404565816448 ($P_{\rm orb}=1.31$\,d) and 5356853193518329984 (59.6\,d), also fail only cut~3. Short-period solutions that fail cut~3 are mostly spurious, but for these two objects, the DR4 epoch RVS spectra independently show the motion predicted by the astrometric orbit. Neither has valid epoch RVs: the pipeline flagged all 35 RVs of 4477619404565816448 as invalid, and 5356853193518329984 has none. We therefore fit the spectra together with the astrometry, as for BH\,31 (Section~\ref{sec:bh}). For 4477619404565816448 (BH\,38), a G dwarf at 380\,pc, we also fit a common scale factor for the widths of the Ca\,{\sc ii} lines. The data then favor a circular orbit ($e<0.042$ at 95\% credibility). The joint fit gives $K_1=384\pm6$\,km\,s$^{-1}$, $i=95\pm5^\circ$, and $M_2=9.44^{+0.47}_{-0.43}\,M_\odot$. The spectroscopic mass function, $7.7\pm0.4\,M_\odot$, is by itself a lower limit on the mass of the companion. The flagged pipeline RVs follow the same orbit (Figure~\ref{fig:bh-extra-2}, left). For 5356853193518329984 (BH\,39, Figure~\ref{fig:bh-extra-4}), a subgiant at 2.1\,kpc, the joint fit gives $K_1=106^{+8}_{-6}$\,km\,s$^{-1}$, $i=131\pm5^\circ$, $e=0.48\pm0.05$, and $M_2=13.7^{+2.3}_{-2.0}\,M_\odot$. The spectroscopic evidence for this source is weaker: the individual spectra are noisy, and RVs are barely measurable.

{\it Orbits that fail the basic cuts:} Three further candidates are not in the catalog. 3154731789054592768 and 440426424941846656 fail the requirement $a_0/\sigma_{a_0}>5$, with $a_0/\sigma_{a_0}=4.96$ and 4.66, and 1948186342148942336 fails $\varpi/\sigma_\varpi>5$, with $\varpi/\sigma_\varpi=1.7$. We identified these sources in a search of solutions that fail the basic or  catalog cuts, with $100<P_{\rm orb}<2000$\,d, $1.00<f_m<100\,M_\odot$, and weaker thresholds on significance and goodness of fit. For about 1600 such solutions that also passed cuts on image parameters, luminosity, surface gravity, and parallax significance, we required that the orbit improve the fit substantially over a single-star model, a model with scan-angle-dependent terms, and a cubic sky track, also when any single visit is removed. We also required that orbits fitted to the early and late halves of the data, and to alternating visits, each improve the fit to the complementary data.

{\it A long-period orbit supported by epoch RVs:} The tenth source, 5853116770338187392 (BH\,40), is a red giant at 2.0\,kpc in a highly eccentric orbit with $P_{\rm orb}\approx1990$\,d. It is not in the catalog, because its best-fit orbit has $e=0.985$, at which $a_0$ is poorly constrained by the astrometry alone ($a_0/\sigma_{a_0}=1.2$). The astrometry-only posterior nevertheless constrains the orbit well, with $e=0.96^{+0.02}_{-0.04}$ and $f_m=5.7^{+3.8}_{-1.2}\,M_\odot$. We identified it in a separate search for poorly constrained long-period orbits, in which we sampled the posterior of solutions with $P_{\rm orb}>1000$\,d and selected those whose $f_m$ exceeds $1\,M_\odot$ by at least $3\sigma$. Its 21 valid DR4 epoch RVs, from 14 visits on both sides of the 2015 periastron passage, follow the RV curve predicted by the astrometric orbit (Figure~\ref{fig:bh-extra-2}, right). Fitting only a systemic velocity and a scale factor to the predicted curve gives a scale of 0.95 (0.82--1.09), consistent with a dark companion. A joint fit to the astrometry and RVs gives $e=0.966^{+0.007}_{-0.011}$, $K_1=102\pm16$\,km\,s$^{-1}$, and $M_2=8.6^{+1.2}_{-1.1}\,M_\odot$. None of the RVs samples periastron itself; the next periastron passage is expected in early 2032.

Remarkably, the separation between the star and BH in BH 40 is only $\sim 10$ stellar radii at periastron, such that the source will be photometrically detectable as a low-amplitude ($\sim 10$ ppt) heartbeat star at that time. Because the star is evolving up the giant branch, tides will circularize and shrink the orbit within $\sim 100$ Myr, forming a symbiotic low-mass X-ray binary with an orbital period of $\sim 30$ d, similar to GRS 1915+105. We cannot help but wonder whether BH 40 is currently undergoing tertiary-driven high eccentricity migration \citep{Naoz2016, Burdge2024, Shariat2025}; its properties are suspiciously consistent with the ``giant channel'' proposed for formation of low-mass X-ray binaries in triples. In this case, the system would have a distant tertiary at a separation of $\sim 0.1-1$ arcsec; most likely, a WD.

{\it A catalog orbit with the high-$\chi^2$ flag.} The eleventh source, 5721956474857982080 (BHOI-127), is a subgiant at 1.4\,kpc with $P_{\rm orb}=44.2$\,d. It was flagged as a candidate by a search for candidates just beyond the catalog's goodness-of-fit cuts. It is in the catalog with the high-$\chi^2$ flag ($\chi^2_\nu=1.54$) and the \texttt{parallax-significance} flag ($\varpi/\sigma_\varpi=37.5$, just below the threshold of 40.0 at its period), so it fails cuts 1 and 3. Most of the excess $\chi^2$ comes from a single epoch 1\,d after periastron, which deviates by $3.7\sigma$; without it, $\chi^2_\nu=1.31$. Otherwise the orbit appears robust. %

\subsection{Purity of the BH candidates}
Most of our BH candidates were selected by astrometry alone and await confirmation with RVs. This is also true for most of the sources presented by \citet{GaiaCollaboration2026BH}. In all cases, there is nothing obviously problematic about the data, but we cannot exclude the possibility of spurious orbits due to an as yet unidentified systematic in the data. Despite the systems' long orbital periods, a few RV measurements over a period of a few months will in most cases be sufficient to test the orbits.

\subsection{Independent discovery of five BH candidates}
As we were submitting this manuscript, we learned of the independent discovery of five of our new BH candidates by \citet{Mouzykantskii2026}, who searched for BHs among DR4 sources with $G<16$ and \texttt{ruwe} $> 1.15$. They identified BH\,31, 32, 34, 36, and 40.  The orbital parameters and companion masses agree between our analyses for all five systems in common. For BH 34, which they show to be a Delta Scuti star, \citet{Mouzykantskii2026} obtain independent confirmation of the {\it Gaia} orbit using pulsation timing. They also report a sixth candidate, 1335844921954753024, which appears to be a metal-poor giant at a distance of $\sim 8$ kpc. That source has a long orbital period and $a_0/\sigma_{a_0}=3.2$ in our fits, below our catalog threshold of 5. However, it seems quite solid, and long-term RV follow-up should be able to pin down the orbit.

\begin{table*}
\centering
\footnotesize
\setlength{\tabcolsep}{4pt}
\renewcommand{\arraystretch}{1.45}
\caption{Additional BH candidates, which are not part of the sample of Section~\ref{sec:bh}, grouped by how they were selected (Section~\ref{sec:bh-extra}). BH\,38--BH\,40 have orbits supported by RVs; BHOI-127 to BHOI-134 continue the candidate numbering of \citet{GaiaCollaboration2026BH}. Other columns are as in Table~\ref{tab:bh}.\\
$^c$The extinction is a lower limit.\\
$^d$From a joint fit to the astrometry and the RVS spectra (BH\,38 and BH\,39) or the epoch RVs (BH\,40), assuming a dark companion (Section~\ref{sec:bh-extra}).}
\label{tab:bh-extra}
\begin{tabular}{lccccccccc}
\hline
source\_id & Name & $G$ & $\varpi$ & $P_{\rm orb}$ & $e$ & $f_m$ & $M_{G,0}$ & $M_1$ & $M_2$ \\
 & & & [mas] & [d] & & [$M_\odot$] & & [$M_\odot$] & [$M_\odot$] \\
\hline
\multicolumn{10}{l}{\it Fail only cut 3; RVS spectra show the predicted motion} \\
4477619404565816448$^d$ & BH\,38 & 13.3 & $2.650\pm0.010$ & $1.312553\pm0.000009$ & $0.013^{+0.016}_{-0.009}$ & $7.86^{+0.45}_{-0.41}$ & $5.2$ & $0.90^{+0.05}_{-0.05}$ & $9.44^{+0.47}_{-0.43}$ \\
5356853193518329984$^d$ & BH\,39 & 15.7 & $0.484\pm0.023$ & $59.599^{+0.096}_{-0.080}$ & $0.475^{+0.042}_{-0.051}$ & $11.7^{+2.3}_{-2.0}$ & $3.2^c$ & $1.09^{+0.12}_{-0.13}$ & $13.7^{+2.3}_{-2.0}$ \\
\hline
\multicolumn{10}{l}{\it Not in the catalog; epoch RVs follow the predicted orbit} \\
5853116770338187392$^d$ & BH\,40 & 14.3 & $0.504\pm0.013$ & $1989^{+26}_{-26}$ & $0.966^{+0.007}_{-0.011}$ & $6.54^{+1.12}_{-1.00}$ & $1.8^c$ & $1.28^{+0.27}_{-0.26}$ & $8.6^{+1.2}_{-1.1}$ \\
\hline
\multicolumn{10}{l}{\it Pass all cuts of the BH search except cut 3, with $P_{\rm orb}>100$\,d} \\
3078918125854244352 & BHOI-129 & 17.2 & $0.615\pm0.059$ & $236.0^{+1.4}_{-1.4}$ & $0.46^{+0.14}_{-0.13}$ & $4.4^{+2.4}_{-1.5}$ & $6.0$ & $0.80^{+0.05}_{-0.05}$ & $5.7^{+2.5}_{-1.6}$ \\
5834075599733217792 & BHOI-130 & 17.9 & $0.506\pm0.089$ & $259.0^{+2.0}_{-1.8}$ & $0.15^{+0.17}_{-0.10}$ & $10.6^{+8.8}_{-4.5}$ & $5.6$ & $0.81^{+0.08}_{-0.07}$ & $12.1^{+8.9}_{-4.6}$ \\
1926359322647000448 & BHOI-131 & 17.1 & $0.667\pm0.055$ & $288.4^{+1.6}_{-1.6}$ & $0.34^{+0.14}_{-0.14}$ & $5.8^{+3.0}_{-1.8}$ & $6.0$ & $0.75^{+0.05}_{-0.04}$ & $7.1^{+3.0}_{-1.9}$ \\
6357208968594899584 & BHOI-133 & 18.6 & $0.639\pm0.104$ & $315.8^{+3.1}_{-2.8}$ & $0.17^{+0.17}_{-0.12}$ & $13.6^{+12.4}_{-6.0}$ & $7.3$ & $0.64^{+0.06}_{-0.05}$ & $14.8^{+12.5}_{-6.1}$ \\
\hline
\multicolumn{10}{l}{\it In the catalog with the high-$\chi^2$ and \texttt{parallax-significance} flags (fails cuts 1 and 3)} \\
5721956474857982080 & BHOI-127 & 14.5 & $0.698\pm0.017$ & $44.243^{+0.018}_{-0.018}$ & $0.500^{+0.101}_{-0.095}$ & $8.9^{+2.7}_{-1.5}$ & $3.7$ & $1.11^{+0.07}_{-0.08}$ & $10.8^{+2.7}_{-1.6}$ \\
\hline
\multicolumn{10}{l}{\it Not in the catalog (fail the basic cuts)} \\
3154731789054592768 & BHOI-128 & 15.7 & $0.757\pm0.036$ & $136.47^{+0.58}_{-0.60}$ & $0.789^{+0.090}_{-0.095}$ & $10.9^{+13.6}_{-4.6}$ & $5.0$ & $0.85^{+0.06}_{-0.05}$ & $12.5^{+13.6}_{-4.7}$ \\
440426424941846656 & BHOI-132 & 17.8 & $0.633\pm0.086$ & $300.8^{+2.4}_{-2.4}$ & $0.58^{+0.20}_{-0.18}$ & $8.1^{+10.5}_{-3.7}$ & $6.0$ & $0.77^{+0.07}_{-0.06}$ & $9.5^{+10.5}_{-3.8}$ \\
1948186342148942336 & BHOI-134 & 17.4 & $0.152\pm0.060$ & $494.5^{+4.5}_{-4.3}$ & $0.42^{+0.15}_{-0.14}$ & $52^{+188}_{-33}$ & $3.1$ & $0.85^{+0.13}_{-0.08}$ & $54^{+188}_{-33}$ \\
\hline
\end{tabular}
\end{table*}

\section{Completeness}
\label{sec:completeness}

To measure the completeness of the catalog and of the BH search, we added simulated orbits to the epoch astrometry of real DR4 sources and processed the result with our pipeline. The simulated binaries thus have the same epochs, scan angles, uncertainties, and noise as real sources, including outliers and noise in excess of the rescaled uncertainties.

Because the pipeline is public, the selection function of the catalog is, in effect, the pipeline itself. For any binary, one can simulate its DR4 epoch astrometry, run it through the same fit and cuts, and check whether it would enter the catalog or pass the cuts of a particular search. The results in this section are examples of such calculations, for particular populations of orbits and luminous stars. A population model can instead simulate exactly the binaries it predicts, e.g. via Monte Carlo simulations. The epoch astrometry of a simulated binary can be produced in two ways. The first, which we use here, is to add its orbit to the epoch astrometry of a real source with similar magnitude and color. The second is to predict epochs, scan angles, and parallax factors from the scanning law and add Gaussian noise with the rescaled uncertainties of Section~\ref{sec:rescaling}. The \texttt{gaiamock.dr4} module provides functions for both the simulation and the fit. The second approach does not require the epoch astrometry, but it does not include outliers or the excess scatter that affects many real sources (Section~\ref{sec:completeness-catalog}), so it describes sources whose astrometry is well described by the rescaled uncertainties.

\subsection{Injections}
\label{sec:injections}

We selected 1,500 random host sources in each of seven bins of $G$ magnitude, in 900 randomly chosen regions of the sky. Host sources were required to have enough epochs for an orbital fit and no orbital solution of their own in the catalog. For each source, we added the AL displacement of a Keplerian photocenter orbit (Equation~\ref{eq:orbit-model}) to the observed positions. We drew $P_{\rm orb}$ log-uniformly between 10 and $10^{4.5}$\,d, $a_0$ log-uniformly between 0.05 and 50 times $\tilde{\sigma}$, the median rescaled epoch uncertainty of the host, and $e$ uniformly between 0 and 0.9, with random orientations and periastron phases. Each host received 12 orbits, giving 126,000 injections, which we fit with $P_{\rm min}=10$\,d. A second set of 31,500 injections, with $1<P_{\rm orb}<100$\,d, was fit with $P_{\rm min}=1$\,d, as for sources within 500\,pc. We count an injected orbit as recovered if it passes the catalog cuts and its fitted period is within 5\% or $3\sigma_{P_{\rm orb}}$ of the injected one.

\subsection{The full catalog}
\label{sec:completeness-catalog}

\begin{figure*}[!t]
\centering
\includegraphics[width=\textwidth]{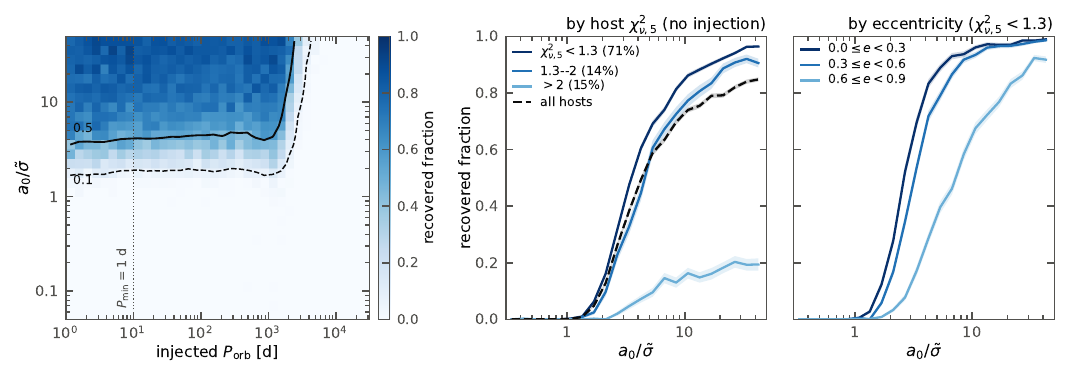}
\caption{Completeness of the catalog, from orbits injected into the epoch astrometry of 10,500 randomly selected DR4 sources. Left: fraction of injected orbits that are recovered with the correct period, as a function of period and photocenter semimajor axis, in units of $\tilde{\sigma}$, the median rescaled epoch uncertainty of the host. Contours show recovered fractions of 0.1 (dashed) and 0.5 (solid). Middle: recovered fraction versus $a_0/\tilde{\sigma}$ for $10<P_{\rm orb}<1000$\,d, for hosts grouped by $\chi^2_{\nu,5}$ {\it before} injection of an orbit. A significant fraction of sources have excess astrometric scatter due to systematics such as blending; for these, recovery is generally poor.
Right: the same for hosts with $\chi^2_{\nu,5}<1.3$, grouped by eccentricity. All panels include flagged solutions.}
\label{fig:completeness}
\end{figure*}

Figure~\ref{fig:completeness} shows the recovered fraction, which depends mainly on $a_0/\tilde{\sigma}$ and only weakly on period for $P_{\rm orb}\lesssim1500$\,d. For $10<P_{\rm orb}<1000$\,d, about half of the orbits with $4<a_0/\tilde{\sigma}<6.3$ are recovered, and 80\% of those with $a_0/\tilde{\sigma} > 10 $. At low amplitudes, most orbits are lost to the cut $a_0/\sigma_{a_0}>5$, which for a circular orbit and a typical source with 70 epochs corresponds to $a_0/\tilde{\sigma}\approx1.6$. Average completeness is lower for eccentric orbits.

Two effects keep the recovered fraction well below 1 even for large amplitudes. First, many sources have astrometry that scatters more than the rescaled uncertainties imply. Without an injected orbit, 22\% of the hosts have $\chi^2_{\nu,5}\geq1.5$. An orbit cannot absorb this excess noise, so an orbit injected into such a host usually fails our goodness-of-fit cut. For hosts with $\chi^2_{\nu,5}<1.3$, which make up 71\% of the sample, 92\% of orbits with $a_0/\tilde{\sigma}>10$ and $20<P_{\rm orb}<1000$\,d are recovered. Second, orbits with high eccentricities are harder to recover, because their periastron passages are often poorly sampled (right panel). For these well-behaved hosts and large amplitudes, 97\% of orbits with $e<0.6$ are recovered, compared to 73\% of those with $0.75\leq e<0.9$.

At fixed $a_0/\tilde{\sigma}$, the recovered fraction depends little on magnitude: for large amplitudes, it is 77--86\% at all $G<20$. Magnitude enters mainly through $\tilde{\sigma}$, which increases from 0.04\,mas at $G<14$ to 2.1\,mas at $G\approx20.5$. The recovered fraction has shallow minima near 1\,yr/4, 1\,yr/2, and 1\,yr, where 67--74\% of orbits with $a_0/\tilde{\sigma}>5$ are recovered, compared to 76\% at other periods. Near 1\,yr, the orbit and the parallax are partially degenerate.

Completeness falls steeply for periods longer than the $\approx5.5$\,yr baseline. Of orbits with $a_0/\tilde{\sigma}>5$, 77\% are recovered at $1000<P_{\rm orb}<1500$\,d, 39\% at 2000--2500\,d, and only 5\% at 3000--4000\,d. When the data cover only part of an orbit, $P_{\rm orb}$ and $a_0$ are degenerate, and the fits either run to the edge of the search domain or have $a_0/\sigma_{a_0}<5$.

\subsection{The BH search}
\label{sec:completeness-bh}

\begin{figure*}[p]
\centering
\includegraphics[width=\textwidth]{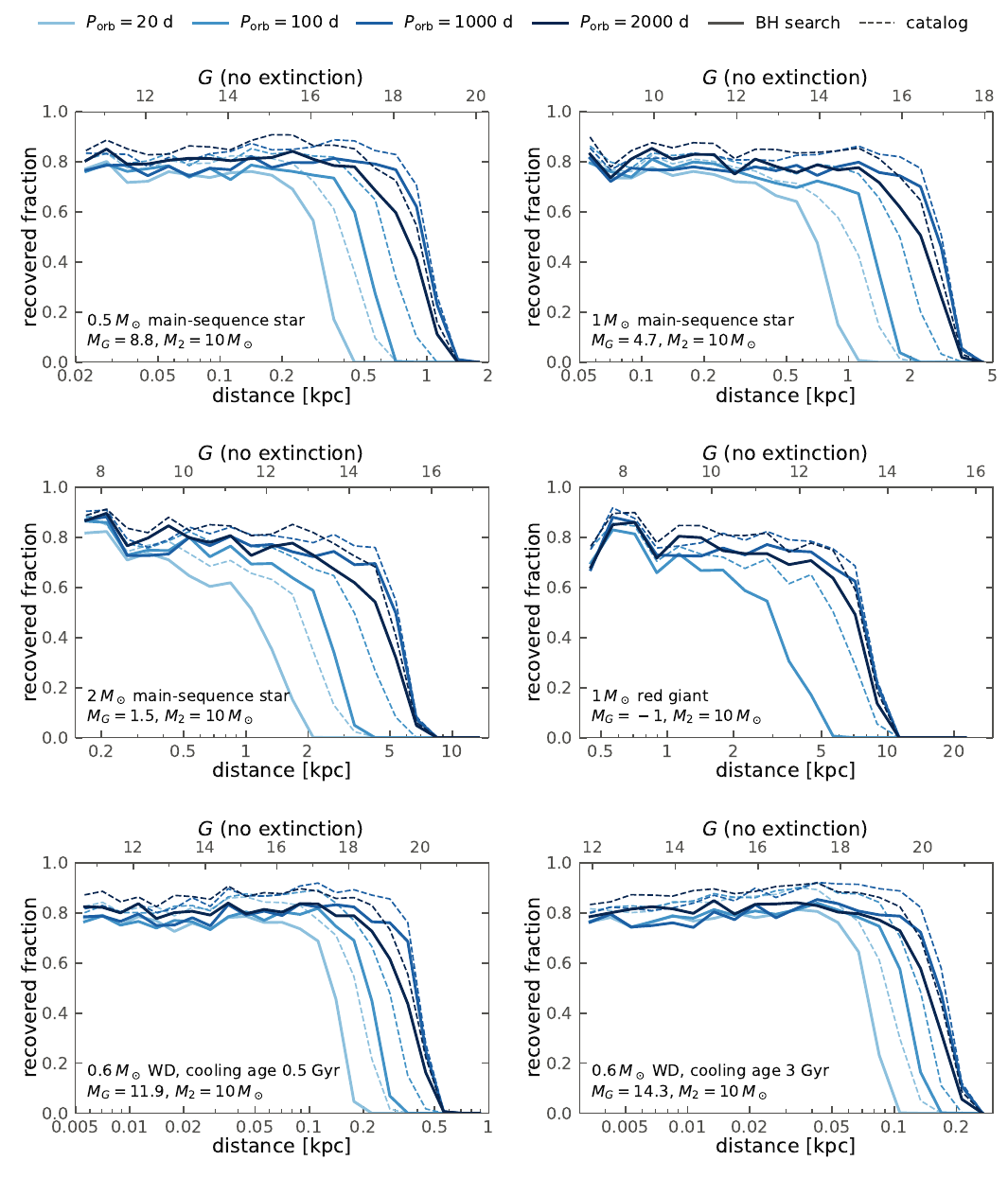}
\caption{Completeness of the BH search for a $10\,M_\odot$ dark companion around six kinds of luminous star, without extinction: main-sequence stars with $M_1=0.5\,M_\odot$ (top left), $1\,M_\odot$ (top right), and $2\,M_\odot$ (middle left), a $1\,M_\odot$ red giant with $M_G=-1$ (middle right), and a $0.6\,M_\odot$ white dwarf with a cooling age of 0.5\,Gyr (bottom left) or 3\,Gyr (bottom right). Colors show the injected orbital periods. Solid lines show the fraction of injected binaries that pass cuts 1, 3--8, and 11 of the BH search (Figure~\ref{fig:flowchart}); dashed lines show the fraction that pass the catalog cuts. The top axis shows the apparent magnitude of the star at each distance.}
\label{fig:bh-completeness}
\end{figure*}

To estimate the completeness of the BH search, we injected binaries with a $10\,M_\odot$ dark companion around six kinds of luminous star: main-sequence stars with $M_1=0.5$, 1, and $2\,M_\odot$ ($M_G=8.8$, 4.7, and 1.5, from solar-metallicity MIST models), a red giant with $M_1=1\,M_\odot$ and $M_G=-1$, and a $0.6\,M_\odot$ white dwarf with a cooling age of 0.5 or 3\,Gyr ($M_G=11.9$ and 14.3, from the La Plata models of \citealt{Camisassa2016}). For each, we injected about 12,000 binaries at each of $P_{\rm orb}=20$, 100, 1000, and 2000\,d, with distances drawn log-uniformly over at least a factor of 100, using hosts with the corresponding apparent magnitude and ignoring extinction. Eccentricities and orientations are drawn as above. For the red giant, we omit $P_{\rm orb}=20$\,d, because a giant with a radius of about $27\,R_\odot$ would overflow its Roche lobe at $P_{\rm orb}\lesssim50$\,d. We then applied cuts 1, 3--8, and 11 of the BH search (Figure~\ref{fig:flowchart}), calculating $M_2$ from the fitted $f_m$ and the true $M_1$.

Figure~\ref{fig:bh-completeness} shows the results. At close distances, 75--90\% of the injected binaries are selected, a limit set by host noise as in Section~\ref{sec:completeness-catalog}. Binaries with $P_{\rm orb}=1000$ and 2000\,d are selected out to the largest distances: at least half of those with $P_{\rm orb}=1000$\,d are selected out to about 1.0, 2.5, and 4.7\,kpc for the 0.5, 1, and $2\,M_\odot$ main-sequence stars, 8\,kpc for the red giant, and 400 and 150\,pc for the white dwarfs with cooling ages of 0.5 and 3\,Gyr, and those with $P_{\rm orb}=2000$\,d out to similar or slightly smaller distances. Binaries with shorter periods have smaller orbits, and many of them are removed by the \texttt{parallax-significance} flag, which requires $\varpi/\sigma_\varpi>23$ at $P_{\rm orb}=100$\,d and $\varpi/\sigma_\varpi>68$ at 20\,d. Those with $P_{\rm orb}=100$\,d are selected out to about half the distance of those with 1000\,d, and those with 20\,d out to about a quarter. The white dwarfs become too faint before their orbits become too small, so for them the period matters less. At larger distances, binaries eventually fail the requirement $\varpi/\sigma_\varpi>5$.

\filbreak\section{Purity}
\label{sec:purity}

We tested the solutions of orbits in the catalog with DR4 epoch RVs \citep{Sartoretti2026, Blomme2026}, which are independent of the astrometry. Of the unflagged solutions, 0.99 million have at least 20 epoch RVs with $G_{\rm RVS}\leq13$. For each, we fit the RVs with the RV curve predicted by the astrometric orbit, holding $P_{\rm orb}$, $e$, $\omega$, and the time of periastron fixed and fitting only the systemic velocity and the semi-amplitude. We consider a solution confirmed if its orbit fits the RVs better than at least 199 of 200 orbits of other catalog solutions. We restrict the test to the 0.44 million solutions whose RVs should detect the orbit if the companion is dark ($\Delta\chi^2>50$ relative to a constant RV). Of these, 92\% are confirmed, compared to 0.5\% when the orbit of another source is tested in the same way. This is a lower limit on the purity: luminous companions, which dilute the RV signal, triples, RV jitter, and errors in the predicted phase cause some real orbits to fail the test, and 80\% of the unconfirmed solutions do have significantly variable RVs.

For the 37,000 testable unflagged solutions without any orbital or acceleration solution in DR4, all at $G<16.5$, the confirmed fraction is 85\%, compared to 90\% for solutions with consistent NSS orbits and the same distributions of $P_{\rm orb}$, $a_0/\sigma_{a_0}$, and expected signal. If the latter are all real, this implies a purity of 94\% for the new solutions with $P_{\rm orb}>10$\,d (at shorter periods, where there is no NSS comparison sample, 92\% are confirmed). The purity ranges from 87\% at $5<a_0/\sigma_{a_0}<7$ to 99\% at $a_0/\sigma_{a_0}>30$, and from 95--98\% at $P_{\rm orb}<300$\,d to 79\% at $1000<P_{\rm orb}<3000$\,d. For new solutions with only the high-$\chi^2$ flag, it is 87\%. Where DR4 also provides an SB1 orbit \citep{Damerdji2026}, its period agrees with ours for 93\% of the new solutions, compared with 88\% for solutions with NSS orbits at the same periods.

\section{Summary}
\label{sec:summary}

We have reprocessed the {\it Gaia} DR4 epoch astrometry of all sources and fit astrometric orbits to every source that is not well fit by a single-star model. Our main results are as follows:
\begin{enumerate}
 \item {\it The pipeline:} We average the CCD-level astrometry within each transit, rescale the epoch uncertainties with an empirical calibration that depends on magnitude and color (Section~\ref{sec:rescaling}; Figure~\ref{fig:epoch-scale}), correct a color-dependent offset between {\it Gaia}'s two fields of view that affects bright red stars (Appendix~\ref{app:al-template}), and fit orbits to the 433 million sources with $\chi^2_{\nu,5}>1.30$ (Section~\ref{sec:epochs}; Figure~\ref{fig:flowchart}). The code is available on \href{https://github.com/kareemelbadry/gaiamock}{GitHub}.
 \item {\it The {\upshape\textsc{OpenOrbit}} catalog:} Cuts on significance, goodness of fit, scan-angle-dependent signals, alternate periods, and implausibly large parallaxes (Figures~\ref{fig:scan-example} and \ref{fig:rules}) leave 4.1 million solutions, 89\% of which have no quality flag (Section~\ref{sec:quality}; Figures~\ref{fig:funnel} and \ref{fig:fm-porb-flags}). Most flagged solutions are long-period orbits whose period and $a_0$ should be regarded as lower limits; for these, we provide posterior percentiles (Figures~\ref{fig:long-period-examples} and \ref{fig:sampled-a0}). For each solution, the catalog provides the fitted parameters and their covariance matrix, the Campbell elements, $f_m$, the statistics used in the quality cuts, and  a set of flags (Section~\ref{sec:catalog}).
 \item {\it Comparison to DR4:} Excluding solutions with the \texttt{long-period} flag, the \textsc{OpenOrbit} catalog contains 84\% of the astrometric orbits of the NSS pipeline, as well as 0.56 million orbits with no orbital or acceleration solution in DR4 (Section~\ref{sec:dr4-comparison}; Figures~\ref{fig:nss-comparison} and \ref{fig:gof-comparison}). The  \textsc{OpenOrbit} catalog generally uses more stringent goodness-of-fit cuts than the DR4 catalogs. Where our period disagrees with the NSS period, independent evidence usually favors ours (Figure~\ref{fig:period-mismatch}), but agreement is good in the vast majority of cases.
 High-significance orbits that are missing from DR4 exist but are rare; within 200\,pc, most of have transits with multiple image peaks (Figure~\ref{fig:missed-orbits}). Because we search down to periods of 1 d, whereas the DR4 NSS pipeline searched only down to 10 d, our catalog contains many short-period orbits missing from the NSS catalog.

 \item {\it White dwarfs:} 455 orbits without flags fall on the WD cooling track in the CMD (Section~\ref{sec:wd}; Figure~\ref{fig:wd-hosts}). Most of the significant orbits are nearly circular, and most companions are probably also WDs. Light from the companions biases the CMD masses of the luminous WDs low. Adopting spectroscopic masses, where available, we find that most binaries in the sample contain two CO WDs with typical masses of $0.6\,M_\odot$, and little dependence on orbital period. We identify several promising WD + NS candidates.
 \item {\it Planets and brown dwarfs:} Most solutions that imply brown dwarf-mass companions are near-equal-mass stellar binaries, while most of those that imply planetary-mass companions have single-star hosts (Section~\ref{sec:planets}; Figure~\ref{fig:planet-bd-cmd}). Our search uses higher significance thresholds than the DR4 exoplanet pipeline and is thus less complete -- but likely more pure -- than it within 200 pc. It adds tens of thousands of candidates beyond 200 pc.
 \item {\it BHs:} A search for massive dark companions (Section~\ref{sec:bh}; Figure~\ref{fig:m2-cmd}) yields 34 candidates: 24 of the 26 BHs of \citet{GaiaCollaboration2026BH}, and 10 new candidates (Figures~\ref{fig:bh-new-1}--\ref{fig:bh-new-3}), which are typically more distant and have more luminous stars (Figure~\ref{fig:bh-properties}). We also identify eleven additional BH candidates that fail at least one of the cuts but merit follow-up, three of which (BH\,38--BH\,40) have orbits supported by RVs (Section~\ref{sec:bh-extra}; Table~\ref{tab:bh-extra}). RV follow-up of these systems is ongoing and will be reported in the future.
 \item {\it Completeness.} Injections into real epoch astrometry show that the recovered fraction depends mainly on $a_0/\tilde{\sigma}$, and is limited to about 80\% by systematics in the epoch astrometry (Section~\ref{sec:completeness}; Figure~\ref{fig:completeness}). For $10\,M_\odot$ companions with $P_{\rm orb}=1000$\,d, the BH search is at least 50\% complete out to about 1.0, 2.5, and 4.7\,kpc for main-sequence stars of 0.5, 1, and $2\,M_\odot$, and 8\,kpc for red giants with $M_G=-1$; for $P_{\rm orb}=100$ and 20\,d, it reaches about a half and a quarter as far (Figure~\ref{fig:bh-completeness}). Because the pipeline is public, similar calculations can be done for any population of binaries.
 \item {\it Purity.} DR4 epoch RVs follow the astrometric orbit for 92\% of the 0.44 million unflagged solutions they can test, providing a lower limit on the purity of the catalog in the bright regime (Section~\ref{sec:purity}). Compared to solutions with NSS orbits, the new solutions have a purity of 94\%, which decreases toward low $a_0/\sigma_{a_0}$ and long periods.
\end{enumerate}

Our work leaves significant room for future improvements. Most significantly, the epoch astrometry of many sources is perturbed by the presence of close companions with varying degrees of blending. Careful modeling of these perturbations could likely recover many orbits that are currently missed.

\section*{acknowledgments}

We thank Aditya Vijaykumar, Adrian Price-Whelan, Katie Breivik, Tom Wagg, and Berry Holl for useful discussions. We are grateful to the organizers and participants of the Pasadena Gaia DR4 hackathon, hosted at the Carnegie Observatories, and the 2026 Gaia Relay in Santa Barbara, hosted at the Kavli Institute for Theoretical Physics, for discussions that facilitated this work. We thank the {\it Gaia} Data Processing and Analysis Consortium for working to produce the {\it Gaia} data over the last two decades. This research was supported by NSF Grant AST-2540180, a Research Fellowship from the Alfred P. Sloan Foundation, and a Packard Fellowship for Science and Engineering from the David and Lucile Packard Foundation.

We used AI models, primarily Anthropic's Claude Opus 5.5 and OpenAI's Astra 6.3, extensively in this project for data analysis and figure preparation.

This work has made use of data from the European Space Agency (ESA) mission {\it Gaia} (\url{https://www.cosmos.esa.int/gaia}), processed by the {\it Gaia} Data Processing and Analysis Consortium (DPAC, \url{https://www.cosmos.esa.int/web/gaia/dpac/consortium}). Funding for the DPAC has been provided by national institutions, in particular the institutions participating in the {\it Gaia} Multilateral Agreement.

Funding for the Sloan Digital Sky Survey V has been provided by the Alfred P. Sloan Foundation, the Heising-Simons Foundation, the National Science Foundation, and the Participating Institutions. SDSS acknowledges support and resources from the Center for High-Performance Computing at the University of Utah. SDSS telescopes are located at Apache Point Observatory, funded by the Astrophysical Research Consortium and operated by New Mexico State University, and at Las Campanas Observatory, operated by the Carnegie Institution for Science. The SDSS web site is \href{https://www.sdss.org/}{\texttt{www.sdss.org}}. SDSS is managed by the Astrophysical Research Consortium for the Participating Institutions of the SDSS Collaboration, including the Carnegie Institution for Science, Chilean National Time Allocation Committee (CNTAC) ratified researchers, Caltech, the Gotham Participation Group, Harvard University, Heidelberg University, The Flatiron Institute, The Johns Hopkins University, L'Ecole polytechnique f\'{e}d\'{e}rale de Lausanne (EPFL), Leibniz-Institut f\"{u}r Astrophysik Potsdam (AIP), Max-Planck-Institut f\"{u}r Astronomie (MPIA Heidelberg), Max-Planck-Institut f\"{u}r Extraterrestrische Physik (MPE), Nanjing University, National Astronomical Observatories of China (NAOC), New Mexico State University, The Ohio State University, Pennsylvania State University, Smithsonian Astrophysical Observatory, Space Telescope Science Institute (STScI), the Stellar Astrophysics Participation Group, Universidad Nacional Aut\'{o}noma de M\'{e}xico, University of Arizona, University of Colorado Boulder, University of Illinois at Urbana-Champaign, University of Toronto, University of Utah, University of Virginia, Yale University, and Yunnan University.

This work used computing resources and data services provided by the Flatiron Institute, including the Gaia DR4 mirror and computing infrastructure supported by the Scientific Computing Core at the Flatiron Institute, a division of the Simons Foundation. The computations presented here were conducted in the Resnick High Performance Computing Center, a facility supported by the Resnick Sustainability Institute at the California Institute of Technology.

\section*{Data availability}
The \textsc{OpenOrbit} catalog, including the covariance matrices of all solutions, is released together with this paper. All the {\it Gaia} epoch astrometry is already public. A compressed, epoch-averaged version of the astrometry will be released with the published version of this paper. The code used to reduce the epoch astrometry and fit the orbits is part of the \texttt{gaiamock} package (\url{https://github.com/kareemelbadry/gaiamock}). Its \texttt{gaiamock.dr4} module reproduces catalog solutions from the public DR4 epoch astrometry.

\bibliographystyle{mnras}
\bibliography{manuscript}

\begin{appendix}
\renewcommand*{\theHfigure}{appendix.\thesection.\arabic{figure}}
\renewcommand*{\theHtable}{appendix.\thesection.\arabic{table}}
\section{Previously identified BHs}
\label{app:bh-dpac}

\begin{figure*}[!t]
\centering
\includegraphics[width=\textwidth]{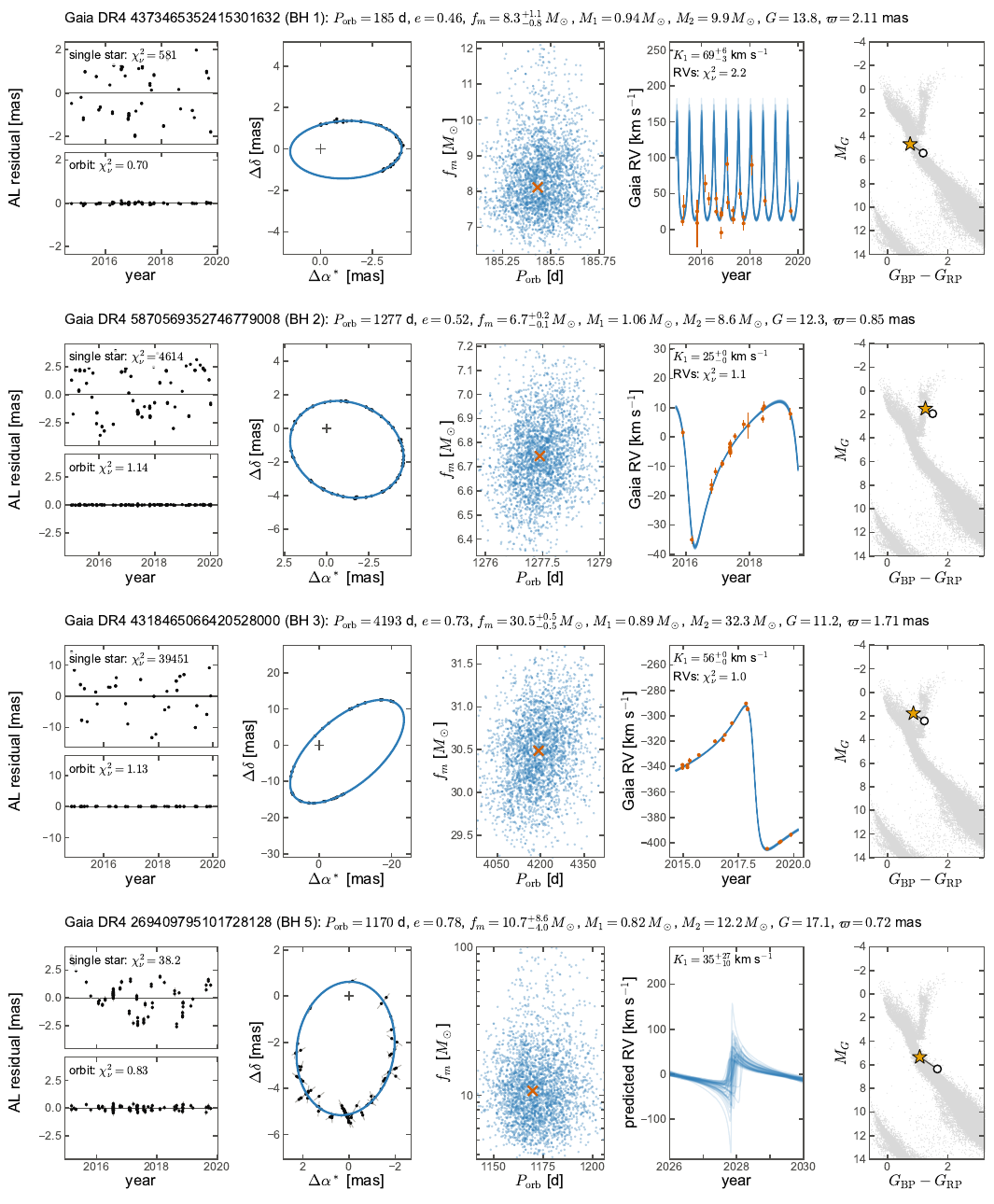}
\caption{Same as Figure~\ref{fig:bh-new-1}, for BH\,1, 2, 3, and 5 of \citet{GaiaCollaboration2026BH}.}
\label{fig:bh-dpac-1}
\end{figure*}

\begin{figure*}[!t]
\centering
\includegraphics[width=\textwidth]{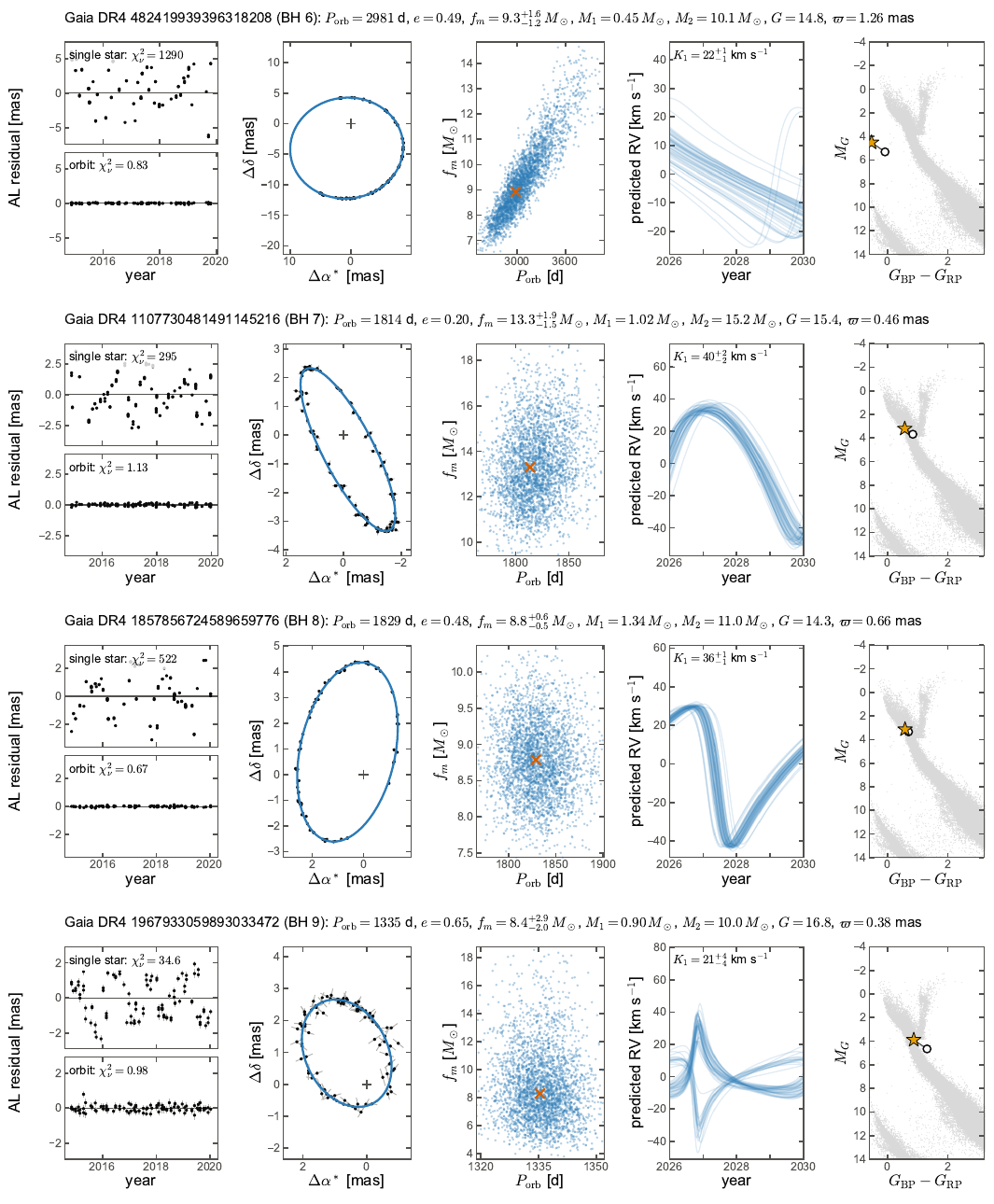}
\caption{Same as Figure~\ref{fig:bh-new-1}, for BH\,6, 7, 8, and 9.}
\label{fig:bh-dpac-2}
\end{figure*}

\begin{figure*}[!t]
\centering
\includegraphics[width=\textwidth]{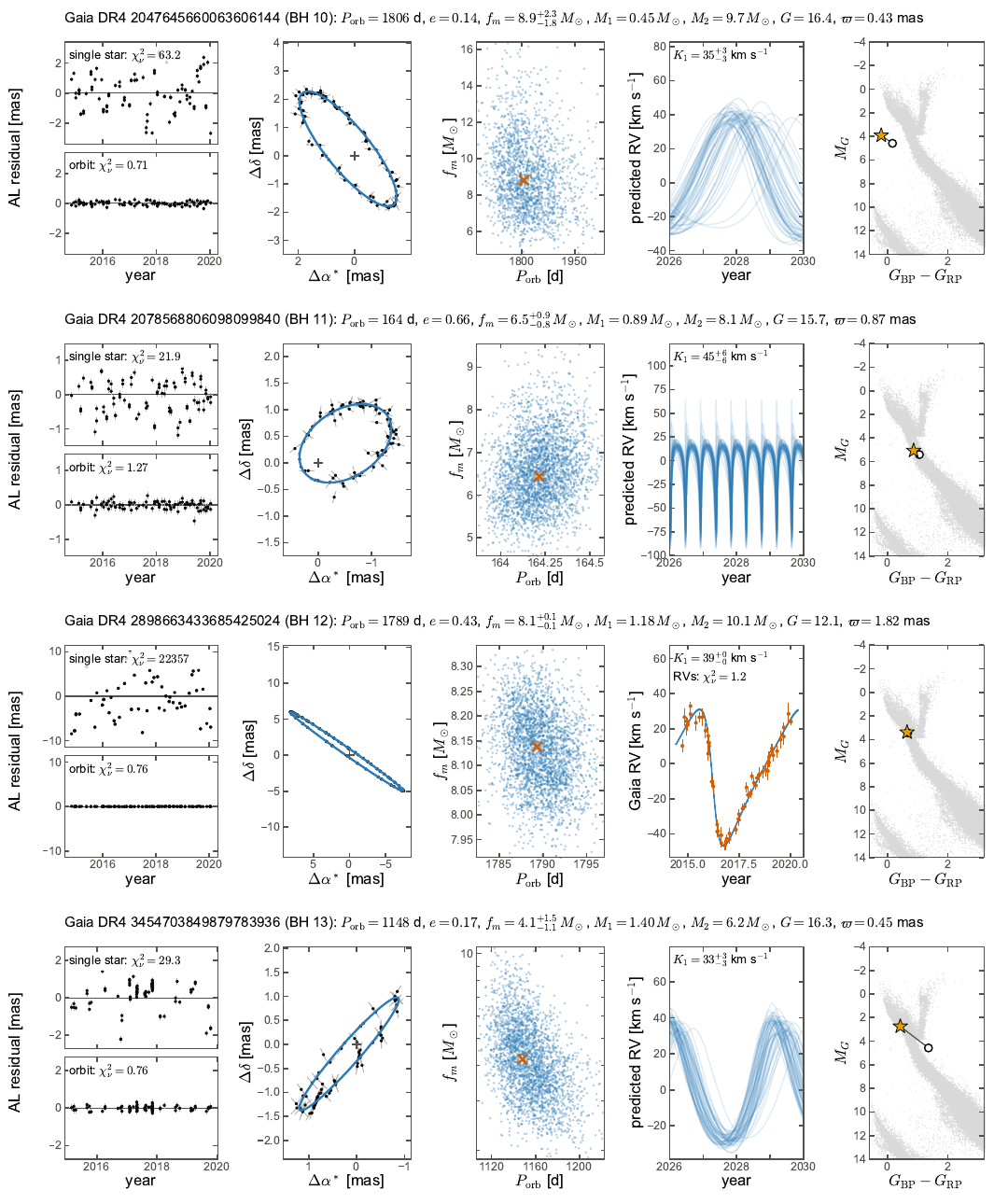}
\caption{Same as Figure~\ref{fig:bh-new-1}, for BH\,10, 11, 12, and 13.}
\label{fig:bh-dpac-3}
\end{figure*}

\begin{figure*}[!t]
\centering
\includegraphics[width=\textwidth]{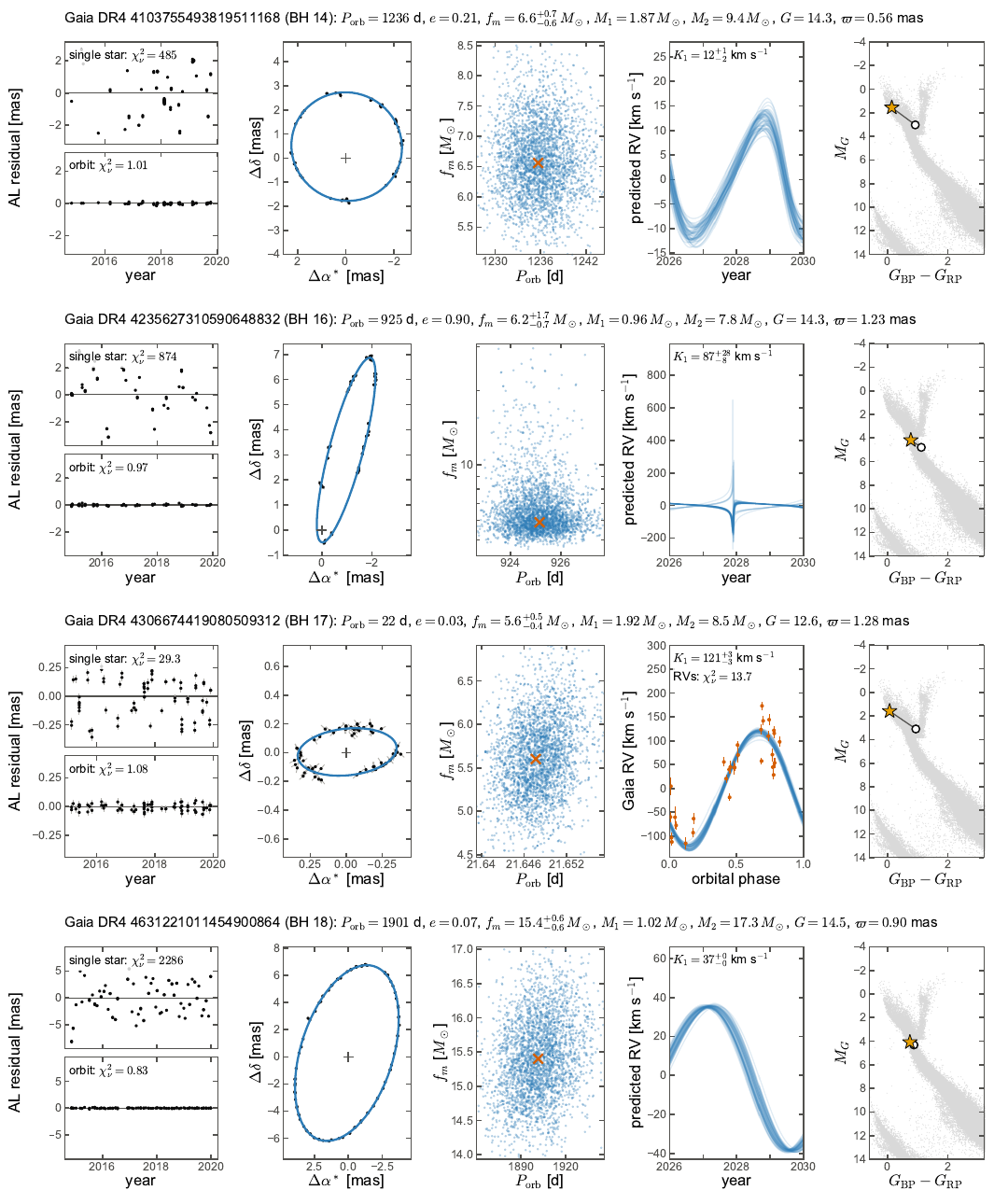}
\caption{Same as Figure~\ref{fig:bh-new-1}, for BH\,14, 16, 17, and 18.}
\label{fig:bh-dpac-4}
\end{figure*}

\begin{figure*}[!t]
\centering
\includegraphics[width=\textwidth]{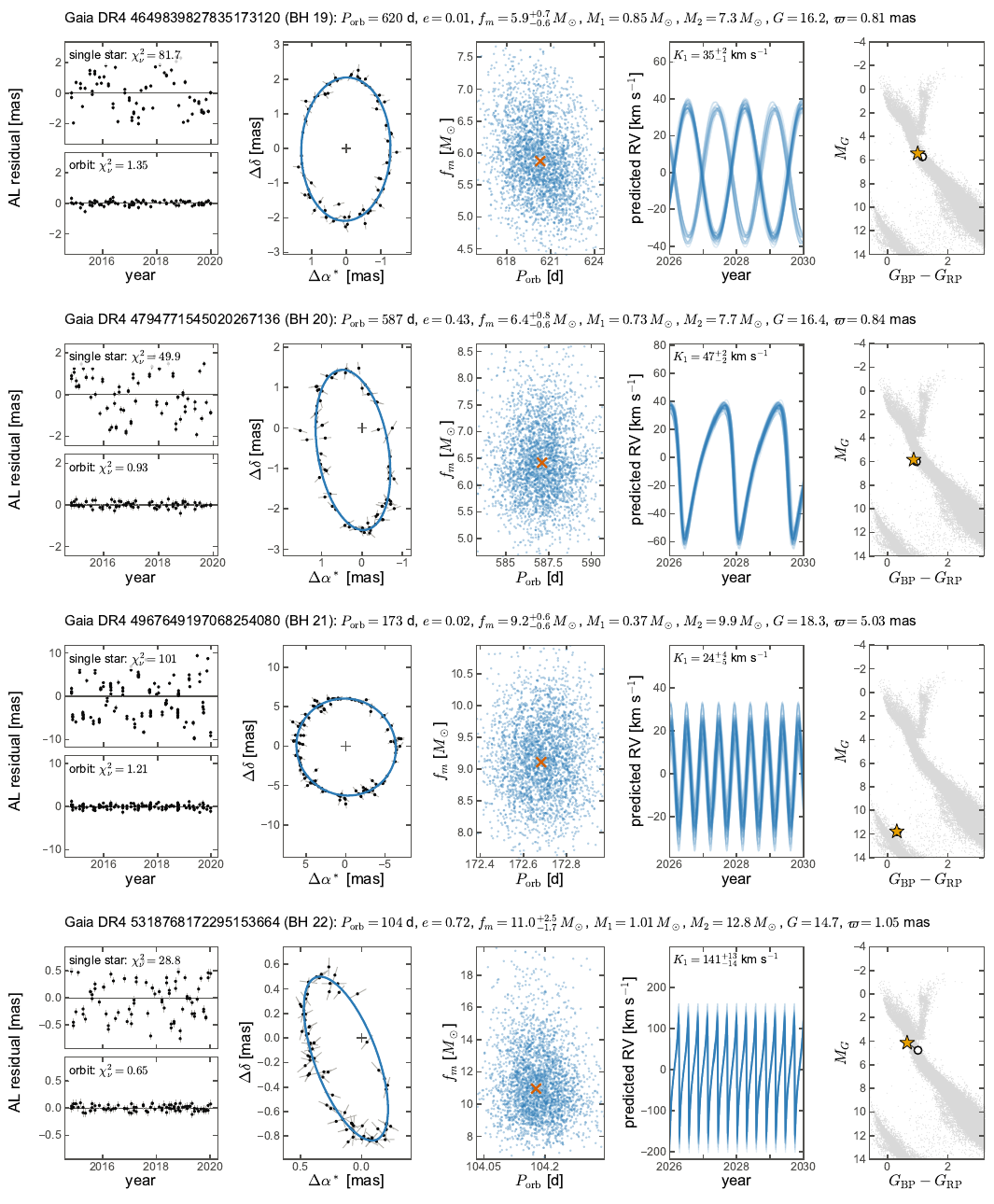}
\caption{Same as Figure~\ref{fig:bh-new-1}, for BH\,19, 20, 21, and 22.}
\label{fig:bh-dpac-5}
\end{figure*}

\begin{figure*}[!t]
\centering
\includegraphics[width=\textwidth]{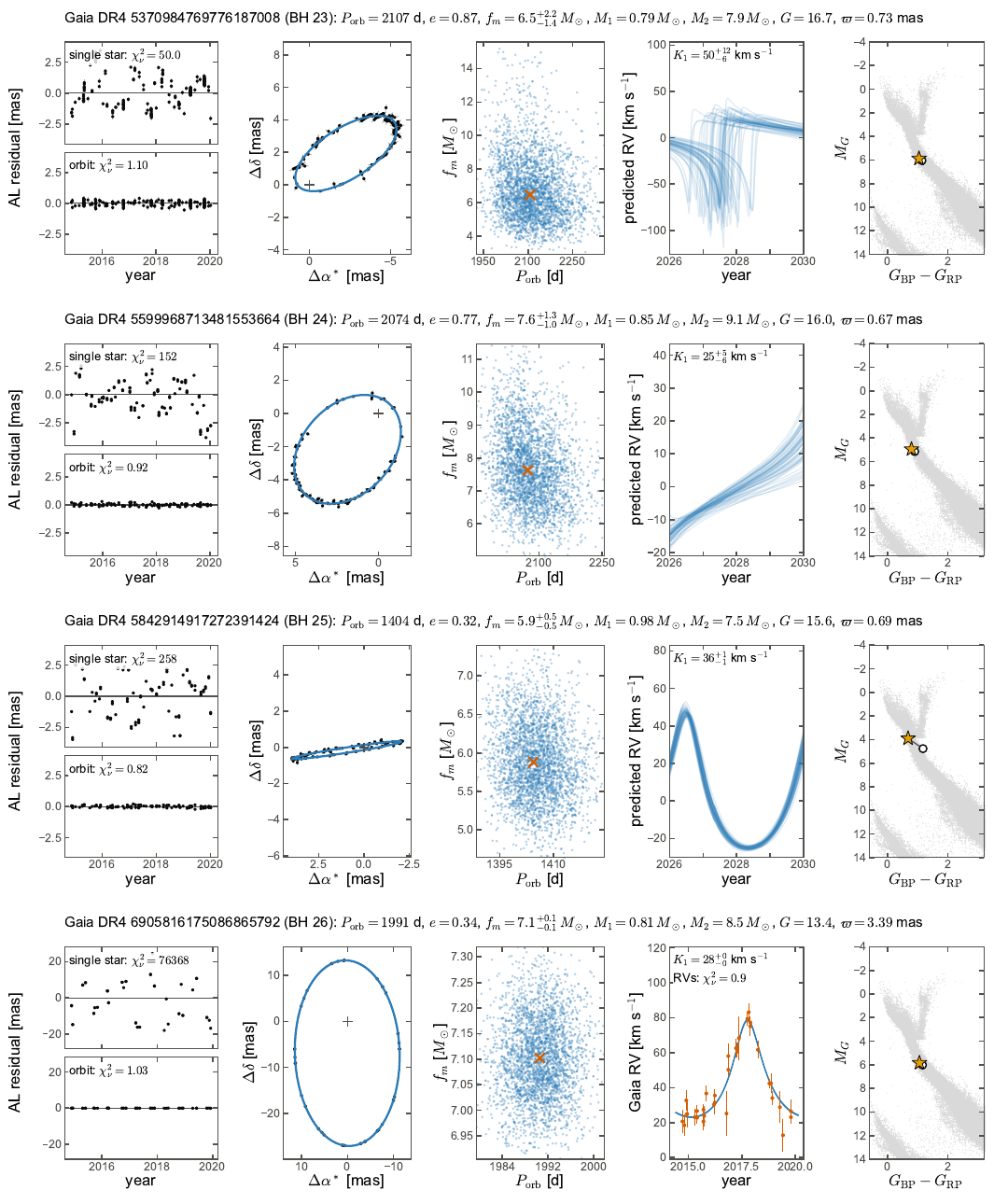}
\caption{Same as Figure~\ref{fig:bh-new-1}, for BH\,23, 24, 25, and 26.}
\label{fig:bh-dpac-6}
\end{figure*}

Figures~\ref{fig:bh-dpac-1}--\ref{fig:bh-dpac-6} show our solutions for the 24 BHs of \citet{GaiaCollaboration2026BH} that are in the \textsc{OpenOrbit} catalog, in the same format as Figure~\ref{fig:bh-new-1}. For six of the 24 (BH\,1, 2, 3, 12, 17, and 26), the DR4 epoch RVs are usable \citep[see also][]{Bashi2026}. They follow the RV curve predicted by the astrometric orbit, with amplitudes within 10\% of the prediction, and the figures show joint fits to the astrometry and RVs (Section~\ref{sec:bh}). For BH\,3, whose period of about 4200\,d is longer than the observing baseline, the RVs constrain the period.

\clearpage

\section{Luminous stars with large mass functions}
\label{app:bright}

Cut 10 removes 168 of the 371 candidates that pass cuts 1--9, and 19 of these have $f_m>3\,M_\odot$. Table~\ref{tab:bright} lists 18 of them. All are luminous giants and supergiants with $M_{G,0}<-2$, whose masses are poorly constrained by photometry, so we do not list $M_1$ or $M_2$. Seven of the 18 have orbits in the DR4 NSS catalogs, and all seven are among the BH candidates considered by \citet{GaiaCollaboration2026BH}, who classified five as uncertain and two as refuted because they are eclipsing. Several of the 18 are also discussed by \citet{An2026}, who tested the DR4 BH candidates with independent RVs, and by \citet{Janssens2026cat}, who compiled candidate OB + BH binaries from DR4 \citep[see also][]{Janssens2026nine}. The other eleven have no NSS solution. Some are known binaries. 5323025172085847168 is HD\,72754 (FY\,Vel), a B2\,Ia emission-line star whose spectroscopic period of 33.73\,d \citep{Pourbaix2004} agrees with our astrometric period. 4184011836737423872 is $\upsilon$\,Sgr, a hydrogen-deficient double-lined binary with a spectroscopic period of 137.93\,d \citep{Koubsky2006}, so its companion is luminous. The DR4 light curve of 524183995230179968 shows eclipses at the orbital period.

We excluded the 19th solution, 5883437005997985152 ($f_m=3.2\,M_\odot$). Its DR4 light curve is that of an RV Tauri variable, with alternating deep and shallow minima and a formal period of 56.4\,d, equal to the astrometric period. The astrometric signal is therefore probably caused by the pulsations rather than by orbital motion.

\begin{table*}[!ht]
\centering
\footnotesize
\setlength{\tabcolsep}{4pt}
\renewcommand{\arraystretch}{1.45}
\caption{Solutions that pass cuts 1--9 of the BH search and have $f_m>3\,M_\odot$, but fail cut 10 ($M_{G,0}>-1.5$), in order of period. $\varpi$, $M_{G,0}$, and $(G_{\rm BP}-G_{\rm RP})_0$ are as in Table~\ref{tab:bh}, and $P_{\rm orb}$, $e$, and $f_m$ are medians of the posterior with uncertainties from its 16th and 84th percentiles, calculated in the same way. The last column lists the DR4 NSS solutions of the source.\\
$^a$The extinction is a lower limit.\\
$^b$Classified as an uncertain BH candidate by \citet{GaiaCollaboration2026BH}.\\
$^c$Classified as refuted by \citet{GaiaCollaboration2026BH}, because it is eclipsing.\\
$^d$HD\,72754 (FY\,Vel), with a spectroscopic period of 33.73\,d \citep{Pourbaix2004}.\\
$^e$Eclipsing binary with a period of 197.3\,d in the DR4 variability catalog.\\
$^f$$\upsilon$\,Sgr, a double-lined binary with a spectroscopic period of 137.93\,d \citep{Koubsky2006}; observed with gate 4 (Section~\ref{sec:filtering}).}
\label{tab:bright}
\begin{tabular}{lcccccccl}
\hline
source\_id & $G$ & $\varpi$ & $P_{\rm orb}$ & $e$ & $f_m$ & $M_{G,0}$ & $(G_{\rm BP}-G_{\rm RP})_0$ & NSS \\
 & & [mas] & [d] & & [$M_\odot$] & & & \\
\hline
5323025172085847168$^d$ & 6.8 & $0.629\pm0.009$ & $33.753^{+0.025}_{-0.026}$ & $0.100^{+0.121}_{-0.077}$ & $4.21^{+0.79}_{-0.69}$ & $-5.1$ & $-0.05$ & -- \\
5310275716308939264 & 9.9 & $0.299\pm0.007$ & $79.93^{+0.10}_{-0.10}$ & $0.083^{+0.096}_{-0.060}$ & $4.31^{+0.74}_{-0.67}$ & $-3.7^a$ & $0.08$ & -- \\
4184011836737423872$^f$ & 4.4 & $1.362\pm0.065$ & $137.49^{+0.27}_{-0.28}$ & $0.147^{+0.097}_{-0.088}$ & $4.28^{+1.01}_{-0.77}$ & $-5.2$ & $0.14$ & -- \\
524183995230179968$^e$ & 8.5 & $0.314\pm0.010$ & $197.50^{+0.47}_{-0.44}$ & $0.100^{+0.091}_{-0.073}$ & $4.36^{+0.64}_{-0.58}$ & $-5.8$ & $0.40$ & -- \\
6071092098645364224 & 8.1 & $0.488\pm0.012$ & $198.69^{+0.25}_{-0.27}$ & $0.056^{+0.055}_{-0.042}$ & $4.93^{+0.49}_{-0.44}$ & $-4.5^a$ & $0.73$ & Orbital$^c$ \\
2173753905676871040 & 8.8 & $0.584\pm0.009$ & $224.99^{+0.44}_{-0.43}$ & $0.029^{+0.039}_{-0.022}$ & $3.11^{+0.27}_{-0.24}$ & $-3.4$ & $-0.04$ & -- \\
5858879379518839168 & 10.4 & $0.248\pm0.008$ & $242.66^{+0.55}_{-0.52}$ & $0.430^{+0.055}_{-0.055}$ & $3.05^{+0.50}_{-0.44}$ & $-3.5^a$ & $1.02$ & Orbital, SB1$^b$ \\
5526536798625830784 & 11.2 & $0.214\pm0.008$ & $243.09^{+0.50}_{-0.45}$ & $0.039^{+0.043}_{-0.028}$ & $3.59^{+0.56}_{-0.52}$ & $-4.3^a$ & $0.83$ & -- \\
513376517482773888 & 11.3 & $0.195\pm0.008$ & $254.82^{+0.70}_{-0.72}$ & $0.049^{+0.053}_{-0.035}$ & $3.22^{+0.56}_{-0.49}$ & $-4.3$ & $0.50$ & -- \\
5255570954053976960 & 9.6 & $0.182\pm0.008$ & $284.94^{+0.70}_{-0.74}$ & $0.455^{+0.069}_{-0.066}$ & $3.92^{+0.90}_{-0.71}$ & $-4.6^a$ & $1.96$ & -- \\
5593826360487373696 & 12.0 & $0.247\pm0.007$ & $299.29^{+0.69}_{-0.67}$ & $0.313^{+0.042}_{-0.041}$ & $4.15^{+0.47}_{-0.43}$ & $-2.5^a$ & $1.47$ & Orbital$^c$ \\
6054359726388293760 & 12.3 & $0.161\pm0.009$ & $584.1^{+3.1}_{-3.1}$ & $0.053^{+0.057}_{-0.037}$ & $3.71^{+0.82}_{-0.65}$ & $-2.4^a$ & $2.67$ & -- \\
6057450664058512512 & 12.8 & $0.130\pm0.007$ & $589.2^{+2.3}_{-2.2}$ & $0.292^{+0.042}_{-0.043}$ & $6.0^{+1.3}_{-1.1}$ & $-2.3^a$ & $2.07$ & -- \\
2014658283977848192 & 11.9 & $0.268\pm0.025$ & $716.6^{+1.8}_{-1.9}$ & $0.096^{+0.075}_{-0.040}$ & $5.5^{+2.3}_{-1.7}$ & $-3.6$ & $1.13$ & -- \\
5334418414698679936 & 6.2 & $0.334\pm0.009$ & $1187.6^{+3.1}_{-3.3}$ & $0.011^{+0.014}_{-0.008}$ & $6.93^{+0.57}_{-0.53}$ & $-6.8^a$ & $0.50$ & Orbital$^b$ \\
2164495910384216064 & 12.7 & $0.178\pm0.007$ & $1350.5^{+7.2}_{-6.8}$ & $0.395^{+0.023}_{-0.024}$ & $3.11^{+0.47}_{-0.36}$ & $-3.6$ & $0.96$ & AstroSpectroSB1$^b$ \\
5865791558052015872 & 8.4 & $0.386\pm0.011$ & $1692^{+18}_{-12}$ & $0.011^{+0.013}_{-0.008}$ & $3.08^{+0.28}_{-0.26}$ & $-4.6^a$ & $0.93$ & Orbital$^b$ \\
5523827331394385536 & 7.3 & $0.442\pm0.009$ & $1856^{+34}_{-30}$ & $0.766^{+0.012}_{-0.013}$ & $3.70^{+0.25}_{-0.23}$ & $-6.9^a$ & $-0.32$ & Orbital$^b$ \\
\hline
\end{tabular}
\end{table*}

\clearpage
\section{A color-dependent correction to the epoch astrometry}
\label{app:al-template}
\begingroup
\ifdefined\theHfigure\renewcommand*{\theHfigure}{altemplate.\arabic{figure}}\fi
\ifdefined\theHequation\renewcommand*{\theHequation}{altemplate.\arabic{equation}}\fi

Early inspection of the pipeline's results showed systematically worse fits for bright, red stars, particularly M dwarfs. For M dwarfs with $M_G>5$, $G < 14$, and $2.35 < G_{\rm BP}-G_{\rm RP} < 3.5$, the median reduced $\chi^2$ of single-star fits is 2.96, representing a very poor fit. Our inspection of the epoch-level residuals revealed systematic offsets between measurements by Gaia's two telescopes, which often observe the same source with a time offset of two or four hours. Unlike variations of the basic angle between the telescopes, which are monitored on board and calibrated in the astrometric solution \citep{Mora2026, Riva2026, Hernandez2026}, these offsets depend on color.

Figure~\ref{fig:al-offsets} shows this offset in three color bins for stars with $9\leq G<15$ drawn from the calibration sample described in Section~\ref{sec:al-training}. We fit five astrometric parameters per star and difference the along-scan (AL) residuals of consecutive transits observed with different telescopes within 0.3\,d of each other. For M dwarfs (bottom panel), there are clear systematics in the residuals, with an amplitude up to 0.3 mas -- large compared to the typical astrometric uncertainties of bright stars. This offset often has the opposite sign for the bluest stars (top panel), and is near zero at intermediate colors.

\begin{figure}[!ht]
\centering
\includegraphics[width=\linewidth]{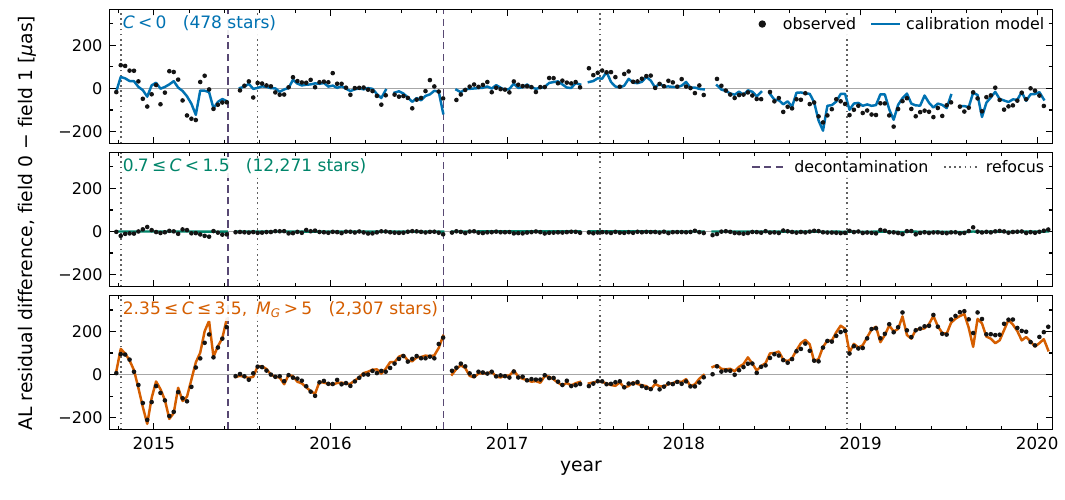}
\caption{Difference in the five-parameter AL residuals between measurements with Gaia's two telescopes (field 0 minus field 1) for calibration stars with $9\leq G<15$. Panels show blue, intermediate, and red stars (in particular, M dwarfs). Curves show predictions of the calibration model (see text).}
\label{fig:al-offsets}
\end{figure}

The two largest discontinuities in Figure~\ref{fig:al-offsets} occur after the ``decontamination'' events of 3 June 2015 ($+220$ to $-7\,\mu$as) and 22 August 2016 ($+172$ to $+18\,\mu$as). Another drop of $\sim100\,\mu$as coincides with the refocusing of both telescopes on 3 December 2018. Each of these events prompted a reset of the image profile calibration in both fields ({\it Gaia} DR4 documentation, \href{https://gea.esac.esa.int/archive/documentation/GDR4/Introduction/chap_cu0int/cu0int_sec_release_framework/cu0int_sssec_spacecraft_status.html}{Table~1.13} and \href{https://gea.esac.esa.int/archive/documentation/GDR4/Data_processing/chap_cu3pre/sec_cu3pre_cal/ssec_cu3pre_cal_psflsf.html}{Table~3.2}).

Curiously, the offsets are larger for M dwarfs than for giants of similar color. We suspect that the color-dependence of the line spread function used to measure astrometry better tracks giants, which have a smaller fraction of their flux redward of 750\,nm than dwarfs at fixed $G_{\rm BP}- G_{\rm RP}$ color. Supporting this interpretation, the offset varies with time and field of view similarly to \texttt{colour\_factor\_al}, the sensitivity of the AL position to the effective wavenumber used in image calibration \citep[Section~2.3]{Hernandez2026}.

\subsection{Model for the AL offset}

We add a template $T_i$ to the predicted single-star or orbital AL position $\eta_{{\rm ast},i}$ at transit $i$. Its amplitude $\alpha$ is a free, signed parameter for each star. For time $t_i$, field $f_i$, across-scan position $u_i$, and color $C=G_{\rm BP}-G_{\rm RP}$, we use
\begin{align}
 \eta_{{\rm model},i}&=\eta_{{\rm ast},i}+\alpha T_i,\qquad T_i = b_{f_i}(t_i,C)+u_i\,d_{f_i}(t_i,C), \label{eq:al-field}\\
 b_f(t,C)&=b_{f,0}(t)+x\,b_{f,1}(t),\qquad
 d_f(t,C)=d_{f,0}(t)+x\,d_{f,1}(t),\qquad
 x=\frac{\min[4.5,\max(-0.7,C)]-1.9}{2.6}.
 \label{eq:al-color}
\end{align}
Both $b_f$ and $d_f$ have units of mas. The term in $x$ allows the shape of the time series to vary with color. We set $x=0$ for sources without reported colors.

We read $f_i$, row $r_i$, and $m_i$ from bits 15, 12--14, and 0--11 of \texttt{transit\_id}, using $u_i=[4-r_i+(m_i-1000)/2000]/3.5$. For each field of view, we linearly interpolate the tabulated offsets and gradients (sampled every 0.025 and 0.10\,yr, respectively), holding their values fixed beyond the endpoints.

\subsection{Calibration sample and fit}
\label{sec:al-training}

We calibrated the template using 60,000 stars distributed across the sky with $9\leq G<19$ and $-0.7\leq C<4.5$. We sampled stars in bins of $C$, $G$, and $M_G$, oversampling blue stars and bright red dwarfs.

Since only the product $\alpha T_i$ is measurable, we set the normalization by fixing $\alpha=1$ for bright red dwarfs in a preliminary fit. We then divided the sample into two halves by sky region and estimated each star's amplitude from stars with similar $C$, $G$, and $M_G$ in the other half. With these amplitudes fixed, we fit both terms of Equation~(\ref{eq:al-color}) to the full sample by weighted least squares, simultaneously fitting five astrometric parameters per star and downweighting outliers. The resulting template, $T_i$, is fixed for the orbit search, during which $\alpha$ is a free parameter.

\subsection{Deciding when to fit the correction}
\label{sec:al-score}

Before searching for an orbit, we test whether the AL residuals exhibit the short-timescale variations predicted by the template (Figure~\ref{fig:al-offsets}). We group consecutive transits separated by at most 0.3\,d and subtract the inverse-variance weighted mean of $T_i$ within each group. We fit the mean-subtracted template jointly with the five astrometric parameters and define $Z$ as its best-fit amplitude divided by its formal uncertainty.

We apply the correction only to sources with at least 20 accepted transits and $|Z|\geq4$. We chose this threshold to recover as many reliable orbits as possible while minimizing the risk of the correction absorbing genuine orbital motion. For these sources, we fit the amplitude $\alpha$ of the full template independently in the single-star, orbital, and scan-angle models. We keep the same uncertainty scaling $k$ and account for the additional free parameter when calculating reduced $\chi^2$. We repeat the model selection for each jackknife trial and simulated orbit injection.

The correction was applied to 47,701 catalog solutions (1.15\%), identified by \texttt{template\_used}. We also report $Z$, $\alpha$, and its uncertainty in the catalog. Most of the sources for which the correction was applied are quite red.

\begin{figure}[!ht]
\centering
\includegraphics[width=\linewidth]{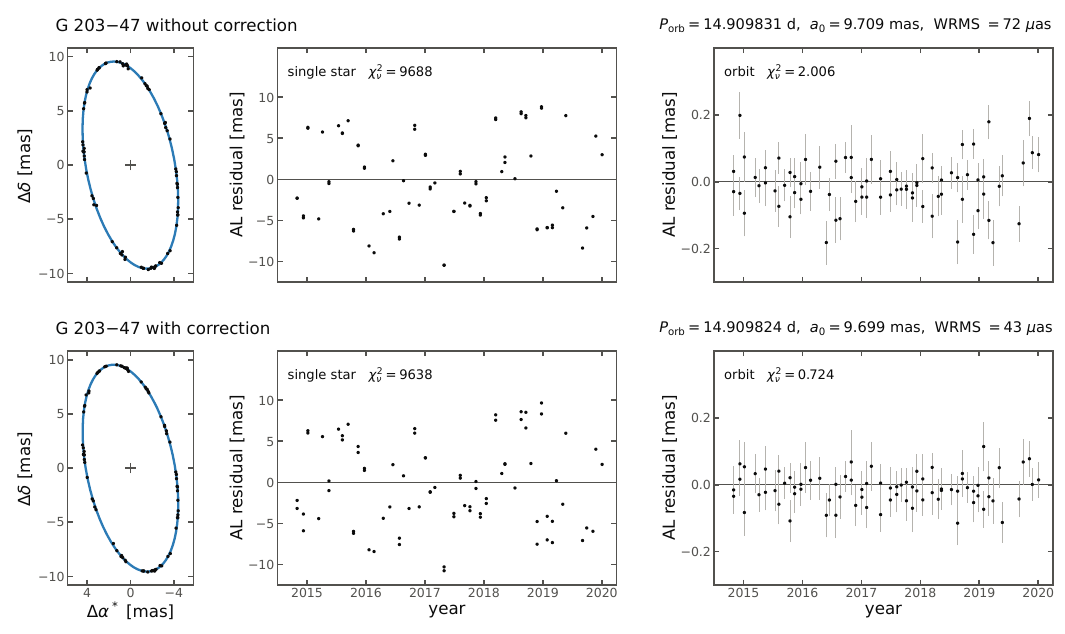}
\caption{Astrometric fits to G\,203$-$47 ({\it Gaia} DR4 1355264565043431040) without (top) and with (bottom) the field-dependent correction. Left panels show the photocenter orbit in blue and the barycenter as a cross. We displace each point from the model position by its AL residual along the scan direction. Middle and right panels show AL residuals about the single-star and orbital fits; here, the orbital model yields a poor fit. Fitting the correction (bottom) yields a much better fit.  }
\label{fig:g203-47}
\end{figure}

Figure~\ref{fig:g203-47} shows G\,203$-$47 ($G=10.48$, $C=2.87$, $Z=9.01$), a nearby WD + M dwarf binary \citep{Delfosse1999,Shariat2026Global}. Fitting $\alpha=1.00\pm0.11$ reduces the orbital reduced $\chi^2$ from 2.006, too large to enter the catalog, to 0.724, representing a good fit.

\endgroup

\end{appendix}
\end{document}